\documentclass[11pt]{article}
\usepackage{amssymb,amsmath,amsthm,mathtools}
\usepackage{array,geometry}  
\usepackage{setspace}
\usepackage{bm,paralist,dsfont,nicefrac}
\usepackage{etoolbox}
\usepackage[normalem]{ulem}
\usepackage{palatino}
\usepackage[T1]{fontenc}
\usepackage{array}      
\usepackage{tabularx}   
\usepackage{booktabs}   
\usepackage{natbib}     
\usepackage{tikz,float,booktabs,pifont,multirow,subcaption}
\usepackage{makecell}
\usetikzlibrary{fit,calc,math,shapes,shapes.multipart,decorations.text,arrows,decorations.markings,decorations.pathmorphing,shapes.geometric,positioning,decorations.pathreplacing, patterns}
\providecommand{\Prune}{\textup{\textsf{Prune}}}

\usepackage{natbib}

\usepackage[colorlinks]{hyperref}
\hypersetup{linkcolor=[rgb]{.7,0,0}}
\hypersetup{citecolor=[rgb]{0,.5,0}}
\hypersetup{urlcolor=[rgb]{.7,0,.7}}

\usepackage[capitalize, nameinlink, noabbrev]{cleveref} 

\AddToHook{cmd/appendix/before}{%
	\crefalias{section}{appendix}%
	\crefalias{subsection}{appendix}
}

\usepackage{xcolor}

\usepackage{thmtools,thm-restate}
\usepackage{enumerate}
\usepackage{enumitem}
\usepackage{nicematrix}
\usepackage{longtable}
\usepackage{booktabs}

\allowdisplaybreaks

\newcommand{\EFone}{\textrm{\textup{EF1}}}
\newcommand{\EFR}{\textrm{\textup{EFR}}}
\newcommand{\EFX}{\textrm{\textup{EFX}}}

\renewcommand{\epsilon}{\varepsilon}

\DeclareMathOperator*{\argmax}{arg\,max}

\usepackage{algorithm}
\usepackage{algorithmic}

\newtheorem{theorem}{Theorem}
\newtheorem*{theorem*}{Theorem}

\newtheorem{definition}{Definition}
\newtheorem*{definition*}{Definition}

\newtheorem{lemma}{Lemma}
\newtheorem*{lemma*}{Lemma}

\newtheorem{claim}{Claim}
\newtheorem*{claim*}{Claim}

\newtheorem*{fact*}{Fact}

\newtheorem{observation}{Observation}
\newtheorem*{observation*}{Observation}

\newtheorem*{conjecture*}{Conjecture}

\newtheorem{corollary}{Corollary}
\newtheorem*{corollary*}{Corollary}

\newtheorem*{remark*}{Remark}

\newtheorem{proposition}{Proposition}
\newtheorem*{proposition*}{Proposition}

\newtheorem{example}{Example}
\newtheorem*{example*}{Example}

\crefname{fact}{Fact}{Facts}
\crefname{claim}{Claim}{Claims}
\crefname{observation}{Observation}{Observations}
\crefname{conjecture}{Conjecture}{Conjectures}
\Crefname{algocf}{Algorithm}{Algorithms}

\providecommand{\Prune}{\textup{\textsf{Prune}}}
\providecommand{\pruneset}{\textup{\textsf{set}}}
\usepackage{todonotes}

\usepackage{tikz}
\usetikzlibrary{arrows.meta,decorations.pathreplacing}

\title{Computing Envy-Free Allocations up to a Random Good
}

\author{
 \begin{tabular}{c@{\hspace{5em}}c}
 \textbf{Hadi Hosseini} & \textbf{Shraddha Pathak} \\
 \small{Penn State University} & \small{Penn State University} \\
 \href{mailto:hadi@psu.edu}{\small{\texttt{hadi@psu.edu}}} & \href{mailto:ssp5547@psu.edu}{\small{\texttt{ssp5547@psu.edu}}} \\
 \end{tabular}
 \\[3em]
 \begin{tabular}{c}
 \textbf{Mohammad Azharuddin Sanpui} \\
 \small{IIT Kharagpur} \\
 \href{mailto:azharuddinsanpui123@kgpian.iitkgp.ac.in}{\small{\texttt{azharuddinsanpui123@kgpian.iitkgp.ac.in}}} \\
 \end{tabular}
}

\date{}

\begin{document}

\maketitle 


\begin{abstract}
An allocation of indivisible goods is \textit{envy-free up to a random good} (\EFR{}) if each agent values her bundle at least as much as the expected value of any other bundle after a uniformly random good is removed from it.
It is uniquely desirable because it sits between two well-studied notions, which require the removal of any good (\EFX{}) or some good (\EFone{}).
For four additive agents, we develop a strongly polynomial-time algorithm that computes an \EFR{} allocation in $\widetilde{O}(m^8)$ time.
We also develop strongly polynomial time algorithms that complete any partial \EFR{} allocation without decreasing any agent's utility in two settings: (i) three agents ($\widetilde{O}(m^4)$), and (ii) an arbitrary number of agents with at most two valuation types ($\widetilde{O}(nm+m^4)$).
Finally, we show that for four agents, one agent with a monotone valuation can be \EFX{} satisfied while the other three agents, with additive valuations, are \EFR{} satisfied.
\end{abstract}


\section{Introduction}
\label{sec:Introduction}

While dividing a set of indivisible goods among agents, an envy-free allocation need not exist, for example, when there are fewer goods than agents. An interesting relaxation of envy-freeness is \emph{envy-freeness up to a random good} (\EFR{}), which requires that every agent values her own bundle at least as much as the expected value of another agent's bundle after hypothetically removing a good uniformly at random \citep{Farhadi2021}. Notice that only the comparison involves randomness; the allocation itself is deterministic.

It is a natural intermediate between \EFone{} (envy-freeness up to one good) and \EFX{} (envy-freeness up to any good). While \EFone{} allows for the removal of a good that leads to the largest marginal decrease in value, \EFX{} requires envy to be eliminated on the removal of any good, including the one that leads to the smallest marginal decrease in value. While \EFone{} allocations are known to exist, the existence and computation of \EFX{} allocation remains a major open problem in discrete fair division \citep{Caragiannis2019}.

For example, consider an instance with Alice and Bob where Bob has received three goods that Alice values at $1$, $2$, and $9$. The minimum utility that Alice must have for her own bundle to be \EFone{}, \EFR{}, and \EFX{}-satisfied is $3$, $8$, and $11$, respectively.
Since every \EFX{} allocation is also \EFR{}\footnote{We consider the definition of \EFX{} that allows for the removal of \emph{any} good, including goods of value zero \citep{Plaut2020}. This notion is sometimes referred to as $\EFX_0$ in the literature.}, all existence and algorithmic results for \EFX{} carry over to \EFR{}. 
However, for additive valuations, the existence of \EFX{} allocations for arbitrary number of agents remains open\footnote{A recent concurrent result by \citet{Bu2026Four} shows the existence of \EFX{} for four agents with non-negative additive valuations without any computational guarantee; we develop tractable algorithms for \EFR{} in this setting.}, and the computation is not resolved even for three additive agents \citep{Ashuri2025}. This raises the following question. 

\begin{center}
\emph{Does relaxing \EFX{} to \EFR{} allow for efficient computation of fair allocations?}
\end{center}

A related question arises when some goods have already been allocated and every agent is \EFR{}-satisfied. Can we (efficiently) allocate the remaining goods, possibly redistributing those already assigned, while preserving \EFR{} and without decreasing any agent's utility?

\subsection{Our Results and Techniques}

We show that a complete \EFR{} allocation can be computed in strongly polynomial time for instances with up to four agents, each having non-negative additive valuations, and for instances with any number of agents but at most two additive valuation types.

In fact, we establish a stronger guarantee in two settings: (i) three agents with arbitrary additive valuations, and (ii) any number of agents with at most two additive valuation types. In both settings, given \emph{any} partial \EFR{} allocation, we can compute a complete \EFR{} allocation without decreasing the utility of any agent. For four agents, such a utility-preserving completion is not always possible, even when the partial allocation is \EFX{} and only one good remains unallocated (\Cref{prop:four-agent-completion}). 

We summarize our results and compare them with the known guarantees for \EFX{} in \Cref{tab:efx-efr} below. The guarantees that we state for three agents and for two valuation types in this table are obtained by running our completion algorithms to the empty allocation, which is trivially \EFR{}.
Here, $n$ denotes the number of agents and $m$ denotes the number of goods.

\begin{table}[ht]
\centering
\small
\renewcommand{\arraystretch}{1.15}
\begin{tabular*}{\linewidth}{@{\extracolsep{\fill}}llll@{}}
\toprule
Setting & \EFX{} & \EFR{} (this work) & Result \\
\midrule
Four agents & Existence
  & $\widetilde{O}(m^8)$ & \Cref{thm:four-agents-EFR} \\
Three agents & Pseudo-polynomial time
  & $\widetilde{O}(m^4)$ & \Cref{cor:three-completion} \\
At most two valuation types & Existence
  & $\widetilde{O}(nm+m^4)$ & \Cref{thm:two-types} \\
\bottomrule
\end{tabular*}
\caption{Existence and computational guarantees for complete \EFX{} and \EFR{} allocations under non-negative additive valuations. The \EFX{} results are due to \citet{Bu2026Four}, \citet{Chaudhury2024}, and \citet{Mahara2020}, respectively. All three \EFR{} algorithms are strongly polynomial.}
\label{tab:efx-efr}
\end{table}

\paragraph{Discretizing the utility space.}
A common challenge in computing fair allocations is that even an additive valuation can take exponentially many distinct values over bundles. Thus, an algorithm that makes progress by strictly improving an agent's utility may require exponentially many iterations.

Consider again our example of Alice and Bob. If Alice is not \EFR{}-satisfied with respect to Bob's bundle, then we know that her utility must be less than $8$. Giving her the two goods she values at $2$ and $9$ increases her utility to $11$. Thus, we could choose \emph{any} threshold in $[8,11]$ and be certain that Alice crosses it. 

More generally, for each bundle, consider the interval whose endpoints are the minimum utilities required to satisfy the \EFR{} and \EFX{} comparisons with respect to that bundle. We use the gap between these two quantities to discretize the utility space. 
In particular, we show that, for each agent, we can construct a set of $\widetilde{O}(m^3)$ thresholds that intersects all such intervals (\Cref{lem:thresholds}). 
For four agents, we use these thresholds to determine what constitutes an improvement. For two valuation types, the thresholds appear only in the analysis.

\paragraph{Three and four agents.}
Our algorithm proceeds in phases. We refer to one of the four agents, say agent $4$, as the \emph{chooser} and initially assign her a good that she values the most. In each phase, we either obtain a complete \EFR{} allocation or improve the bundle assigned to the chooser while ensuring that the other three agents remain \EFR{}-satisfied. We say that the chooser's bundle improves if her bundle's value crosses the next threshold or she receives a strict superset of her current bundle. Thus, between two threshold crossings, her bundle can grow at most $m$ times.

However, transferring a good to the chooser may cause one of the other agents to violate \EFR{} (specifically, with respect to the chooser's new bundle), even if her own bundle remains unchanged. We therefore strengthen the \EFR{} condition by requiring certain \EFR{} comparisons to hold even before the transfer is made.
While allocating the remaining goods among the first three agents, we encounter a case where two agents require the same unallocated good to improve their respective bundles. We exploit the averaging property of \EFR{} to show that one of these agents can instead receive a good from an envied bundle.

The same procedure also yields our three-agent completion result. In the absence of a chooser, we show that all exchanges can be performed without decreasing the utility of any agent.

\paragraph{Two valuation types.}
For instances with at most two valuation types, we start with a partial \EFR{} allocation (e.g. the empty allocation). In each round, we choose an agent with minimum utility from each type and an unallocated good. We redistribute the goods in the bundles of these two agents together with the unallocated good, while ensuring that neither agent loses utility and that all agents remain \EFR{}-satisfied. 

To bound the number of rounds, we again exploit our threshold construction. The main observation is that once an agent crosses a threshold, her bundle does not change until every agent of her type reaches that threshold. By accounting for the number of goods in these bundles, we bound the number of times a threshold can be crossed. 

In fact, our algorithm works for a family of fairness notions interpolating between \EFR{} and \EFX{} (\Cref{thm:two-types}).
For any $\varepsilon\in(0,1)$, starting from an empty allocation, we can compute a complete allocation that is both \EFR{} and $(1-\varepsilon)$-\EFX{} in time polynomial in $n$, $m$, and $1/\varepsilon$.

\paragraph{Beyond additive valuations.}
Our four-agent construction also extends to instances in which one of the agents has an arbitrary monotone valuation. By allowing exponentially many thresholds, we can guarantee \EFX{} to this agent and a strengthening of \EFR{} to the remaining three agents. In particular, instead of averaging over all possible removals of a good, our strengthening takes the average of the three highest values of the remaining bundle. For bundles with at most three goods, this coincides with \EFR{}.  (\Cref{prop:four-agents-stronger}).

\subsection{Related Work}

\paragraph{Envy-freeness and its relaxations.}
Two well-studied relaxations of envy-freeness are \EFone{} \citep{Lipton2004,Budish2011} and \EFX{} \citep{Caragiannis2019,Plaut2020}\footnote{The definition of \EFX{} in \citet{Caragiannis2019} considers removals of positively-valued goods only. We use the definition in \citet{Plaut2020} that allows for the removal of any good, including goods of value zero.}.
We refer the reader to \citet{AmanatidisSurvey2023} for a survey.
\citet{Farhadi2021} introduced \EFR{} as an intermediate fairness notion and gave a polynomial-time algorithm for computing a $0.73$-\EFR{} allocation for additive valuations.

Since every $\alpha$-\EFX{} allocation is also $\alpha$-\EFR{}, approximation guarantees for \EFX{} carry over to \EFR{}. These include $1/2$ for subadditive valuations \citep{Plaut2020}, $(\sqrt{5}-1)/2$ for additive valuations \citep{Amanatidis2020}, and $2/3$ for at most seven additive agents \citep{Amanatidis2024}.
Recently, \citet{Afshinmehr2026} showed the existence of a $1/\sqrt{2}$-\EFX{} allocation for an arbitrary number of agent with non-negative additive valuations. Their algorithm is strongly polynomial for rational inputs.

\paragraph{Existence and computation of \EFX{}.}
For additive valuations, \citet{Chaudhury2024} showed that \EFX{} allocations always exist for instances with three agents.
The problem for four agents was open, until very recently, with lots of partial progress. For example, \citet{Berger2022} showed the existence of partial \EFX{} allocation with at most one good unallocated ( improving upon the general bound of $n-1$ unallocated goods \citep{Chaudhury2021}), 
\citet{Alkassar2026} showed the existence for complete allocation with at most nine goods, and \citet{Li2026} extended it to ten goods. Very recently, \citet{Bu2026Four} showed the existence of \EFX{} for four agent instances with an arbitrary number of goods.

However, much of this progress has been for the question of existence and little is known about their computability guarantees. The polynomial-time computation of \EFX{} remains open even for three additive agents \citep{Ashuri2025}. 
For two agents with identical submodular valuations, \citet{Plaut2020} showed that computing an \EFX{} allocation may require exponentially many value queries. When the common valuation is represented by a Boolean circuit, the problem is PLS-complete \citep{Goldberg2025}.

\paragraph{Comparison with \citet{Li2026}.}
Our four-agent algorithm for \EFR{} uses many techniques from \cite{Li2026}. \citet{Li2026} showed that at least eleven of the twelve directed \EFX{} comparisons can be satisfied simultaneously, even when one agent has an arbitrary monotone valuation and the other three have additive valuations.

In \citeauthor{Li2026}'s construction, one of the four agents is referred to as the chooser. A bundle $S$ is an \emph{offer} if the remaining three agents can be assigned pairwise disjoint bundles outside $S$ such that each of them is \EFX{}-satisfied with respect to all four bundles.
The construction then fixes an inclusion-maximal favorite offer of the chooser.

Our construction is similar--we also have a chooser agent whose bundle is fixed in a round. However, we need to adapt the displacement argument and the three-agent threshold lemma of \citet{Li2026} to our setting.
To obtain a strongly polynomial algorithm, we begin with a favorite singleton of the chooser and improve her bundle using a polynomial-sized set of thresholds in each phase. The construction of these thresholds is one of our main technical contributions. Furthermore, several of the exchange arguments in \citet{Li2026} rely on properties of \EFX{} that do not carry over to \EFR{}. To adapt these arguments to our setting, we introduce a strengthening of \EFR{} and make use of the averaging property of \EFR{}.

\paragraph{Completing partial allocations.}
\citet{Chaudhury2024} show that even for three additive agents and a single unallocated good, it is not always possible to complete a partial \EFX{} allocation without decreasing the utility of some agent. They also show that a partial \EFX{} allocation can have higher Nash welfare than every complete \EFX{} allocation.
As a part of their existence proof for four agents \citet[Theorem~9]{Bu2026Four} give sufficient conditions under which a completion for three agents can be obtained while maintaining the prescribed lower bounds on their utilities.
For \EFR{}, we show that every partial \EFR{} allocation for three additive agents can be completed without decreasing the utility of any agent (\Cref{cor:three-completion}).

\paragraph{Few valuation types.}
For an arbitrary number of agents, \EFX{} allocations are known to exist for two additive valuation types \citep{Mahara2020}, two monotone valuation types \citep{Mahara2024}, and three additive valuation types \citep{HV2025}.
For two additive valuation types, after reducing to non-degenerate instances, \citet{Mahara2020} constructs a sequence of partial \EFX{} allocations, each Pareto-dominating the preceding allocation. We show that, in our setting, starting from any partial \EFR{} allocation, we can compute a complete \EFR{} allocation in strongly polynomial time without decreasing the utility of any agent (\Cref{thm:two-types}).

\section{Preliminaries}
\label{sec:preliminaries}

Let $[r] \coloneqq \{1, 2, \ldots, r\}.$

An \emph{instance} of a fair division problem is given by a tuple $\langle N, M, V \rangle$ which consists of a set of $n$ agents $N\coloneqq [n]$, a set of $m$ indivisible goods $M$, and a valuation profile $V=\{v_i\}_{i\in N}$, where $v_i: 2^M\to \mathbb{R}_{\ge 0}$ denotes the valuation function for agent $i$. We assume that $v_i(\emptyset)=0$ and that the valuations are \emph{monotone} i.e. $v_i(S) \le v_i(T)$ for every $S\subseteq T\subseteq M$ and every $i\in N$.

Unless stated otherwise, we assume that the valuations are additive i.e. $v_i(S) = \sum_{g\in S} v_i(\{g\})$ for every $S\subseteq M$ and every $i\in N$. For ease of notation, we write $v_i(g)$ to denote $v_i(\{g\})$.
An instance is said to have \emph{at most two valuation types} if there exist two valuation functions $a$ and $b$ such that, for every agent $i\in N$, the valuation $v_i$ is a positive multiple of either $a$ or $b$. 

An \emph{allocation} $A=(A_1, \ldots, A_n)$ is an ordered tuple of $n$ pairwise disjoint subsets of $M$, where $A_i$ denotes the bundle assigned to agent $i$. We refer to $v_i(A_i)$ as the \emph{utility} of agent $i$. An allocation is said to be \emph{complete} if $\bigcup_{i\in N} A_i = M$, and \emph{partial} otherwise. We denote the set of unallocated goods under $A$ by $U(A) \coloneqq M\setminus \bigcup_{i\in N} A_i$.

For ease of notation, given a bundle $B\subseteq M$ and a good $g\in M$, we write $B+g$ and $B-g$ to denote $B\cup\{g\}$ and $B\setminus\{g\}$, respectively.

\paragraph{Envy-freeness up to a random good (\EFR{}).}
Given an allocation $A$, an agent $i\in N$ is said to be \EFR{}-satisfied if, for every $j\in N$ with $A_j\ne \emptyset$, we have
    \[
    v_i(A_i) \ge \mathbb{E}_{g\sim \text{Unif}(A_j)}\big[ v_i(A_j \setminus \{g\}) \big],
    \]
where the expectation is taken over the uniform distribution on the goods in $A_j$. That is, each good $g\in A_j$ is removed with probability $\nicefrac{1}{|A_j|}$.

For any agent $i\in N$ and any non-empty bundle $B\subseteq M$, we define
\[
    D_i(B)\coloneqq
    \frac{1}{|B|}\sum_{g\in B}v_i(B\setminus\{g\}).
\]
For an empty bundle, we set $D_i(\emptyset)\coloneqq 0$. Thus, agent $i$ is \EFR{}-satisfied if and only if $v_i(A_i)\geq D_i(A_j)$ for every $j\in N$. An allocation is said to be \EFR{} if every agent is \EFR{}-satisfied.

Observe that, under additive valuations, each good in $B$ contributes to exactly $|B|-1$ terms in the above summation.
Consequently, for every non-empty bundle $B\subseteq M$, we have $D_i(B)=\left(1-\frac{1}{|B|}\right)v_i(B).$

\paragraph{Envy-free up to any good (\EFX{}).} Given an allocation $A$, an agent $i\in N$ is said to be \EFX{}-satisfied if, for every $j\in N$ and every $g\in A_j$, we have 
\[ v_i(A_i) \ge v_i(A_j\setminus \{g\}).\]
An allocation $A$ is said to be \EFX{} if every agent $i\in N$ is \EFX{}-satisfied. 

For any agent $i\in N$ and any non-empty bundle $B\subseteq M$, we define
\[
    \rho_i(B)\coloneqq
    \max_{g\in B}v_i(B\setminus\{g\}).
\]
For an empty bundle, we set $\rho_i(\emptyset)\coloneqq 0$. Thus, agent $i$ is \EFX{}-satisfied if and only if $v_i(A_i)\geq\rho_i(A_j)$ for every $j\in N$. Under additive valuations, notice that $\rho_i(B)=v_i(B)-\min_{g\in B}v_i(g)$ for every non-empty bundle $B\subseteq M$.

For $\alpha\in[0,1]$, an allocation is $\alpha$-\EFX{} if $v_i(A_i)\geq\alpha\rho_i(A_j)$ for all $i,j\in N$, and $\alpha$-\EFR{} if $v_i(A_i)\geq\alpha D_i(A_j)$ for all $i,j\in N$. Since $D_i(B)\leq\rho_i(B)$ for every bundle $B$, an agent that satisfies $\alpha$-\EFX{} also satisfies $\alpha$-\EFR{}. In particular, every \EFX{} allocation is \EFR{}.

\begin{observation}\label{obs:deletion-values}
    For every agent $i\in N$ with an additive valuation and
    every pair of bundles $S\subseteq T\subseteq M$, we have
    \begin{enumerate}
        \item[(i)] $D_i(S)\leq D_i(T)$ and
        $\rho_i(S)\leq\rho_i(T)$, and
        \item[(ii)] $v_i(S)\leq\rho_i(T)$ whenever
        $S\subsetneq T$.
    \end{enumerate}
\end{observation}

\paragraph{Computation.} For our computational results, we assume that the singleton values are non-negative rational numbers encoded in binary. The existence results allow real values. 
An algorithm is said to be \emph{strongly polynomial} if the number of arithmetic operations and comparisons performed by the algorithm is bounded by a polynomial in $n$ and $m$, independently of the magnitudes of the singleton values, and the encoding length of every intermediate number is bounded by a polynomial in the input size. We use $\widetilde{O}$
to suppress polylogarithmic factors in $m$.

\paragraph{Envy graph.}
Given an allocation $A$ (possibly partial), the \emph{envy graph} $G$ is a directed graph whose vertices correspond to the agents in $N$, with a directed edge from $i$ to $j$ if $v_i(A_i)<v_i(A_j)$.
We write $G[N']$ to denote the subgraph of $G$ induced by $N'\subseteq N$. A source corresponds to an unenvied agent and a sink corresponds to an envy-free agent.
We can eliminate directed cycles in $G$ to obtain an acyclic graph, while preserving both \EFR{} and \EFX{} \citep{Lipton2004}.

\subsection{Discretizing the Utility Space}
\label{sec:tests}

Even under additive valuations, an agent can have exponentially many distinct bundle values. Thus, even if an agent's utility strictly increases in each iteration, the number of iterations can be exponential. In this subsection, we use the gap between \EFR{} and \EFX{} to discretize the utility space by identifying polynomially many utility thresholds.

\paragraph{Utility improvements.}
Consider an agent $i$ with utility $u$ and assume that she is not \EFR{}-satisfied with respect to a bundle $Z$. Let $g$ be a least-valued good of $Z$ according to agent $i$. Then, for every $\theta \in [D_i(Z), \rho_i(Z)]$, we have 
\[
    u < D_i(Z) \le \theta \leq \rho_i(Z) = v_i(Z-g).
\]
We say that the agent $i$ \emph{crosses the threshold} $\theta$ after receiving $Z-g$.
Let us assume that we could construct a set $\Theta_i$ of polynomially many thresholds such that
\[
    \Theta_i\cap[D_i(Z),\rho_i(Z)]\neq\emptyset
    \qquad\text{for every }Z\subseteq M.
\]
Then, as long as agent $i$'s utility never decreases, she can cross a threshold in $\Theta_i$ at most $|\Theta_i|$ many times.

However, there are exponentially many bundles and, thus, potentially exponentially many distinct intervals that we need to consider. Nevertheless, we show that a polynomial-sized set of thresholds exists.

\paragraph{Tests between \EFR{} and \EFX{}.}
For our result on two valuation types, we will need a slightly stronger property: we require that each interval contains a threshold in its rightmost $1/L$ fraction.
Thus, for an integer $L\geq 1$ and a bundle $Z\subseteq M$, we define
\[
    B_{i,L}(Z)
    \coloneqq
    \rho_i(Z)-\frac{\rho_i(Z)-D_i(Z)}{L}.
\]
We say that agent $i$ \emph{passes the test} $B_{i,L}$ if $v_i(A_i)\geq B_{i,L}(A_j)$ for every $j\in N.$

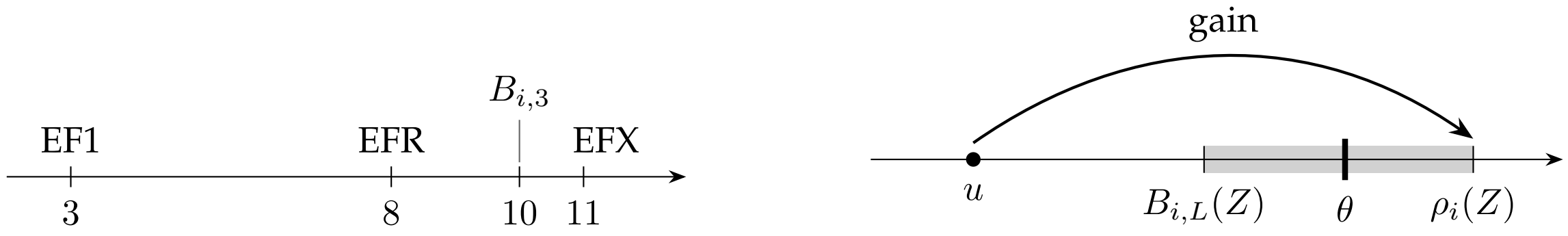
\begin{figure}[ht]
\centering
\begin{minipage}[b]{0.47\textwidth}
\centering
\begin{tikzpicture}[x=0.62cm,y=1cm,font=\small]
    \draw[-{Stealth}] (2,0)--(12.6,0);

    \foreach \x in {3,8,10,11}
        \draw (\x,0.1)--(\x,-0.1)
        node[below]{$\x$};

    \node[above] at (3,0.1) {EF1};
    \node[above] at (8,0.1) {EFR};
    \node[above] at (11.35,0.1) {EFX};

    \draw[black!60] (10,0.14)--(10,0.55);
    \node[above] at (10,0.5) {$B_{i,3}$};
\end{tikzpicture}

(a) Utility required against $Z$
\end{minipage}
\hfill
\begin{minipage}[b]{0.51\textwidth}
\centering
\begin{tikzpicture}[x=0.62cm,y=1cm,font=\small]
    \fill[black!18] (5.2,-0.13)
        rectangle (9.4,0.13);

    \draw[-{Stealth}] (0,0)--(10.8,0);

    \foreach \x in {5.2,9.4}
        \draw (\x,0.13)--(\x,-0.13);

    \fill (1.6,0) circle (2pt)
        node[below=3pt]{$u$};

    \node[below] at (5.2,-0.13) {$B_{i,L}(Z)$};
    \node[below] at (9.4,-0.13) {$\rho_i(Z)$};

    \draw[line width=1.6pt]
        (7.4,0.2)--(7.4,-0.2)
        node[below]{$\theta$};

    \draw[-{Stealth},thick]
        (1.6,0.16) to[out=35,in=145]
        node[above]{gain} (9.4,0.2);
\end{tikzpicture}

(b) Crossing a threshold
\end{minipage}
\caption{(a) For a bundle $Z$ with three goods valued at $1$, $2$, and $9$ respectively, we have $D_i(Z)=8$, $B_{i,3}(Z)=10$, and $\rho_i(Z)=11$. (b) If agent $i$ fails the test $B_{i,L}$ against $Z$, increasing her utility from $u$ to $\rho_i(Z)$ crosses every threshold $\theta$ in the shaded interval.}
\label{fig:tests}
\end{figure}

Observe that $B_{i,1}(Z)=D_i(Z)$ and that $B_{i,L}(Z)$ approaches $\rho_i(Z)$ as $L$ increases.
Thus, these tests interpolate between \EFR{} and \EFX{} (see \Cref{fig:tests}). Furthermore, since both $D_i$ and $\rho_i$ are monotone, so is $B_{i,L}$.

To see how closely these tests approximate \EFX{}, consider a bundle $Z$ of size $s\geq 2$. Since
\[
    D_i(Z)
    =\left(1-\frac{1}{s}\right)v_i(Z)
    \geq\left(1-\frac{1}{s}\right)\rho_i(Z),
\]
we have
\[
    B_{i,L}(Z)
    \geq\left(1-\frac{1}{sL}\right)\rho_i(Z)
    \geq\left(1-\frac{1}{2L}\right)\rho_i(Z).
\]
Consequently, an agent who passes the test $B_{i,L}$ is \EFR{}-satisfied and is also $(1-\frac{1}{2L})$-\EFX{}-satisfied.

Our algorithm for four additive agents uses $L=1$.
For two valuation types, our algorithm works for every integer $L\geq 1$ (\Cref{thm:two-types}) and obtains simultaneous \EFR{} and $(1-\frac{1}{2L})$-\EFX{} guarantees. 

\paragraph{Constructing the thresholds.}
The following lemma formalizes the discretization that we described earlier. Both our algorithms use on this lemma. 

\begin{lemma}[Discretization Lemma]
\label{lem:thresholds}
Let $v$ be a non-negative additive valuation and let $L\geq 1$ be an integer. We can compute a set $\Theta_{v,L}$ of $\widetilde{O}(Lm^3)$ thresholds using $\widetilde{O}(Lm^3)$ arithmetic operations and comparisons such that
\[
    \Theta_{v,L}\cap[B_{v,L}(Z),\rho_v(Z)]
    \neq\emptyset
    \qquad\text{for every } Z\subseteq M.
\]
\end{lemma}

\begin{proof}[Proof idea]
We first consider the case $L=1$. We construct the thresholds separately for each bundle size $s$. 

Consider a bundle $Z$ of size $s\geq 2$ and let $z$ be the value of a least-valued good in $Z$. The length of the interval $[D_v(Z),\rho_v(Z)]$ is
\[
    \varepsilon\coloneqq
    \rho_v(Z)-D_v(Z)
    =(v(Z)-z)-\left(1-\frac{1}{s}\right)v(Z)
    =\frac{v(Z)}{s}-z.
\]
In other words, $\varepsilon$ is the difference between the average and the minimum value of a good in $Z$.
If $\varepsilon=0$, all goods in $Z$ have the same value $z$ and $D_v(Z)=\rho_v(Z)=(s-1)z$.
We therefore include $(s-1)z$ in our threshold set for every singleton value $z$.

Now, assume that $\varepsilon>0$. Since $z$ is the minimum value of a good in $Z$ and $\sum_{g\in Z}(v(g)-z)=s\varepsilon,$ at most half the goods in $Z$ can have value larger than $z+2\varepsilon$. Thus, at least half the goods have values in $[z,z+2\varepsilon]$. For any $w$ in this interval,
we have
\[
    \left|\rho_v(Z)-(s-1)w\right|
    =\left|s\varepsilon-(s-1)(w-z)\right|
    \leq s\varepsilon.
\]
Thus, if we knew $w$ and $\varepsilon$, we could place $O(s)$ thresholds at intervals of $\varepsilon$ on either side of $(s-1)w$.

We now bound the number of choices of $w$ and $\varepsilon$ that suffice for all bundles of size $s$.
For $w$, it suffices to consider $O(m/s)$ singleton values. To see this, sort all goods in non-decreasing order of their values and select every $\lfloor s/2\rfloor$-th good. Since at least $s/2$ goods have values in $[z,z+2\varepsilon]$, at least one of the selected goods must have its value in this interval. Notice that this good need not belong to $Z$.

For $\varepsilon$, it suffices to know its value within a constant factor. Let $\delta$ be the difference between the largest and smallest singleton values in $Z$. Since $\varepsilon$ is the average of $v(g)-z$ over all $g\in Z$, we have $\frac{\delta}{s}\leq\varepsilon\leq\delta$.
Consider again the sorted order of all goods and let $\kappa$ be the largest gap between consecutive values between $z$ and $z+\delta$. Since $\delta$ is the sum of at most $m-1$ such gaps, we have $\kappa\leq\delta\leq m\kappa$.
It follows that $\frac{\kappa}{m}\leq\varepsilon\leq m\kappa$. Hence, for each of the at most $m-1$ positive gaps $\kappa$ in the sorted order, we consider the $O(\log m)$ values of the form $2^j\kappa$ for $|j|\leq\lceil\log_2 m\rceil$. One of these values lies between $\varepsilon/2$ and $\varepsilon$.

For each bundle size $s$, we therefore need
\[
    \underbrace{O(m/s)}_{\text{choices of }w}
    \cdot
    \underbrace{O(m\log m)}_{\text{choices of scale}}
    \cdot
    \underbrace{O(s)}_{\text{thresholds per choice}}
    =\widetilde{O}(m^2)
\]
thresholds. Summing over all bundle sizes gives $\widetilde{O}(m^3)$ thresholds.

For $L>1$, the interval we wish to intersect has length $\varepsilon/L$. We can now simply reduce the spacing between consecutive thresholds by a factor of $L$, giving $\widetilde{O}(Lm^3)$ thresholds in total.

We present the complete construction and proof in \Cref{app:threshold-construction}.\end{proof}

For $L=1$, the threshold set can be constructed and sorted in $\widetilde{O}(m^3)$ time, or $\widetilde{O}(m^2)$ time for polynomially bounded integer singleton values (\Cref{app:threshold-construction}). 
In \Cref{app:list-size}, we show that the size of the threshold set in \Cref{lem:thresholds} is optimal up to logarithmic factors for $L=1$. 
By construction, the threshold set contains zero, every singleton value, and a value strictly greater than $v(M)$.

For every agent $i\in N$, we write $\Theta_i\coloneqq\Theta_{v_i,1}$.
The \emph{rank} of a number $u$ with respect to a threshold set $\Theta$ is the number of thresholds in $\Theta$ that are at most $u$.


\section{Three and Four Agents}
\label{sec:four-agents}

We first give a strongly polynomial algorithm for four additive agents. The procedure for allocating the remaining goods among three of the agents also yields our completion result (\Cref{sec:three-completion}). We then consider the case in which one of the four valuations is only assumed to be monotone (\Cref{sec:four-agents-stronger}).

\subsection{Computing EFR for Four Additive Agents}
\label{sec:four-agents-computation}

\begin{theorem}\label{thm:four-agents-EFR}
For four agents with non-negative additive valuations, a complete \EFR{} allocation can be computed in strongly polynomial time using $\widetilde{O}(m^8)$ arithmetic operations and comparisons. For polynomially bounded integer singleton values, the bound improves to $\widetilde{O}(m^6)$.
\end{theorem}

\subsubsection{Improving the Chooser's Bundle}
\label{sec:four-agents-algorithm}

We designate agent $4$ as the chooser. Assuming $M\ne\emptyset$, we give her a favorite singleton and leave all other goods unallocated. Our algorithm proceeds in phases. At the beginning of each phase, the first three agents are \EFR{}-satisfied with respect to all four bundles. We write $S$ for the chooser's current bundle.

Each phase either produces a complete \EFR{} allocation or replaces $S$ by an improved bundle while preserving the above invariant. What constitutes an improvement?
\paragraph{The potential function.}
Recall from \Cref{lem:thresholds} that, for each agent $i\in N$, we can construct in strongly polynomial time a set $\Theta_i$ of $\widetilde{O}(m^3)$ thresholds such that
\begin{equation}\label{eq:four-thresholds}
    \Theta_i\cap[D_i(B),\rho_i(B)]
    \neq\emptyset
    \qquad\text{for every }B\subseteq M.
\end{equation}

Let $p$ denote the smallest threshold in $\Theta_4$ that is strictly greater than $v_4(S)$.

If agent $4$ violates the \EFR{} comparison with $A_j$, then \eqref{eq:four-thresholds} gives a threshold $\theta\in\Theta_4$ such that
\[
 v_4(S)<D_4(A_j)\leq\theta\leq\rho_4(A_j).
\]
In particular, $\rho_4(A_j)\geq p$. Thus, if $\rho_4(A_j)<p$ for every $j\in[3]$, agent $4$ is \EFR{}-satisfied.

Suppose instead that $\rho_4(A_j)\geq p$. Choose $g\in A_j$ such that $v_4(A_j-g)\geq p$. Redistributing $A_j$ and $S$ gives us two candidates for the chooser, namely $A_j-g$ and $S+g$. The former reaches her next threshold, whereas the latter enlarges her bundle even when she assigns zero value to $g$.
Motivated by this observation, we say that a bundle $B$ constitutes an \emph{improvement} over $S$ if
\begin{equation}\label{eq:blocked}
    v_4(B)\geq p
    \qquad\text{or}\qquad
    S\subsetneq B.
\end{equation}

For $i\in N$, let $\operatorname{rank}_i(x)$ denote the number of thresholds in $\Theta_i$ that are at most $x$.
Consider the potential
\begin{equation}\label{eq:four-potential}
    \Phi(S)\coloneqq
    \bigl(\operatorname{rank}_4(v_4(S)),|S|\bigr).
\end{equation}
If $v_4(B)\geq p$, the first coordinate increases. If $S\subsetneq B$, the first coordinate cannot decrease and the second increases. Thus, $\Phi(B)$ is lexicographically larger than $\Phi(S)$ in either case.

Observe that, whenever we replace $S$ by an improvement, the utility of agent $4$ does not decrease. Since we begin by assigning agent $4$ a good that she values the most, it follows that no singleton can constitute an improvement over $S$ in any phase of the algorithm.

\subsubsection{Why We Strengthen \EFR{}}

Redistributing $A_j$ and $S$ can violate an \EFR{} comparison for an agent whose bundle does not change. The following example illustrates the difficulty.
\begin{example}\label{ex:four-agents-improvement}
    Consider an allocation $A$ in which $A_4=S=\{a,b,c\}$, $A_3=\{d,e,g\}$, and $A_1$ and $A_2$ are singletons. The valuations of agents $1$ and $4$ are given below.
    
    \begin{center}
    \begin{tabular}{c ccc ccc cc}
        \toprule
        & \multicolumn{3}{c}{$S$}
        & \multicolumn{3}{c}{$A_3$} & & \\
        \cmidrule(lr){2-4}\cmidrule(lr){5-7}
        Agent & $a$ & $b$ & $c$ & $d$ & $e$ & $g$
        & $A_1$ & $A_2$ \\
        \midrule
        $1$ & $1$ & $1$ & $1$ & $3$ & $4$ & $53$
        & $41$ & $0$ \\
        $4$ & $4$ & $2$ & $1$ & $4$ & $4$ & $0$
        & $0$ & $0$ \\
        \bottomrule
    \end{tabular}
    \end{center}

Suppose that agents $2$ and $3$ value only the goods in their respective bundles. All four agents are \EFR{}-satisfied. In particular, $D_4(A_3)=16/3<7=v_4(S)$.

    Agent $4$ values each good in $\{a,d,e\}$ at $4$. The average and maximum deletion values of this bundle are both $8$, so $8\in\Theta_4$ by \eqref{eq:four-thresholds}. Thus, $7<p\leq8$. Both $A_3-g$ and $S+g$ improve upon $S$, since $v_4(A_3-g)=8$ and $S\subsetneq S+g$.

    However, agent $1$ values her bundle at $41$, and
    \[
        D_1(S)=2,\qquad D_1(A_3)=40,\qquad D_1(S+g)=42.
    \]
    Hence agent $1$ ceases to be \EFR{}-satisfied regardless of which of agents $3$ and $4$ receives $S+g$.
\end{example}

By monotonicity, any other agent who was \EFR{}-satisfied with respect to $A_j$ remains so with respect to $A_j-g$. For an agent whose bundle is unchanged, we therefore need to anticipate only the comparison with $S+g$.
\begin{definition}[Strengthened \EFR{} condition]
\label{def:strengthened-EFR}
    Let $S=A_4$ and let $p$ be the smallest threshold in $\Theta_4$ strictly greater than $v_4(S)$.
    An allocation $A$ satisfies the \emph{strengthened \EFR{} condition} if each agent $i\in[3]$ is \EFR{}-satisfied and, for every $j\in[3]\setminus\{i\}$ and every $g\in A_j$, we have
    \begin{equation}\label{eq:strengthened-EFR}
        \left.
        \begin{aligned}
            v_4(A_j-g)&\geq p\\
            D_i(A_j-g)&>v_i(S)
        \end{aligned}
        \right\}
        \quad\Longrightarrow\quad
        v_i(A_i)\geq D_i(S+g).
    \end{equation}
\end{definition}

Observe that the allocation in
\Cref{ex:four-agents-improvement} does not satisfy the strengthened \EFR{} condition.
Indeed, both hypotheses of \eqref{eq:strengthened-EFR} hold for $i=1$ and $j=3$, since $ v_4(A_3-g)=8\geq p$ and $  D_1(A_3-g)=\frac{7}{2}>3=v_1(S)$, whereas $v_1(A_1)=41<42=D_1(S+g)$.

The first inequality in \eqref{eq:strengthened-EFR} ensures that $A_j-g$ constitutes an improvement over $S$.
In particular, if $\rho_4(A_j)<p$ for every $j\in[3]$, then the additional requirement is vacuously satisfied.

The second inequality ensures that the additional requirement imposed on agent $i$ with respect to $A_j$ is no stronger than the corresponding \EFX{} requirement, as we show in \Cref{sec:transfers}. A structural lemma established in \Cref{sec:improving-bundle} allows us to handle separately the case in which this inequality fails.

\subsubsection{The Algorithm and Its Analysis}

We describe our algorithm in \Cref{alg:four-agents}.
The pseudocodes for its two subroutines, \textsc{Allocate} and \textsc{Improve}, are given in \Cref{app:four-details}. Recall that $S$ denotes the bundle assigned to the chooser at the beginning of a phase and $p$ denotes her next threshold. 

In each phase, we invoke \textsc{Allocate} to allocate the remaining goods among the first three agents. If \textsc{Allocate} improves the chooser's bundle, we begin a new phase.  Otherwise, it returns an allocation satisfying the strengthened \EFR{} condition with $A_4=S$ such that either all goods have been allocated or $\rho_4(A_j)\geq p$ for some $j\in[3]$.

If $\rho_4(A_j)\geq p$ for some $j\in[3]$, we invoke \textsc{Improve}. Otherwise, the allocation is complete and the chooser is also \EFR{}-satisfied.

\begin{algorithm}[!htbp]
\caption{Computing an \EFR{} allocation for four
additive agents}
\label{alg:four-agents}
\begin{algorithmic}[1]
    \REQUIRE A fair division instance
    $\langle N,M,V\rangle$ with $N=[4]$
    and $M\neq\emptyset$.
    \ENSURE A complete \EFR{} allocation.

    \STATE Break ties in the valuations of
    agents $1,2,3$ as described in
    \Cref{sec:correctness-runtime}.

    \STATE Construct the sets
    $\Theta_i$ for all $i\in N$ as in \Cref{app:threshold-construction}, including $v_i(M)+1$ in each set.

    \STATE Choose $g\in\argmax_{x\in M}v_4(x)$.

    \STATE $A\gets
    (\emptyset,\emptyset,\emptyset,\{g\})$.

    \REPEAT
        \STATE $S\gets A_4$.

        \STATE $p\gets
        \min\{\theta\in\Theta_4:
        \theta>v_4(S)\}$.

        \STATE $A\gets\textsc{Allocate}(A,p)$.

        \IF{$A_4=S$ and $\rho_4(A_j)\geq p$
        for some $j\in[3]$}
            \STATE $A\gets
            \textsc{Improve}(A,p)$.
        \ENDIF
    \UNTIL{$A_4=S$}

    \STATE Eliminate envy cycles in $A$ under
    the original valuations. 

    \RETURN $A$.
\end{algorithmic}
\end{algorithm}

\paragraph{Improving the chooser's bundle.}
If \textsc{Allocate} returns an allocation with $A_4=S$ and $\rho_4(A_j)\geq p$ for some $j\in[3]$, \textsc{Improve} selects an inclusion-minimal $H\subsetneq A_j$ with $v_4(H)\geq p$ and a good $g\in A_j\setminus H$. Either $H$ or $S+g$ would improve the chooser's bundle. 
Suppose that $D_i(H)>v_i(S)$ for every $i\in[3]$. Since $H\subseteq A_j-g$, we have
\[
    v_4(A_j-g)\geq p
    \quad\text{and}\quad
    D_i(A_j-g)\geq D_i(H)>v_i(S).
\]
Thus, by \eqref{eq:strengthened-EFR}, both agents in $[3]\setminus\{j\}$ are \EFR{}-satisfied with respect to $S+g$. They are also \EFR{}-satisfied with respect to $H$ by monotonicity of $D_i$.
It remains to find a suitable bundle for agent $j$.
For this, we adapt the displacement argument of \citet{Li2026}. We let agent $j$ choose her favorite among $H$, $S+g$, and all bundles obtained by removing a single good from either of the other two agents' bundles. If she takes such a deletion, its former owner chooses next. Each such step returns a good to the unallocated pool, so eventually an agent chooses one of the two candidates and the chooser receives the other.

If $D_i(H)\leq v_i(S)$ for some $i\in[3]$, the strengthened condition no longer guarantees that agent $i$ is \EFR{}-satisfied with respect to $S+g$. We handle this case separately in \Cref{sec:improving-bundle}. In both cases, \Cref{lem:repair} ensures that we obtain an improvement preserving the invariant or a complete allocation satisfying the strengthened condition with $A_4=S$ and $\rho_4(A_j)<p$ for every $j\in[3]$.

\paragraph{Allocating the remaining goods.}
Recall that \textsc{Improve} requires an allocation satisfying the strengthened \EFR{} condition. Since this condition depends on $S$, it need not hold at the beginning of a new phase.

We first show that, by exchanging bundles among the first three agents and returning some of their goods to the set of unallocated goods, we can either restore the strengthened \EFR{} condition or improve the chooser's bundle (\Cref{lem:free}).

Suppose that the strengthened \EFR{} condition holds and that $\rho_4(A_j)<p$ for every $j\in[3]$. We now try to allocate the remaining goods among the first three agents.
Recall from \Cref{sec:tests} that if an agent violates an \EFR{} comparison with respect to a bundle $B$, then some proper subset of $B$ allows her to reach her next threshold. We would like this to hold for the strengthened condition as well.
For each agent $i\in[3]$, we augment her threshold set as follows.
\[
    \Gamma_i\coloneqq
    \Theta_i\cup\{D_i(S+g):g\in M\setminus S\}.
\]
Suppose that agent $i$ violates one of the additional comparisons in \eqref{eq:strengthened-EFR} with respect to a bundle $B$. Then, for some $g\in B$, $v_i(A_i)<D_i(S+g)\leq\rho_i(B). $
Since $D_i(S+g)\in\Gamma_i$, removing a least-valued good from $B$ gives agent $i$ a bundle that reaches her next threshold.

Consider an unallocated good $g$. After eliminating envy cycles among the first three agents, let $j$ be a source in the resulting envy graph. We first try assigning $g$ to agent $j$.
Suppose that doing so violates the strengthened \EFR{} condition. Then some proper subset of $A_j+g$ allows at least one of the first three agents to reach her next threshold. Let $B$ be an inclusion-minimal such subset.
Since no agent envies agent $j$ among the first three agents, we must have $g\in B$. By minimality, all three agents satisfy the strengthened comparisons with respect to $B$, since otherwise a proper subset of $B$ would allow some agent to reach her next threshold.

Suppose that $B$ allows agent $i$ to reach her next threshold and that there is a directed path from $j$ to $i$ in the envy graph. We give each agent on this path, except $i$, the bundle of her successor and give $B$ to agent $i$. The goods in $A_j\setminus B$ become unallocated. Every agent on the path improves her utility and agent $i$ crosses a threshold.

\paragraph{The role of averaging.}
The above exchange requires that agent $i$ be reachable from agent $j$. When this is not the case, we show that, unless we can already make progress, it suffices to consider an allocation with a single unallocated good $g$ and a single envy edge $e\to t$ among the first three agents (\Cref{lem:partial-edge}).

Let $b$ denote the third agent and let $T=A_t$.
We would like to give $T$ to agent $e$. We also identify subsets $U\subseteq A_e$ and $V\subseteq A_b$ such that agent $b$ reaches her next threshold with $U+g$ and agent $t$ reaches hers with $V+g$. However, both bundles contain $g$.
We therefore look for a good $x\in T$ that can replace $g$ in one of these bundles. We would like the removal of $x$ from $T$ to incur as little loss as possible for agent $e$. 

Normalize agent $e$'s utility to one. Unless we can already make progress, we obtain a subset $W_0\subseteq T$ with $\ell=|W_0|\geq2$ and
\[
    v_e(W_0)=1+d_0,\qquad
    D_e(W_0+g)=\frac{\ell}{\ell+1}(1+d_0+v_e(g))>1,
\]
where $d_0>0$ (see \Cref{lem:partial-W,lem:partial-mean} and the final exchange in \Cref{sec:partial}). Thus $d_0+v_e(g)>1/\ell$. For a least-valued good $x$ in $W_0$ according to agent $e$, we obtain
\[
  1-v_e(W_0-x+g)
  =v_e(x)-d_0-v_e(g)
  <\frac{1+d_0}{\ell}-\frac{1}{\ell}
  =\frac{d_0}{\ell}\leq\frac{d_0}{2}.
\]
Thus the loss relative to her current utility is less than half her gain from receiving $W_0$. In particular, we can now consider giving $U+g$ to agent $b$, $V+x$ to agent $t$, and the goods in $(T-x)\cup(A_b\setminus V)$ to agent $e$.
Using the above bound, we show that agent $e$ prefers $(T-x)\cup(A_b\setminus V)$ to $V+x$ (\eqref{eq:partial-swap}). It remains to ensure that agent $b$ satisfies the strengthened comparisons. We defer the remaining exchanges to \Cref{sec:partial}.

\begin{proof}[Proof of \Cref{thm:four-agents-EFR}]
The claim is immediate if $M=\emptyset$. Otherwise, the initial allocation satisfies the invariant. By the guarantees of \textsc{Allocate} and \textsc{Improve}, each phase that changes $S$ preserves the invariant and strictly increases $\Phi(S)$ in \eqref{eq:four-potential}. Since $S$ is nonempty, there are at most $m(|\Theta_4|+1)$ phases.

When a phase leaves $S$ unchanged, the allocation is complete and the first three agents are \EFR{}-satisfied. Since $\rho_4(A_j)<p$ for every $j\in[3]$, the chooser is also \EFR{}-satisfied. The tie-breaking procedure preserves every strict violation of \EFR{} in the original instance, and eliminating envy cycles under the original valuations preserves \EFR{} (\Cref{sec:correctness-runtime}).

Let $K=m^2+2m+\max_{i\in[3]}|\Theta_i|$. For fixed $S$, once the strengthened condition holds, we track the ranks of the first three agents in the augmented threshold sets of \Cref{sec:transfers} together with the number of envy edges along which the envying agent could reach her next threshold. Each agent's rank is non-decreasing and bounded by $K$. Between two consecutive rank increases, the number of such envy edges cannot decrease and is at most six. Thus, these quantities change $O(K)$ times in total. Between two consecutive changes, we can allocate at most $m$ additional goods. By maintaining bundle values and testing simple appends first, we can process each such sequence of appends in $\widetilde{O}(m)$ operations. Including the exchanges and the possible final improvement, one phase costs $\widetilde{O}(mK)$ operations (\Cref{sec:correctness-runtime}, \eqref{eq:phase-cost}). Since $|\Theta_4|,K=\widetilde{O}(m^3)$, the total number of operations, including preprocessing, is
\[
  \widetilde{O}\bigl(m(|\Theta_4|+1)\cdot mK\bigr)
  =\widetilde{O}(m^8).
\]
For polynomially bounded integer values, both bounds improve to $\widetilde{O}(m^2)$, giving $\widetilde{O}(m^6)$ operations. \Cref{sec:correctness-runtime} establishes these bounds and verifies that all intermediate quantities have polynomial encoding length.
\end{proof}

\subsection{Completing Partial \EFR{} Allocations}
\label{sec:three-completion}

The procedure for allocating the remaining goods among the three agents other than the chooser also yields the following completion guarantee.

\begin{corollary}\label{cor:three-completion}
Given a partial \EFR{} allocation for three agents with non-negative additive valuations, we can compute a complete \EFR{} allocation without decreasing the utility of any agent using $\widetilde{O}(m^4)$ arithmetic operations and comparisons.
\end{corollary}

\begin{proof}[Proof idea]
We start from the given partial allocation and use \textsc{Allocate} to assign the remaining goods. Since there is no chooser, we no longer need to strengthen the \EFR{} comparisons or look for an improvement to the chooser's bundle. We simply continue until all goods have been allocated.

The key observation is that, in the absence of the chooser, every update preserves the utility of each agent as a lower bound.
Indeed, assigning an unallocated good, eliminating an envy cycle, and exchanging bundles among agents who prefer their new bundles all have this property.

The only difficulty arises in the final exchange discussed above. In the four-agent algorithm, we need to consider the case where an agent violates a strengthened \EFR{} comparison but satisfies the corresponding \EFR{} comparison. The construction for this case may decrease an agent's utility. Since we only require \EFR{} comparisons in the three-agent setting, this case never arises.

Finally, since there is no chooser whose bundle we need to improve, a single phase suffices. By the running-time analysis of \Cref{thm:four-agents-EFR}, this takes $\widetilde{O}(mK)=\widetilde{O}(m^4)$ operations.

The complete proof, including the treatment of ties, appears in \Cref{app:three-completion}.
\end{proof}

Applying \Cref{cor:three-completion} to the empty allocation shows that a complete \EFR{} allocation for three agents can be computed in strongly polynomial time using $\widetilde{O}(m^4)$ arithmetic operations and comparisons.

\paragraph{Impossibility of completion for four agents.}
For four agents, it is not always possible to complete every partial \EFR{} allocation while preserving each agent's utility.
This can happen even when the partial allocation is \EFX{} and only one good remains unallocated.

\begin{proposition}\label{prop:four-agent-completion}
For every $\alpha\in(2/3,1]$, there exists a partial \EFX{} allocation $A$ for four agents with non-negative additive valuations and a single unallocated good such that no complete \EFR{} allocation $A'$ satisfies $v_i(A'_i)\geq\alpha v_i(A_i)$ for every agent $i$.
\end{proposition}

\begin{proof}
Let $X$ and $Y$ be disjoint sets of three goods each, and let $c,d,g$ be three additional goods. Choose $t$ such that $3/\alpha<t<9/2$, which is possible since $\alpha>2/3$.
The following table gives the singleton values, where the entries in the columns headed $X$ and $Y$ denote the value of \emph{each} good in the corresponding set.
\begin{center}
\begin{tabular}{cccccc}
\toprule
Agent & $X$ & $Y$ & $c$ & $d$ & $g$\\
\midrule
$1$ & $1$ & $0$ & $7$ & $0$ & $0$\\
$2$ & $0$ & $1$ & $0$ & $7$ & $0$\\
$3$ & $0$ & $1$ & $t$ & $0$ & $3$\\
$4$ & $1$ & $0$ & $0$ & $t$ & $3$\\
\bottomrule
\end{tabular}
\end{center}
Consider the allocation $A=(X,Y,\{c\},\{d\})$, which leaves $g$ unallocated. The agents' utilities are $(3,3,t,t)$.
Notice that $A$ is \EFX{}.

Towards a contradiction, let us assume that there exists a complete allocation $A'$ that satisfies the utility bounds for all four agents. We first show that every good allocated in $A$ must retain its owner. Agents $3$ and $4$ each require utility at least $\alpha t>3$. If agent $3$ does not receive $c$, she must receive both $g$ and at least one good of $Y$.
Since agent $2$ requires utility at least $3\alpha>2$, she must then receive $d$. This leaves agent $4$ with neither $d$ nor $g$, so her utility is at most three, a contradiction.
By symmetry, agents $3$ and $4$ must keep $c$ and $d$, respectively. To obtain utility strictly above two, agents $1$ and $2$ must therefore keep all of $X$ and $Y$, respectively.

It remains to assign $g$. If agent $1$ receives it, then
\[
    D_4(X\cup\{g\})=\frac34(3+3)=\frac92>t=v_4(A'_4).
\]
If agent $3$ receives it, then
\[
    D_1(\{c,g\})=\frac12(7+0)=\frac72>3=v_1(A'_1).
\]
The cases in which agent $2$ or agent $4$ receives $g$ are symmetric. Thus, every possible assignment of $g$ violates \EFR{}.
\end{proof}

\subsection{One Monotone Valuation and Three Additive Valuations}\label{sec:four-agents-stronger}

We now allow one of the four agents, say agent $4$, to have an arbitrary monotone valuation. We show that agent $4$ can be \EFX{}-satisfied while the other three agents satisfy a strengthening of \EFR{}.

For any agent $i\in N$ and any non-empty bundle $B\subseteq M$, we define $R_i(B)$ to denote the average of the largest $\min\{3,|B|\}$ values in the multiset $\big\{v_i(B\setminus\{g\}) : g\in B\big\}.$ When $B=\emptyset$, we set $R_i(\emptyset)=0$. Observe that, for every non-empty bundle $B\subseteq M$, we have
\[
    D_i(B) \le R_i(B) \le
    \rho_i(B).
\]

\begin{proposition}\label{prop:four-agents-stronger}
Consider a fair division instance with four agents, where agents $1,2,3$ have non-negative additive valuations and agent $4$ has an arbitrary monotone valuation. There exists a complete allocation $A$ such that, for every $j\in[4]$,
\begin{align*}
    v_4(A_4)&\geq \rho_4(A_j), \text{ and}\\
    v_i(A_i)&\geq R_i(A_j)
    \qquad\text{for every }i\in[3].
\end{align*}
\end{proposition}

Since $D_i(B)\leq R_i(B)\leq\rho_i(B)$, the allocation in \Cref{prop:four-agents-stronger} is \EFR{} for all four agents. When all four valuations are additive, even the stronger comparisons in \Cref{prop:four-agents-stronger} follow from the existence of an \EFX{} allocation \citep{Bu2026Four}. 

\begin{proof}[Proof sketch]
We make two modifications to the algorithm in \Cref{sec:four-agents-computation}.

First, we include all possible bundle values in each agent's threshold set. Note that these sets may now be exponentially large. However, since they are finite, the same potential functions guarantee that the algorithm still terminates. 

A bundle $B$ now constitutes an improvement over $S$ if and only if $v_4(B)>v_4(S)$ or $S\subsetneq B$. By monotonicity of $v_4$, every superset of an improvement is also an improvement.
Furthermore, upon termination, we have $\rho_4(A_j)<p$ for every $j\in[3]$. Since every possible bundle value of agent $4$ is a threshold, we must have
\[
    \rho_4(A_j)\leq v_4(S)
    \qquad\text{for every }j\in[3].
\]
Thus, agent $4$ is \EFX{}-satisfied. 

Second, for each agent $i\in[3]$, we replace $D_i$ by $R_i$ in the fairness comparisons.
Recall that, when transferring a good $g$ from $H+g$ to $S$, we need to ensure that agent $i$ continues to satisfy the comparison with $S+g$.
For $|H|\geq3$, observe that $R_i(H+g)\geq R_i(H)+v_i(g).$
Indeed, each of the three largest deletion values of $H$ increases by $v_i(g)$ upon adding $g$. Thus, whenever $R_i(H)>v_i(S)$, we have $R_i(H+g)>v_i(S)+v_i(g)\geq R_i(S+g).$
Since no singleton constitutes an improvement over $S$, we need to impose the additional comparison with $S+g$ only when $|H|=2$.

It remains to show that the averaging argument in \Cref{sec:four-agents-computation} continues to hold. Recall that we used $D_e(W_0+g)>1$ to identify a good $x\in W_0$ such that
\[
    1-v_e(W_0-x+g)<\frac{d_0}{2},
\]
where $v_e(W_0)=1+d_0$ and agent $e$'s current utility is normalized to one.

In the modified construction, we show that $|W_0|\ge 2$ and $R_e(W_0+g)>1$ whenever this exchange is needed.
Let $x$ be a least-valued good in $W_0$ according to agent $e$.

Suppose that $v_e(W_0-x+g)\leq 1-d_0/2$.
Then removing any good other than $g$ from $W_0+g$ leaves a bundle worth at most $1-d_0/2$ to agent $e$. Since removing $g$ leaves a bundle worth $1+d_0$, we have
\[
    R_e(W_0+g)
    \leq\frac{1}{3}\left(1+d_0+
    2\left(1-\frac{d_0}{2}\right)\right)=1,
\]
a contradiction.

The complete proof appears in \Cref{app:stronger-existence}.
\end{proof}

\section{Two Valuation Types}
\label{sec:two-types}

We now consider instances with an arbitrary number of agents but at most two additive valuation types.
The existence of \EFX{} allocations in this setting was established by \citet{Mahara2020}. We show that a complete \EFR{} allocation can be computed in strongly polynomial time. In fact, as in the three-agent setting, we can complete any partial \EFR{} allocation without decreasing the utility of any agent.

For an integer $L\ge1$, we say that an allocation \emph{passes $B_L$} if every agent $i\in N$ passes the test $B_{i,L}$ of Section~\ref{sec:tests}. Thus an allocation passes $B_1$ if and only if it is EFR. We call the bundle that an agent currently owns her \emph{holding}.

\begin{theorem}\label{thm:two-types}
Let $L\ge1$ be an integer. Given an instance with at most two additive valuation types and a partial allocation that passes $B_L$, a deterministic algorithm computes a complete allocation that passes $B_L$ and gives every agent at least her initial utility. For $m\ge2$ it uses
\[
O\bigl(nm+Lm^{4}\log^{3}(m+1)\bigr)
\]
arithmetic operations and comparisons. If the singleton values are integers bounded by a polynomial in $m$, the bound improves to $O(nm+Lm^{3}\log^{3}(m+1))$. In particular, the final allocation is EFR and satisfies EFX up to a factor of $1-\frac1{2L}$.
\end{theorem}

For every fixed $L$, the algorithm is strongly polynomial. This includes EFR, where $L=1$. For $L>1$, the given allocation must pass $B_L$; it is not enough that it is EFR. For $\varepsilon\in(0,1)$, we can start from the empty allocation and choose $L=\lceil 1/(2\varepsilon)\rceil$. This gives a complete allocation that is EFR and $(1-\varepsilon)$-EFX using $O\bigl(nm+\frac1\varepsilon m^{4}\log^{3}(m+1)\bigr)$ operations.

The algorithm can start from the empty allocation, which passes every test. It works in rounds. Each round considers one agent of minimum normalized utility from each type and one unallocated good, and it changes no other holding. We first show that this local view is sufficient (Section~\ref{sec:representatives}). We then describe how goods are deleted from a bundle until no agent fails the test against it (Section~\ref{sec:pruning}) and give the algorithm (Section~\ref{sec:two-type-algorithm}). The number of rounds is bounded in Section~\ref{sec:counting}. The idea is that an agent who receives a large bundle keeps it until the minimum utility of her type has caught up, and only few agents can hold large bundles at the same time.

\subsection{Two Representatives}\label{sec:representatives}
If $n=1$, we allocate all goods to the single agent. Henceforth, assume that $n\ge2$.

Since multiplying an agent's valuation by a positive constant preserves both the fairness and the utility comparisons of interest, we normalize each non-zero valuation by dividing it by its largest singleton value. Consequently, agents of the same type have identical valuations.

Let $N_a$ and $N_b$ denote the sets of agents with valuations $a$ and $b$, respectively. We may assume that both sets are non-empty. Indeed, if all agents have identical valuations, we partition them arbitrarily into two non-empty groups and let $a=b$. In this case, we still treat $a$ and $b$ as two different types. In particular, their representatives can have different utilities, and a sum over $i\in\{a,b\}$ has two terms.

Consider a partial allocation that passes $B_L$. In each of the two groups we choose an agent of minimum utility, the \emph{representative} of that type. Ties are broken by a fixed rule.  Throughout, $X$ and $Y$ are the holdings of the representatives of types $a$ and $b$, and
\[
p=a(X),\qquad q=b(Y)
\]
are their utilities, the \emph{floors} of the two types. We also write $\varphi_a=p$ and $\varphi_b=q$.

We say that an agent of type $i$ \emph{accepts} a bundle $Z$ if her utility is at least $B_{i,L}(Z)$, and that she \emph{rejects} it otherwise. A type accepts or rejects $Z$ if its representative does. A bundle $Z$ is \emph{safe} if both types accept it, that is, if
\begin{equation}\label{eq:safe}
B_{a,L}(Z)\le p\qquad\text{and}\qquad B_{b,L}(Z)\le q .
\end{equation}
Every other agent then accepts $Z$ as well, since she has the same valuation as the representative of her type and at least the same utility.

Let $g$ be an unallocated good. The sets $X$, $Y$ and $\{g\}$ are pairwise disjoint, and we write
\[
X+g=X\cup\{g\},\qquad Y+g=Y\cup\{g\},\qquad XY+g=X\cup Y\cup\{g\}
\]
for their unions. Similarly, $U-g=U\setminus\{g\}$ denotes the bundle $U$ without the good $g$.

\begin{lemma}\label{lem:local}
Every holding of the current allocation is safe. Moreover, let $X',Y'\subseteq XY+g$ be disjoint safe bundles with $a(X')\ge p$ and $b(Y')\ge q$. If the representatives receive $X'$ and $Y'$ in place of $X$ and $Y$, and the other goods of $XY+g$ become unallocated, then the new allocation passes $B_L$ and no agent's utility decreases.
\end{lemma}
\begin{proof}
Let $Z$ be a holding. If the representative of type $a$ does not own $Z$, she passes the test against it, so $B_{a,L}(Z)\le p$. If she owns it, then $Z=X$ and $B_{a,L}(X)\le\rho_a(X)\le a(X)=p$. The argument for type $b$ is the same, so $Z$ is safe.

After the replacement, every agent of type $a$ has utility at least $p$ and every agent of type $b$ has utility at least $q$. Each holding is either an old one or one of $X',Y'$, and hence satisfies \eqref{eq:safe} for the old floors $p$ and $q$. Therefore the new allocation passes $B_L$. Only the representatives changed their holdings, and neither of them lost utility.
\end{proof}

By Lemma~\ref{lem:local}, a round only has to find two disjoint safe bundles in $XY+g$ that are worth at least $p$ to $a$ and at least $q$ to $b$.

\subsection{Pruning}\label{sec:pruning}

When an unallocated good is added to a holding, the resulting bundle need not be safe. In this case, the algorithm deletes goods from the bundle until it is safe again. We call this procedure \emph{pruning}.

Let $Z$ be a bundle. While $Z$ is not safe, the procedure $\Prune(Z)$ selects a type $i\in\{a,b\}$ that rejects $Z$ and deletes from $Z$ a good of minimum value for type $i$. If both types reject $Z$, then type $a$ is selected. Ties between goods are broken according to a fixed order. The procedure returns a pair
\[
\Prune(Z)=(U,w),
\]
where $U$ is the final bundle and $w$ is the type that causes the last deletion. We call $w$ the \emph{winner} and say that $w$ \emph{wins} the bundle $U$. If $Z$ is already safe, then no good is deleted and there is no winner, and we write $w=\bot$. When only the bundle matters, we write $\pruneset(Z)$ for the first component $U$. For every good $x\in M$ we have $B_{a,L}(\{x\})=B_{b,L}(\{x\})=0$, and hence the singleton $\{x\}$ is safe. Consequently, if $Z\neq\emptyset$, then the procedure terminates after at most $|Z|-1$ deletions, and $\pruneset(Z)\neq\emptyset$.

\begin{lemma}\label{lem:winner}
Let $\Prune(Z)=(U,w)$ with $w\ne\bot$, and let $Z^{*}$ denote the bundle just before the last deletion. Then $|Z^{*}|\ge2$ and $|U|=|Z^{*}|-1$. Moreover,
\begin{equation}\label{eq:winner}
\begin{aligned}
p&<B_{a,L}(Z^{*})\le\rho_a(Z^{*})=a(U) &&\text{if }w=a,\\
q&<B_{b,L}(Z^{*})\le\rho_b(Z^{*})=b(U) &&\text{if }w=b.
\end{aligned}
\end{equation}
\end{lemma}
\begin{proof}
Suppose that type $a$ is the winner; the proof for type $b$ is the same with $q$ in place of $p$. Type $a$ causes the last deletion, so it rejects $Z^{*}$, that is, $B_{a,L}(Z^{*})>p$. It follows that $|Z^{*}|\ge2$, because a single good is safe. The inequality $B_{a,L}(Z^{*})\le\rho_a(Z^{*})$ holds for every bundle by the definition of $B_{a,L}$. Finally, $U$ is obtained from $Z^{*}$ by removing a good of minimum value for type $a$. Therefore $|U|=|Z^{*}|-1$ and $a(U)=\rho_a(Z^{*})$.
\end{proof}

The bundle $\pruneset(Z)$ is safe by construction. By Lemma~\ref{lem:winner}, the representative of the winning type also strictly prefers it to her current holding. This need not be true for a type that causes only an earlier deletion. The algorithm uses both properties: it prunes $X+g$ and $Y+g$, and the winners of the two prunings determine how the goods are reassigned. The size of $U$ and the inequalities in \eqref{eq:winner} are used again in Section~\ref{sec:counting}, where we bound the number of rounds.

\subsection{The Algorithm}\label{sec:two-type-algorithm}
\begin{figure}[t]
\centering
\begin{tikzpicture}[x=1cm,y=1cm,font=\small]
\foreach \x/\w/\s/\t in {0/2.6/12/{$X\setminus U$},2.6/2.2/38/{$U-g$},4.8/1.1/0/{$g$},5.9/2.2/12/{$V-g$},8.1/2.6/38/{$Y\setminus V$}}
  \filldraw[fill=black!\s,draw=black!75] (\x,0) rectangle ++(\w,0.7) node[pos=.5]{\t};
\draw[decorate,decoration={brace,amplitude=5pt}] (0,0.82)--(4.8,0.82) node[midway,above=5pt]{$X$};
\draw[decorate,decoration={brace,amplitude=5pt}] (5.9,0.82)--(10.7,0.82) node[midway,above=5pt]{$Y$};
\draw[decorate,decoration={brace,mirror,amplitude=5pt}] (2.6,-0.12)--(5.87,-0.12) node[midway,below=5pt]{$U$, won by $b$};
\draw[decorate,decoration={brace,mirror,amplitude=5pt}] (4.83,-0.85)--(8.1,-0.85) node[midway,below=5pt]{$V$, won by $a$};
\end{tikzpicture}
\caption{The conflict resolved in steps 4--7. Both bundles $U$ and $V$ contain the unallocated good $g$. In step~7, before pruning, the representative of $a$ receives the two light parts, the representative of $b$ receives the two dark parts, and $g$ stays unallocated.}\label{fig:conflict}
\end{figure}
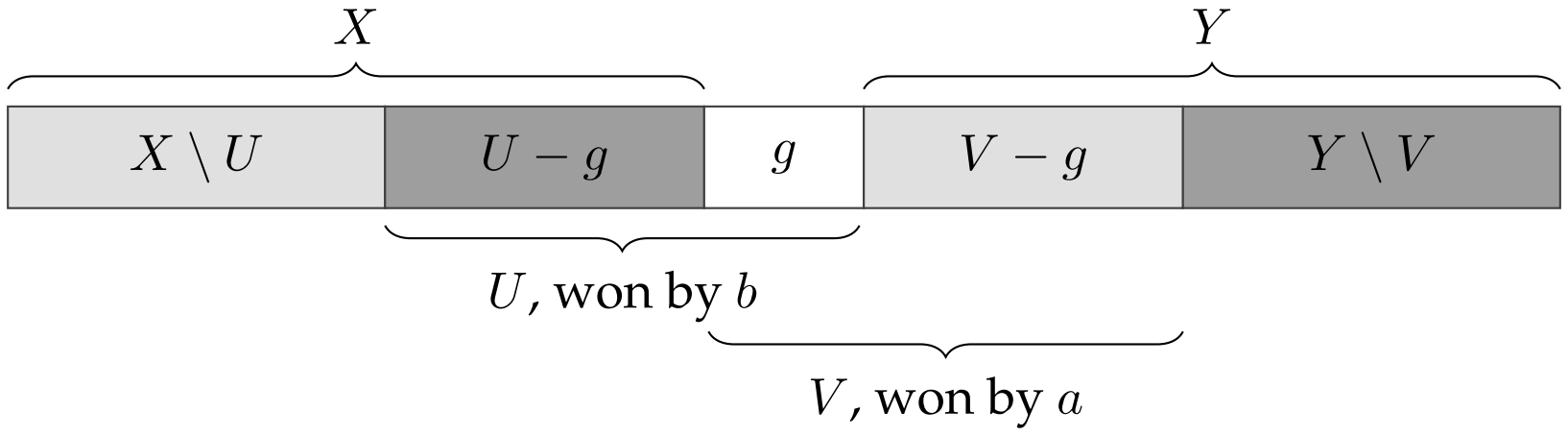

A round first tries to add the unallocated good $g$ to $X$ or to $Y$. If neither $X+g$ nor $Y+g$ is safe, we prune both and obtain
\[
(U,i)=\Prune(X+g),\qquad (V,j)=\Prune(Y+g).
\]
If $i=a$ or $j=b$, then this type can take the bundle it won. Otherwise $i=b$ and $j=a$, that is, $b$ wins $U$ and $a$ wins $V$, so each representative wants a bundle that comes from the other side. They can exchange, unless $U$ and $V$ intersect. Since $X\cap Y=\emptyset$, the only good they can share is $g$. We call this case a \emph{conflict}. Steps 4--7 of Algorithm~\ref{alg:two-types} resolve it. Step~7 leaves $g$ unallocated and exchanges only the parts of $U$ and $V$ that came from the old holdings (Figure~\ref{fig:conflict}).

\begin{algorithm}[t]
\caption{Completion for two valuation types (EFR for $L=1$)}\label{alg:two-types}
\textbf{Input:} a partial allocation that passes $B_L$, with agents of types $a$ and $b$.\\
\textbf{Repeat} while an unallocated good remains: let g be the first unallocated good in a fixed order. Select the representatives, with holdings $X,Y$ and floors $p,q$. Go through steps 1--7 in this order until a pair of bundles is assigned. This ends the round. To \emph{assign} a pair means that its first bundle becomes the holding of the representative of type $a$, its second bundle becomes the holding of the representative of type $b$, and all other goods of $XY+g$ become unallocated.
\begin{enumerate}[label=\arabic*:,ref=\arabic*,itemsep=2pt,topsep=4pt,leftmargin=2.2em]
\item If $X+g$ is safe, assign $(X+g,\,Y)$. If $Y+g$ is safe, assign $(X,\,Y+g)$.
\item Let $(U,i)=\Prune(X+g)$ and $(V,j)=\Prune(Y+g)$. If $i=a$, assign $(U,Y)$. If $j=b$, assign $(X,V)$.
\item If $U\cap V=\emptyset$, assign $(V,U)$.
\item If $a(Y)\ge p$, assign $(Y,U)$. If $b(X)\ge q$, assign $(V,X)$.
\item If $a(U)\ge p$, let $(C,w)=\Prune((XY+g)\setminus U)$. Assign $(C,U)$ if $w=a$, and $(U,C)$ otherwise.
\item If $b(V)\ge q$, let $(C,w)=\Prune((XY+g)\setminus V)$. Assign $(V,C)$ if $w=b$, and $(C,V)$ otherwise.
\item Let $X'=(X\setminus U)\cup(V-g)$ and $Y'=(Y\setminus V)\cup(U-g)$. Assign $(\pruneset(X'),\pruneset(Y'))$.
\end{enumerate}
\textbf{Output:} the complete allocation.
\end{algorithm}

\begin{lemma}\label{lem:round}
In every round, the representatives of types $a$ and $b$ receive disjoint safe bundles contained in $XY+g$ that are worth at least $p$ to $a$ and at least $q$ to $b$, respectively.
\end{lemma}
\begin{proof}
Every assigned bundle is an old holding, the result of a pruning, or a bundle that step~1 has tested. All of these are safe, the old holdings by Lemma~\ref{lem:local}. It remains to check disjointness and the two floors.

\emph{Steps 1 and 2.} Appending a good decreases no value, so step~1 is correct. Suppose that step~1 does not apply. Then both prunings delete at least one good and have a winner. If $a$ wins $U$, then $a(U)>p$ by Lemma~\ref{lem:winner}, and $U\subseteq X+g$ is disjoint from $Y$. The case that $b$ wins $V$ is symmetric. If step~2 does not apply either, then $b$ wins $U$ and $a$ wins $V$, so
\begin{equation}\label{eq:crossed}
b(U)>q\qquad\text{and}\qquad a(V)>p .
\end{equation}

\emph{Steps 3 and 4.} Step~3 is correct by \eqref{eq:crossed}. If it does not apply, then $U\cap V=\{g\}$. In step~4, the bundles $Y$ and $U$ are disjoint because $U\subseteq X+g$, and they reach the floors by the condition of the step and \eqref{eq:crossed}. The pair $(V,X)$ is symmetric.

\emph{Steps 5 and 6.} In step~5 we have $a(U)\ge p$ and $b(U)>q$, so $U$ reaches both floors. The bundle $C$ is contained in the complement $(XY+g)\setminus U$ and hence disjoint from $U$. If $a$ wins $C$, then $a(C)>p$. If $b$ wins $C$, then $b(C)>q$. If there is no winner, then $C$ is the whole complement. It contains $Y$, because $U\subseteq X+g$, and hence $b(C)\ge q$. In each case the assigned pair reaches the floors. Step~6 is symmetric; there the complement contains $X$.

\emph{Step 7.} If the algorithm reaches this step, then \eqref{eq:crossed} holds, $U\cap V=\{g\}$, and
\begin{equation}\label{eq:failed}
a(Y)<p,\qquad b(X)<q,\qquad a(U)<p,\qquad b(V)<q .
\end{equation}
The sets $X\setminus U$ and $U-g$ partition $X$, and the sets $Y\setminus V$ and $V-g$ partition $Y$. Hence $X'$ and $Y'$ are disjoint. The value of $g$ cancels in
\begin{align}
a(X')&=a(X)-a(U-g)+a(V-g)=p+a(V)-a(U)>a(V)>p,\label{eq:exchange-a}\\
b(X')&=b(X)-b(U-g)+b(V-g)=b(X)+b(V)-b(U)<b(X)<q,\label{eq:exchange-b}
\end{align}
where we used $a(U)<p$ in the first line and $b(V)<q<b(U)$ in the second. By \eqref{eq:exchange-b}, type $b$ accepts $X'$ and each of its subsets. So only type $a$ can reject during $\Prune(X')$. If it does, it is the winner, and $a(\pruneset(X'))>p$ by Lemma~\ref{lem:winner}. Otherwise $\pruneset(X')=X'$, and $a(X')>p$ by \eqref{eq:exchange-a}. Exchanging the roles of $a$ and $b$ gives $b(Y')>b(U)>q$, $a(Y')<p$ and $b(\pruneset(Y'))>q$.
\end{proof}

The following example shows step~7 at work.

\begin{example}\label{ex:exchange}
Consider two agents, one of each type. Let $L=1$, $X=\{x_1,x_2,x_3\}$ and $Y=\{y_1,y_2\}$, with the following singleton values.
\begin{center}
\begin{tabular}{lcccccc}
\toprule
 & $x_1$ & $x_2$ & $x_3$ & $y_1$ & $y_2$ & $g$\\
\midrule
$a$ & 3 & 2 & 6 & 7 & 3 & 7\\
$b$ & 3 & 0 & 1 & 0 & 5 & 4\\
\bottomrule
\end{tabular}
\end{center}
The floors are $p=11$ and $q=5$. The allocation is EFR, since $D_a(Y)=5\le p$ and $D_b(X)=\frac83\le q$. When we prune $X+g$, type $a$ deletes $x_2$ and then type $b$ deletes $x_3$, so $b$ wins $U=\{x_1,g\}$. When we prune $Y+g$, type $a$ deletes $y_2$ and wins $V=\{y_1,g\}$. Both bundles contain $g$. Moreover, $a(Y)=a(U)=10<p$ and $b(X)=b(V)=4<q$, so steps 1--6 do not apply. Step~7 forms $X'=\{x_2,x_3,y_1\}$ and $Y'=\{x_1,y_2\}$. Both bundles are already safe, so they are assigned without further deletions, and the utilities increase from $(11,5)$ to $(15,8)$. In the next round, step~1 appends $g$ to $Y'$, and the allocation is complete with utilities $(15,12)$.
\end{example}

The next example shows that a larger value of $L$ can lead to an allocation that is closer to EFX.

\begin{example}\label{ex:larger-L}
Agents $1$ and $2$ have type $a$ and agent $3$ has type $b$, with the following singleton values.
\begin{center}
\begin{tabular}{lccccccc}
\toprule
 & 1 & 2 & 3 & 4 & 5 & 6 & 7\\
\midrule
$a$ & 1 & 2 & 9 & 5 & 9 & 2 & 4\\
$b$ & 3 & 6 & 1 & 8 & 2 & 8 & 8\\
\bottomrule
\end{tabular}
\end{center}
We start from the empty allocation. In every round we choose the unallocated good with the smallest index, and we break all ties between agents and between goods by the smallest index. For $L=1$ the algorithm computes the bundles $\{2,5\}$, $\{1,3,7\}$, $\{4,6\}$ with utilities $11,14,16$. This allocation is EFR but not EFX, since $\rho_a(\{1,3,7\})=13>11$. For $L=2$ it computes $\{4,5\}$, $\{1,3,7\}$, $\{2,6\}$ with utilities $14,14,14$, and this allocation is EFX.
\end{example}

\subsection{Counting the Rounds}\label{sec:counting}
By Lemmas~\ref{lem:local} and~\ref{lem:round} the allocation always passes $B_L$ and no utility decreases. It remains to bound the number of rounds. Some rounds return goods to the pool of unallocated goods, so the size of this pool alone is not a measure of progress. We use the thresholds of Lemma~\ref{lem:thresholds} instead. They appear only in the analysis.

For each type $i\in\{a,b\}$ and each bundle size $s\in\{2,\dots,m\}$, let $\Theta_{i,s}$ denote the set of thresholds constructed in Appendix~\ref{app:threshold-construction} for valuation $i$ and bundles of size $s$. (The index called $q$ in that appendix is equal to $s-1$. It is not the floor $q=b(Y)$.) Recall that
\[
\Theta_{i,s}\cap[B_{i,L}(Z),\rho_i(Z)]\neq\emptyset\qquad\text{for every }Z\subseteq M\text{ with }|Z|=s.
\]
If type $i$ wins a pruning and $s=|Z^{*}|$, then by \eqref{eq:winner} there is a threshold $\theta\in\Theta_{i,s}$ with
\begin{equation}\label{eq:certificate}
\varphi_i<B_{i,L}(Z^{*})\le\theta\le\rho_i(Z^{*}),
\end{equation}
where $\varphi_i$ is the floor of type $i$ at the start of the round. The first inequality is \eqref{eq:winner}. We fix one such $\theta$ and call $(i,s,\theta)$ the \emph{triple} of this pruning.

\paragraph{Gains.} We call a round \emph{absorbing} if it ends in step~5 or~6 and the pruning that gives $C$ has no winner. An absorbing round assigns all goods of $XY+g$. Any other round is a \emph{gain} if some type $i$ wins a pruning in this round, with last rejected bundle $Z^{*}$, and the representative of type $i$ receives a bundle that has at least $|Z^{*}|-1$ goods and is worth at least $\rho_i(Z^{*})$ to her. We charge the gain to the triple of one such pruning. Thus an absorbing round is never counted as a gain.

\begin{lemma}\label{lem:gains}
Every round that does not end in step~1 is either a gain or an absorbing round.
\end{lemma}
\begin{proof}
In steps 2--4, and in steps 5 and~6 if the pruning that gives $C$ has a winner, some representative receives a bundle that her type has won. By Lemma~\ref{lem:winner} such a round is a gain. Consider step~7. If $\Prune(X')$ has a winner, this winner is $a$, and its representative receives $\pruneset(X')$. Otherwise she receives $X'$. Let $Z^{*}$ be the last bundle rejected in $\Prune(Y+g)$, which $a$ won. Then $a(X')>a(V)=\rho_a(Z^{*})$ by \eqref{eq:exchange-a}. Moreover $X\setminus U\ne\emptyset$, since $a(U)<p=a(X)$, and therefore $|X'|\ge1+|V-g|=|V|=|Z^{*}|-1$. The round is a gain in both cases.
\end{proof}

\begin{lemma}\label{lem:packing}
At most $m/(s-1)$ gains are charged to one triple $(i,s,\theta)$.
\end{lemma}
\begin{proof}

Consider the first $k$ gains charged to $(i,s,\theta)$. We show that $k\le m/(s-1)$. By \eqref{eq:certificate}, a gain is charged to this triple only in a round that starts with $\varphi_i<\theta$. The representative of type $i$ then receives at least $s-1$ goods and reaches utility at least $\theta$. As long as $\varphi_i<\theta$, she does not have minimum utility in her group. So she is not selected as representative again, and she keeps her holding.

The floor $\varphi_i$ never decreases, so $\varphi_i<\theta$ holds at the start of each of the $k$ rounds and at all times before the last of them. Hence the $k$ agents who receive these bundles are distinct, and just after the $k$-th gain all of them still hold their bundles. The bundles are pairwise disjoint, and each of them has at least $s-1$ goods. Since there are only $m$ goods, we obtain $k(s-1)\le m$, that is, $k\le m/(s-1)$.
\end{proof}

\paragraph{Absorbing rounds.} In an absorbing round of step~5, the bundle $U$ was won by type $b$ but goes to the representative of type $a$. Lemma~\ref{lem:packing} does not cover this round. To count such rounds, we \emph{mark} the agent who receives $U$ with the triple $(b,s,\theta)$ of $\Prune(X+g)$. By \eqref{eq:winner} and \eqref{eq:certificate}, her new holding $U$ is worth at least $\theta$ to type $b$. Symmetrically, in an absorbing round of step~6 we mark the agent of type $b$ who receives $V$ with the triple of $\Prune(Y+g)$, which has type $a$. A mark with triple $(i,s,\theta)$ is \emph{live} as long as the floor of type $i$ is below $\theta$. The floor of type i can reach $\theta$ already in the round that creates the mark. We record this mark as well, although it is never live. In every gain we erase the live marks of both representatives before their holdings change.

\begin{lemma}\label{lem:marks}
Suppose that an agent is marked with the triple $(i,s,\theta)$, and consider the time from this round until the mark is erased or the floor of type $i$ reaches $\theta$, whichever comes first.
\begin{enumerate}[label=(\roman*),ref=(\roman*),itemsep=1pt,topsep=3pt]
\item\label{it:marks-steps} Every later round that starts within this time and has the agent as a representative ends in one of the steps 1--4.
\item\label{it:marks-goods} Unless the mark is erased, the agent holds at least $s-1$ goods throughout this time, including the moment at which the floor of type $i$ reaches $\theta$.
\end{enumerate}
In particular, no agent carries two live marks at the same time.
\end{lemma}
\begin{proof}
By symmetry let $i=b$, so that the agent has type $a$. When she was marked, she received a bundle $U=\pruneset(X+g)$ won by $b$. By Lemma~\ref{lem:winner} and \eqref{eq:certificate}, $U$ has $s-1$ goods and $b(U)=\rho_b(Z^{*})\ge\theta$. We show by induction over the later rounds that she keeps all goods of $U$ until the mark is erased or the floor of type $b$ reaches $\theta$. Rounds in which she is not a representative do not change her holding. Consider a round that starts while the mark is live and in which she is the representative of type $a$, with holding $X\supseteq U$. Then $b(X)\ge\theta>q$. So the second condition of step~4 is satisfied, and the round ends in step~4 at the latest. This proves \ref{it:marks-steps}. If it ends in step~1, her holding loses no good. If it ends in one of the steps 2--4, the round is a gain and the mark is erased. This proves~\ref{it:marks-goods}. Finally, marks are given only in steps 5 and~6, and by \ref{it:marks-steps} an agent with a live mark does not take part in these steps.
\end{proof}
\paragraph{The total count.} We now sum these bounds over all triples. By Lemma~\ref{lem:winner}, the size $s=|Z^{*}|$ is at least $2$, and it is at most $m$. For a fixed type $i$ and a fixed size $s$, there are $|\Theta_{i,s}|$ triples $(i,s,\theta)$, one for each threshold $\theta\in\Theta_{i,s}$. By Lemma~\ref{lem:packing}, at most $m/(s-1)$ gains are charged to each of them. Every gain is charged to exactly one triple. Summing over both types and all sizes, we see that the number of gains is at most
\begin{equation}\label{eq:omega}
W=\sum_{i\in\{a,b\}}\ \sum_{s=2}^{m}
\underbrace{|\Theta_{i,s}|}_{\text{triples for }i,s}\cdot
\underbrace{\frac{m}{s-1}}_{\text{gains per triple}} .
\end{equation}
The proof of the next lemma shows that, for each triple, at most $m/(s-1)$ marks are never erased. So the number of these marks is at most $W$ as well. This is why the single quantity $W$ controls all rounds that do not end in step~1.

\begin{lemma}\label{lem:rounds}
At most $4W$ rounds do not end in step~1. In total there are at most $m(4W+1)+4W$ rounds.
\end{lemma}
\begin{proof}
Consider the first $T$ rounds of the execution, or all rounds if there are fewer than $T$. We prove the bounds for these rounds. Since the bounds do not depend on $T$, they also show that the algorithm stops.

By \eqref{eq:omega} there are at most $W$ gains. Each absorbing round creates one mark. By Lemma~\ref{lem:marks} each representative carries at most one live mark, so a gain erases at most two marks. Hence at most $2W$ marks are erased.

Now fix a triple $(i,s,\theta)$ and consider the marks with this triple that are never erased. By \eqref{eq:certificate} they are created in rounds that start with the floor of type $i$ below $\theta$. These marks belong to distinct agents. Indeed, take two of them. The earlier mark is still live when the round that creates the later one starts. By Lemma~\ref{lem:marks}\ref{it:marks-steps}, its agent is not a representative in that round, because the round ends in step~5 or~6. So the later mark is given to a different agent.

Consider the first moment at which the floor of type $i$ is at least $\theta$, or the end of the $T$ rounds if there is no such moment. By Lemma~\ref{lem:marks}\ref{it:marks-goods}, each of these agents holds at least $s-1$ goods at this moment. Since their holdings are pairwise disjoint, there are at most $m/(s-1)$ such marks. Summing over all triples, we find at most $W$ marks that are never erased. Therefore there are at most $3W$ absorbing rounds, and by Lemma~\ref{lem:gains} at most $4W$ rounds do not end in step~1.

Every round that ends in step~1 assigns a good and returns none to the pool. So at most $m$ such rounds are consecutive, and there are at most $m(4W+1)$ of them.
\end{proof}

\subsection{Proof of Theorem~\ref{thm:two-types}}\label{sec:two-type-proof}

If $m\le1$, any agent can receive the unallocated good, if there is one, so let $m\ge2$. By Lemmas~\ref{lem:local}, \ref{lem:round} and~\ref{lem:rounds} the algorithm stops with a complete allocation that passes $B_L$, and no agent has lost utility. The statement about \EFX{} follows from the inequality $B_{i,L}(Z)\ge(1-\frac1{2L})\rho_i(Z)$ in Section~\ref{sec:tests}. It remains to bound the number of operations.

\emph{Number of rounds.} By the construction in Appendix~\ref{app:threshold-construction}, for every $i\in\{a,b\}$ and $s\in\{2,\dots,m\}$, we have
\[
|\Theta_{i,s}|=O(Lm^{2}\log(m+1)).
\]
Since $\sum_{s=2}^{m}1/(s-1)=O(\log(m+1))$, we obtain
\[
W=O\bigl(Lm^{2}\log(m+1)\bigr)\cdot m\sum_{s=2}^{m}\frac1{s-1}=O\bigl(Lm^{3}\log^{2}(m+1)\bigr).
\]

\emph{Preprocessing.} Normalizing the valuations and partitioning the agents into the two valuation types, as described in Section~\ref{sec:representatives}, takes $O(nm)$ arithmetic operations and comparisons. We sort the goods once for $a$ and once for $b$. At most $m$ agents have a non-empty holding. In each group we keep these agents in a heap ordered by utility and the agents with empty holdings in a list. The representative is taken from the list if it is non-empty, and from the top of the heap otherwise. For each non-empty holding we store its size and, for each of the two types, its value and the minimum value of its goods.

\emph{Rounds that end in step 1.} From the stored numbers we obtain $B_{a,L}$ and $B_{b,L}$ of $X+g$ and $Y+g$ with $O(1)$ operations. Updating the heaps takes $O(\log(m+1))$ operations.

\emph{All other rounds.} During a pruning we keep, in each of the two sorted orders, a pointer to the first good that is still in the bundle. The pointers only move forward, and after each deletion the two tests are updated with $O(1)$ operations. So a pruning takes $O(m)$ operations in total, although it may delete many goods. A round contains at most four prunings, and the new holdings and the pool are formed with $O(m)$ operations.

By Lemma~\ref{lem:rounds} the total number of operations is
\[
O(nm)+O(mW)\cdot O(\log(m+1))+O(W)\cdot O(m)=O\bigl(nm+Lm^{4}\log^{3}(m+1)\bigr).
\]
If the singleton values are polynomially bounded integers, then the ratio of the largest to the smallest positive difference between singleton values, whenever such differences exist, is polynomially bounded in $m$. Normalization preserves this ratio. By Appendix~\ref{app:threshold-construction}, we therefore have
\[
|\Theta_{i,s}|=O(Lm\log(m+1)).
\]
Consequently, $W=O(Lm^{2}\log^{2}(m+1))$, and the running time improves to $O(nm+Lm^{3}\log^{3}(m+1))$.

For rational input, all normalized values of one type have a common denominator of polynomial encoding length. Hence all intermediate quantities have polynomial encoding length.

\section{Conclusion and Future Directions}
\label{sec:conclusion}

In this work, we study the computational advantages of \EFR{} as compared to \EFX{}. We give strongly polynomial algorithms for computing complete \EFR{} allocations in several settings where the existence of \EFX{} allocations is known. A common technique in our algorithms is the discretization of the utility space that exploits the gap between \EFR{} and \EFX{} to bound the number of iterations.

A natural question is whether we can apply this discretization technique more generally. In particular, can we systematically transform existence proofs for \EFX{} into polynomial-time algorithms for computing \EFR{} allocations? Beyond computation, it would also be interesting to explore whether the relaxation from \EFX{} to \EFR{} allows for stronger existence guarantees, for example, does a complete \EFR{} allocation always exist for five additive agents?



\section*{AI Usage Disclosure}
The theoretical results were derived with assistance from GPT-6.3 Astra with guidance from the authors over many rounds of interactions. The authors provided intuition and guidance, and verified the results.
In this version of the paper, several sections were written by the authors, while some proofs remain AI written. We will soon post an updated version with human-written exposition throughout.


\bibliographystyle{plainnat}
\bibliography{References}


\clearpage

\appendix
\begin{center}
    \Large{\textbf{Appendix}}
\end{center}

\section{Details of the Four-Agent Algorithm}\label{app:four-details}

We establish the guarantees of the two subroutines in \Cref{alg:four-agents}. We first derive the properties of the strengthened condition used by both subroutines. We present \textsc{Improve} first since its input requirements determine what \textsc{Allocate} must maintain. We conclude with a detailed analysis of the operation count, tie-breaking and encoding length.

\subsection{Properties of the Strengthened
\EFR{} Condition}
\label{sec:transfers}

Recall that agent $i$ is \EFR{}-satisfied with respect to the bundle $A_j$ if and only if $v_i(A_i)\geq D_i(A_j)$. We begin by obtaining an analogous characterization of the strengthened \EFR{} condition introduced in \Cref{def:strengthened-EFR}.

Throughout this subsection, we fix the bundle $S$ assigned to agent $4$ at the beginning of a phase and the corresponding threshold $p$.

Consider an agent $i\in[3]$ and a bundle $B\subseteq M$. In addition to the ordinary \EFR{} requirement with respect to $B$, we account for the possible transfer of a good $g$ from $B$ to $S$ whenever $B\setminus S$ contains a bundle $J+g$ such that $J$ constitutes an improvement over $S$ and $D_i(J)>v_i(S)$.

Accordingly, we define
\begin{equation}\label{eq:h}
    h_i(B)\coloneqq
    \max\left(
    \{D_i(B)\}\cup
    \left\{
    D_i(S+g):
    \begin{array}{l}
        J+g\subseteq B\setminus S,\\
        v_4(J)\geq p,\text{ and}\\
        D_i(J)>v_i(S)
    \end{array}
    \right\}
    \right),
\end{equation}
where the maximum is taken over all such pairs $(J,g)$ with $g\notin J$.

We say that agent $i$ \emph{accepts} a bundle $B$ if $v_i(A_i)\geq h_i(B)$.

Observe that, for a fixed good $g\in B\setminus S$, it suffices to consider $J=(B\setminus S)-g$ in \eqref{eq:h}. Indeed, if some subset of $(B\setminus S)-g$ satisfies the two inequalities in \eqref{eq:h}, then so does $(B\setminus S)-g$ by the monotonicity of $v_4$ and $D_i$.

Furthermore, $h_i(S)=D_i(S)$. Thus, it follows from \Cref{def:strengthened-EFR} that an allocation $A$ with $A_4=S$ satisfies the strengthened \EFR{} condition if and only if
\[
    v_i(A_i)\geq h_i(A_j)
    \qquad\text{for every }i\in[3]
    \text{ and }j\in[4]\setminus\{i\}.
\]

For instance, consider \Cref{ex:four-agents-improvement}. The only good in $A_3$ whose removal leaves a bundle worth at least $p$ to agent $4$ is $g$. Taking $J=A_3-g$ in \eqref{eq:h}, we obtain
$ h_1(A_3)=\max\{D_1(A_3),D_1(S+g)\}
    =\max\{40,42\}=42.
$
In particular,
$
    D_1(A_3)=40<h_1(A_3)=42<\rho_1(A_3)=57.
$

\paragraph{Properties of $h_i$.}

We now establish some useful properties of $h_i$.
In particular, we show that the strengthened \EFR{} condition lies between \EFR{} and \EFX{}.

\begin{lemma}\label{lem:extension}
For every agent $i\in[3]$, the function $h_i$ satisfies the following properties.
\begin{enumerate}
    \item[(i)] $h_i$ is monotone.

    \item[(ii)] For every bundle $B\subseteq M$,
    we have $D_i(B)\leq h_i(B)\leq\rho_i(B).$

    \item[(iii)] If no proper subset of a bundle
    $B\subseteq M$ constitutes an improvement
    over $S$, then $h_i(B)=D_i(B)$.

    \item[(iv)] Let $H\subseteq M\setminus S$
    constitute an improvement over $S$ and let
    $g\in M\setminus(S\cup H)$. If
    $D_i(H)>v_i(S)$, then
    $h_i(H+g)\geq h_i(S+g).
    $
\end{enumerate}
\end{lemma}

\begin{proof}
\emph{(i)} Let $B\subseteq B'\subseteq M$.
Every pair $(J,g)$ contributing to the maximum in \eqref{eq:h} for $B$ also contributes to the corresponding maximum for $B'$. Since $D_i(B)\leq D_i(B')$, it follows that $h_i(B)\leq h_i(B')$.

\smallskip

\emph{(ii)} The inequality $D_i(B)\leq h_i(B)$ follows directly from \eqref{eq:h}. Consider any pair $(J,g)$ satisfying the conditions in \eqref{eq:h}. We have
\begin{align*}
    D_i(S+g)
    &\leq v_i(S)+v_i(g)\\
    &<D_i(J)+v_i(g)\\
    &\leq\rho_i(J)+v_i(g)\\
    &\leq\rho_i(J+g)\\
    &\leq\rho_i(B),
\end{align*}
where the penultimate inequality follows by considering the bundle obtained from $J+g$ by removing a least-valued good of $J$ according to agent $i$, and the last inequality follows from the monotonicity of $\rho_i$. Since $D_i(B)\leq\rho_i(B)$, the claim follows.

\smallskip

\emph{(iii)} Every pair $(J,g)$ satisfying the conditions in \eqref{eq:h} gives a proper subset $J$ of $B$ that constitutes an improvement over $S$. If no such subset exists, then $h_i(B)=D_i(B)$.

\smallskip

\emph{(iv)} Since $H$ constitutes an improvement over $S$ and is disjoint from $S$, we have $v_4(H)\geq p$. Furthermore, by assumption, $D_i(H)>v_i(S)$. Thus, taking $J=H$ in \eqref{eq:h}, we obtain $h_i(H+g)\geq D_i(S+g).$ Since $(S+g)\setminus S=\{g\}$, no pair satisfies the conditions in \eqref{eq:h} for the bundle $S+g$. Consequently, $h_i(S+g)=D_i(S+g)$, proving the claim.
\end{proof}

Part (iv) of \Cref{lem:extension} captures the motivation behind strengthening the \EFR{} condition. Under the hypotheses of part (iv), suppose that agent $i$ accepts $H+g$. Then
\[
    v_i(A_i)\geq h_i(H+g)
    \geq\max\{h_i(H),h_i(S+g)\},
\]
where the second inequality follows from parts (i) and (iv) of \Cref{lem:extension}.
Thus, provided that agent $i$ retains her bundle, she accepts both $H$ and $S+g$ upon transferring $g$ from $H+g$ to $S$.

\paragraph{Augmenting the threshold sets.}

Recall from \eqref{eq:four-thresholds} that, for every bundle $B\subseteq M$, the set $\Theta_i$ contains a threshold in the interval $[D_i(B),\rho_i(B)]$. However, since $h_i(B)\geq D_i(B)$, this does not necessarily guarantee the existence of a threshold in the interval $[h_i(B),\rho_i(B)]$.

To this end, for each agent $i\in[3]$, we augment the set $\Theta_i$ as follows.
\[
    \Gamma_i\coloneqq
    \Theta_i\cup\{D_i(S+g):g\in M\setminus S\}.
\]
Observe that $|\Gamma_i|\leq|\Theta_i|+m =\widetilde{O}(m^3)$.

\begin{observation}\label{obs:augmented-thresholds}
For every agent $i\in[3]$ and every bundle $B\subseteq M$, we have $
    \Gamma_i\cap[h_i(B),\rho_i(B)]
    \neq\emptyset. $
\end{observation}

\begin{proof}
If $h_i(B)=D_i(B)$, the claim follows from \eqref{eq:four-thresholds}. Otherwise, by \eqref{eq:h}, we have $h_i(B)=D_i(S+g)$ for some $g\in M\setminus S$. Thus, $h_i(B)\in\Gamma_i$. Since $h_i(B)\leq\rho_i(B)$ by \Cref{lem:extension}, the claim follows.
\end{proof}

For each agent $i\in[3]$, let $f_i$ denote the smallest threshold in $\Gamma_i$ that is strictly greater than her current utility $v_i(A_i)$.

Suppose that agent $i$ does not accept a bundle $B$. By \Cref{obs:augmented-thresholds}, there exists a threshold $\theta\in\Gamma_i$ such that $v_i(A_i)<h_i(B)\leq\theta\leq\rho_i(B).$
Thus, by the choice of $f_i$, we have
\[
    v_i(A_i)<f_i\leq\rho_i(B).
\]
Consequently, whenever an agent does not accept a bundle, there exists a proper subset of that bundle that allows her to cross her next threshold.

\begin{observation}\label{obs:minimal-improvement}
Let $B\subseteq M$ be inclusion-minimal among all bundles that reach the next threshold of at least one agent in $[3]$, i.e., $v_i(B)\geq f_i$ for some $i\in[3]$.
Then every agent in $[3]$ accepts $B$.
\end{observation}

\begin{proof}
Suppose, towards a contradiction, that some agent $j\in[3]$ does not accept $B$. Then there exists a proper subset $B'\subsetneq B$ such that $v_j(B')\geq f_j$, contradicting the minimality of $B$.
\end{proof}

We will use \Cref{obs:minimal-improvement} to improve the utility of an agent while ensuring that the remaining agents accept her new bundle.

\subsection{Improving the Bundle of Agent 4}
\label{sec:improving-bundle}

We begin by describing \textsc{Improve}, since the conditions required to invoke this subroutine determine the properties that we need to maintain in \textsc{Allocate}.

For the remainder of this subsection and the next, we assume that the valuations of the first three agents are positive and non-degenerate. In particular, distinct bundles have distinct values for each of these agents, and positive comparisons between bundle values and the tests of disjoint bundles do not result in ties. We justify these assumptions in
\Cref{sec:correctness-runtime}.

Suppose that \textsc{Allocate} returns an allocation $A$ satisfying the strengthened \EFR{} condition with $A_4=S$ and $\rho_4(A_j)\geq p$ for some agent $j\in[3]$.

Let $H\subsetneq A_j$ be an inclusion-minimal bundle such that $v_4(H)\geq p$. Such a bundle exists since $\rho_4(A_j)\geq p$. Furthermore, $H$ can be obtained by first removing a least-valued good of $A_j$ according to agent $4$ and subsequently removing goods from the remaining bundle as long as its value to agent $4$ is at least $p$.

Observe that, for every $g\in A_j\setminus H$, both $H$ and $S+g$ constitute improvements over $S$. Our goal is to assign one of these two bundles to agent $4$ while ensuring that each of the first three agents remains \EFR{}-satisfied.

\paragraph{A structural lemma.}

Consider an agent $i\in[3]\setminus\{j\}$.
Since agent $i$ accepts $A_j$, by the monotonicity of $h_i$, she also accepts $H$.
Furthermore, if $D_i(H)>v_i(S)$, then \Cref{lem:extension} ensures that she accepts $S+g$ as well.

The following structural lemma allows us to handle the case in which $D_i(H)\leq v_i(S)$ for some agent $i\in[3]$. We state a slightly more general version of the lemma that will also be useful in \Cref{sec:allocating-goods}.

\begin{lemma}\label{lem:repair}
For a fixed bundle $S$ and its corresponding threshold $p$, consider the following two outcomes.
\begin{enumerate}
    \item[(i)] An allocation $A'$ in which $A'_4$ constitutes an improvement over $S$ and each of the first three agents is \EFR{}-satisfied.

    \item[(ii)] A complete allocation $A'$ satisfying the strengthened \EFR{} condition in which $A'_4=S$ and $\rho_4(A'_j)<p$ for every $j\in[3]$.
\end{enumerate}
We have the following guarantees.
\begin{enumerate}
    \item Given an allocation satisfying the strengthened \EFR{} condition with $A_4=S$ and $\rho_4(A_j)\geq p$ for some $j\in[3]$, we can obtain one of the above two outcomes.

    \item Let $H\subseteq M\setminus S$ be an inclusion-minimal bundle such that $v_4(H)\geq p$. Suppose that two distinct agents in $[3]$ are assigned disjoint bundles in $M\setminus(S\cup H)$ such that each of them accepts the other's bundle, $S$, and $H$.
    If $D_i(H)\leq v_i(S)$ for some $i\in[3]$, then we can obtain one of the above two outcomes.
\end{enumerate}
\end{lemma}

The first part of \Cref{lem:repair} establishes precisely the guarantee required of \textsc{Improve}. We first establish this part assuming the second. The proof of the second part builds upon the structural arguments of \citet{Li2026} and is presented in Appendices~\ref{sec:tools}, \ref{sec:repair} and~\ref{app:threshold}.

\begin{proof}[Proof of part 1 of
\Cref{lem:repair} assuming part 2]

Let $j$ and $H$ be as defined above. Observe that the two agents in $[3]\setminus\{j\}$ accept each other's bundles, $S$, and $H$.
Indeed, the original allocation satisfies the strengthened \EFR{} condition and $H\subseteq A_j$.

Thus, if $D_i(H)\leq v_i(S)$ for some $i\in[3]$, the claim follows from part 2 of \Cref{lem:repair}. Henceforth, assume that
\begin{equation}\label{eq:all-low}
    D_i(H)>v_i(S)
    \qquad\text{for every }i\in[3].
\end{equation}

Fix any good $g\in A_j\setminus H$. For every agent $i\in[3]\setminus\{j\}$, since $H+g\subseteq A_j$, by parts (i) and (iv) of
\Cref{lem:extension}, we have
\[
    v_i(A_i)
    \geq h_i(A_j)
    \geq h_i(H+g)
    \geq\max\{h_i(H),h_i(S+g)\}.
\]
Thus, both agents who retain their original bundles accept $H$ and $S+g$.

We temporarily unassign the bundles of agents $j$ and $4$, set aside $H$ and $S+g$, and return the goods in $A_j\setminus(H+g)$ to the set of unallocated goods.

\paragraph{Compensating agent $j$.}

It remains to find a suitable bundle for agent $j$. To this end, we adapt the displacement argument of \citet[Lemma~1]{Li2026}.

We allow agent $j$ to choose her most-valued bundle among the following.
\begin{enumerate}
    \item[(i)] The two bundles $H$ and $S+g$ that we have set aside.

    \item[(ii)] All bundles obtained by removing a single good from either of the two bundles currently assigned to the other agents in $[3]$.
\end{enumerate}

If agent $j$ chooses either $H$ or $S+g$, we assign the remaining bundle to agent $4$, thereby obtaining an improvement over $S$.

Otherwise, suppose that agent $j$ chooses $A_k-x$ for some agent $k$ and some good $x\in A_k$. We assign $A_k-x$ to agent $j$, return $x$ to the set of unallocated goods, and repeat the procedure with agent $k$, who is now without a bundle. We refer to this operation as a \emph{displacement}.

We claim that, after every displacement, both agents who currently hold bundles accept each other's bundles as well as $H$ and $S+g$.

To see this, consider an agent $i$ who chooses a bundle $B$ in some iteration. By the choice of $B$, we have
\[
    v_i(B)\geq\max\{v_i(H),v_i(S+g)\}.
\]
Furthermore, for every bundle $A_k$ held by another agent prior to the choice, we have
\[
    v_i(B)\geq\rho_i(A_k)\geq h_i(A_k),
\]
where the last inequality follows from \Cref{lem:extension}. Thus, agent $i$ accepts both bundles set aside and the bundle of the other remaining agent.

The agent who retains her bundle continues to accept every bundle by the monotonicity of $h_i$, since a displacement only removes a good from an existing bundle. This establishes the claim.

Since every displacement returns a good to the set of unallocated goods, there can be at most $m$ displacements. Thus, eventually, an agent chooses either $H$ or $S+g$. We assign the remaining bundle to agent $4$.

By the same argument, each of the first three agents accepts every other bundle under the tests $h_i$ defined at the beginning of the phase. Since $h_i(B)\geq D_i(B)$ for every bundle $B$, each of the first three agents is \EFR{}-satisfied. Furthermore, both $H$ and $S+g$ constitute improvements over $S$. Thus, we obtain outcome (i), completing the proof.
\end{proof}

We summarize the procedure in \Cref{alg:improve}.

\begin{algorithm}[!htbp]
\caption{\textsc{Improve}$(A,p)$}
\label{alg:improve}
\begin{algorithmic}[1]
    \REQUIRE An allocation $A$ satisfying the
    strengthened \EFR{} condition with
    $\rho_4(A_j)\geq p$ for some $j\in[3]$.

    \ENSURE An allocation satisfying one of
    the two outcomes of \Cref{lem:repair}.

    \STATE $S\gets A_4$.

    \STATE Choose $j\in[3]$ such that
    $\rho_4(A_j)\geq p$.

    \STATE Find an inclusion-minimal subset
    $H\subsetneq A_j$ such that $v_4(H)\geq p$.

    \IF{$D_i(H)\leq v_i(S)$ for some $i\in[3]$}
        \RETURN the allocation obtained using
        part 2 of \Cref{lem:repair}.
    \ENDIF

    \STATE Choose $g\in A_j\setminus H$.

    \STATE Set aside $H$ and $S+g$ and return
    the goods in $A_j\setminus(H+g)$ to the
    set of unallocated goods.

    \STATE $A_j\gets\emptyset$,
    $A_4\gets\emptyset$, and $i\gets j$.

    \LOOP
        \STATE $\mathcal{B}\gets
        \{H,S+g\}\cup
        \{A_k-x:k\in[3]\setminus\{i\},
        x\in A_k\}$.

        \STATE Choose
        $B\in\argmax_{B'\in\mathcal{B}}v_i(B')$.

        \IF{$B\in\{H,S+g\}$}
            \STATE Assign $B$ to agent $i$
            and the remaining bundle in
            $\{H,S+g\}$ to agent $4$.
            \RETURN $A$.
        \ELSE
            \STATE Choose $k,x$ such that
            $B=A_k-x$.

            \STATE Return $x$ to the set of
            unallocated goods.

            \STATE $A_i\gets B$,
            $A_k\gets\emptyset$, and $i\gets k$.
        \ENDIF
    \ENDLOOP
\end{algorithmic}
\end{algorithm}

\paragraph{Establishing the structural lemma.}

We briefly describe the main ideas underlying part 2 of \Cref{lem:repair}.

Recall that $H$ is an inclusion-minimal improvement over $S$. Consequently, by part (iii) of \Cref{lem:extension}, we have $h_i(H)=D_i(H)$ for every $i\in[3]$.

The key intermediate result is an analogue of the three-agent threshold lemma of \citet[Lemma~7]{Li2026}. Suppose that two of the first three agents hold disjoint bundles outside $S\cup H$, accept each other's bundles and $H$, and strictly prefer their respective bundles to $S$. Furthermore, suppose that at least one good outside these four bundles remains unallocated.

We show that, unless we can already obtain one of the two desired outcomes of the phase, these conditions imply
\[
    v_i(S)<D_i(H)
    \qquad\text{for every }i\in[3].
\]
Interestingly, the above inequality holds even for the agent who has not been assigned a bundle.

We use this result, together with a sequence of exchanges among the first three agents, to establish part 2 of \Cref{lem:repair}. The exchange arguments and the reduction to the above intermediate result are presented in Appendices~\ref{sec:tools} and~\ref{sec:repair}, respectively. The proof of the intermediate result is presented in Appendix~\ref{app:threshold}.

One additional ingredient is needed to implement these exchanges in strongly polynomial time. We illustrate this ingredient below.

\paragraph{Additional thresholds.}

Let $G=M\setminus(S\cup H)$. Suppose that an agent $d\in[3]$ currently has utility $\lambda$, and we have identified two disjoint bundles $U,V\subseteq G$ such that
\[
    v_d(U)>\lambda
    \qquad\text{and}\qquad
    v_d(V)>\lambda.
\]
Although both bundles strictly improve the utility of agent $d$, neither need reach her next threshold.

To address this difficulty, we augment the threshold set $\Gamma_d$ for this particular search by including the following $|G|$ points.
\[
    \left\{
    \frac{v_d(G)-v_d(x)}{2}:x\in G
    \right\}.
\]
Let $\theta$ be the smallest threshold in the augmented set that is strictly greater than $\lambda$.

Suppose that both $U$ and $V$ have value less than $\theta$ to agent $d$ and that $P=G\setminus(U\cup V)$ is non-empty. For every $x\in P$, we have
\[
    v_d(G-x)\geq v_d(U)+v_d(V)>2\lambda.
\]
By the choice of $\theta$, it follows that $v_d(G-x)\geq 2\theta$. Thus,
\[
    v_d(P)-\max_{x\in P}v_d(x)
    \geq
    \bigl(\theta-v_d(U)\bigr)
    +\bigl(\theta-v_d(V)\bigr).
\]

We now add goods from $P$ to $U$ until its
value reaches $\theta$. Since the excess over $\theta$ is at most the value of the last good added, the remaining goods suffice to increase the value of $V$ to at least $\theta$ as well.

Consequently, we obtain two disjoint bundles that reach the next threshold of agent $d$.
In \Cref{app:one-high}, we show how to use these bundles while maintaining the required fairness guarantees of the other agents.

\subsection{Allocating the Remaining Goods}
\label{sec:allocating-goods}

We now describe \textsc{Allocate}. Recall that, at the beginning of a phase, each of the first three agents is \EFR{}-satisfied. However, since the strengthened \EFR{} condition depends on the bundle assigned to agent $4$, it may cease to hold when we change this bundle.

We begin by describing a procedure that either restores the strengthened \EFR{} condition or yields an improvement for agent $4$.

\paragraph{Restoring the strengthened
\EFR{} condition.}

We allow the first three agents to exchange bundles and return some of their goods to the set of unallocated goods. We refer to this procedure as \emph{trimming} and denote it by \textsc{Trim}.

\begin{lemma}\label{lem:free}
Given an allocation $A$ with $A_4=S$ in which each of the first three agents is \EFR{}-satisfied, \textsc{Trim} computes an allocation $A'$ satisfying one of the following properties.
\begin{enumerate}
    \item[(i)] $A'_4$ constitutes an improvement
    over $S$ and each of the first three agents
    is \EFR{}-satisfied.

    \item[(ii)] $A'_4=S$ and $A'$ satisfies the
    strengthened \EFR{} condition.
\end{enumerate}
The procedure can be implemented using
$O(m^2)$ operations.
\end{lemma}

\begin{proof}
For each agent $i\in[3]$, let
\[
    t_i\coloneqq\max_{k\in[4]}D_i(A_k).
\]
Since agent $i$ is \EFR{}-satisfied, we have $v_i(A_i)\geq t_i$.

As long as there exists an agent $i\in[3]$ and a good $g\in A_i$ such that $v_i(A_i-g)\geq t_i$, we remove $g$ from $A_i$ and return it to the set of unallocated goods. We recompute the values $t_1,t_2,t_3$ after every such deletion.

By the monotonicity of $D_i$, none of the values $t_1,t_2,t_3$ increases upon deleting a good. Thus, each of the first three agents remains \EFR{}-satisfied.

When no further deletion is possible, we construct a directed graph on the four agents as follows. Each agent $i\in[3]$ with a non-empty bundle points to an agent
\[
    k\in\argmax_{j\in[4]}D_i(A_j).
\]
An agent with an empty bundle points to agent $4$, and agent $4$ has no outgoing edge.

Observe that, for every agent $i\in[3]$ with a non-empty bundle, we have
\[
    D_i(A_i)\leq\rho_i(A_i)<t_i,
\]
where the strict inequality follows from the fact that no further deletion is possible. Thus, agent $i$ points to a different agent whose bundle is nonempty.

Suppose that the resulting graph contains a directed cycle. For every agent $i$ on the cycle, let $k$ denote her successor. We assign to agent $i$ the bundle obtained by removing a least-valued good of $A_k$ according to agent $i$. The removed goods are returned to the set of unallocated goods.

Observe that agent $i$ now receives a bundle worth
\[
    \rho_i(A_k)\geq D_i(A_k)=t_i.
\]
Furthermore, since every new bundle is a subset of an old bundle, none of the values $t_1,t_2,t_3$ increases. Thus, each of the first three agents remains \EFR{}-satisfied.

We resume the deletion procedure and repeat the above steps until no further deletion is possible and the resulting graph is acyclic.

Since every deletion and every cycle rotation strictly decreases the number of allocated goods, the procedure terminates after at most $m$ such operations.

At termination, every directed path ends at agent $4$. Suppose that $v_4(A_j)\geq p$ for some $j\in[3]$. Consider the directed path from agent $j$ to agent $4$. We assign each agent on this path, except agent $4$, the entire bundle of her successor and assign $A_j$ to agent $4$.

Every agent $i$ on the path other than agent $4$ receives a bundle worth at least $t_i$. Since the collection of bundles remains unchanged, each of the first three agents continues to be \EFR{}-satisfied. Furthermore, $A_j$ constitutes an improvement over $S$, giving outcome (i).

Otherwise, we have $v_4(A_j)<p$ for every $j\in[3]$. Since these bundles are disjoint from $S$, no subset of any of them constitutes an improvement over $S$. By part (iii) of
\Cref{lem:extension}, we have
\[
    h_i(A_j)=D_i(A_j)
    \qquad\text{for every }i,j\in[3].
\]
Since $h_i(S)=D_i(S)$, the allocation satisfies the strengthened \EFR{} condition, giving outcome (ii).

Finally, each deletion or cycle rotation can be implemented using $O(m)$ operations.
Since there are at most $m$ such operations, the total running time is $O(m^2)$.
\end{proof}

\paragraph{Allocating the unallocated goods.}

Suppose that \textsc{Trim} returns an allocation $A$ satisfying the strengthened \EFR{} condition with $A_4=S$.

If $\rho_4(A_j)\geq p$ for some agent $j\in[3]$, we can immediately return the allocation to \Cref{alg:four-agents}, which subsequently invokes \textsc{Improve}. Thus, we may assume that
\begin{equation}\label{eq:no-improving-deletion}
    \rho_4(A_j)<p
    \qquad\text{for every }j\in[3].
\end{equation}

Our goal is to allocate the remaining goods among the first three agents while maintaining the strengthened \EFR{} condition. In doing so, we may need to redistribute goods among these agents and return some of their goods to the set of unallocated goods.

We establish the following proposition. For the running-time analysis, let
\[
    K\coloneqq m^2+2m+
    \max_{i\in[3]}|\Theta_i|.
\]
Observe that $K$ bounds the size of each threshold set $\Gamma_i$, even after the addition of the thresholds described in \Cref{sec:improving-bundle}.

\begin{proposition}\label{prop:partial}
Given an allocation $A$ satisfying the strengthened \EFR{} condition with $A_4=S$, we can compute an allocation $A'$ satisfying one of the following properties.
\begin{enumerate}
    \item[(i)] $A'_4$ constitutes an improvement
    over $S$ and each of the first three agents
    is \EFR{}-satisfied.

    \item[(ii)] $A'_4=S$, the allocation $A'$
    satisfies the strengthened \EFR{} condition,
    and either $A'$ is complete or
    $\rho_4(A'_j)\geq p$ for some $j\in[3]$.
\end{enumerate}
The procedure uses $\widetilde{O}(mK)$ operations, excluding the cost of at most one final application of part 2 of
\Cref{lem:repair}.
\end{proposition}

We describe the main ideas underlying \Cref{prop:partial} below and defer its complete proof to \Cref{sec:partial}.

\paragraph{A potential function for the first three agents.}

Recall that, for every agent $i\in[3]$, the threshold $f_i$ is the smallest element of $\Gamma_i$ strictly greater than $v_i(A_i)$.
Let $r_i$ denote the number of thresholds in $\Gamma_i$ that are at most $v_i(A_i)$.

We say that a bundle $B$ is \emph{strong} for agent $i$ if $v_i(B)\geq f_i$. Similarly, we say that an edge $i\to j$ in the envy graph induced by the first three agents is \emph{strong} if $A_j$ is strong for agent $i$.

Let $e(A)$ denote the number of strong edges in $G[\{1,2,3\}]$. For a fixed bundle $S$, we consider the following lexicographic potential function.
\begin{equation}\label{eq:allocate-potential}
    \Psi(A)\coloneqq
    \left(
        \sum_{i=1}^{3}r_i,\;
        e(A),\;
        \sum_{i=1}^{3}|A_i|
    \right).
\end{equation}

Each continuing update weakly increases the utilities of the first three agents. Thus, if some agent receives a strong bundle, the first coordinate of $\Psi$ strictly increases.

Furthermore, if we assign an unallocated good to one of the first three agents without increasing any of their ranks, then the thresholds $f_1,f_2,f_3$ remain unchanged.
Consequently, no strong edge disappears, while the number of allocated goods increases by one.

Finally, consider a permutation of the bundles of the first three agents that preserves their ranks and weakly increases their utilities.
Since the collection of bundles and the thresholds $f_1,f_2,f_3$ remain unchanged, so does the number of strong edges. Indeed, an agent's own bundle is never strong for her.

\paragraph{Exchanges along envy paths.}

If an agent in $[3]$ has an empty bundle, we assign her an unallocated good. Since every singleton has deletion value zero and no singleton constitutes an improvement over $S$, the strengthened \EFR{} condition is preserved.

Otherwise, we first eliminate all directed cycles in the envy graph induced by the first three agents. This preserves the strengthened \EFR{} condition, since the utilities of the participating agents strictly increase and the collection of bundles remains unchanged.

Let $j$ be a source in the resulting envy graph and let $g$ be an unallocated good. We attempt to assign $g$ to agent $j$. If the resulting allocation satisfies the strengthened \EFR{} condition, we have obtained an allocation with a strictly larger potential.

Otherwise, some agent $i\in[3]$ does not accept
$A_j+g$, i.e.,
\[
    v_i(A_i)<h_i(A_j+g).
\]
By \Cref{obs:augmented-thresholds}, we have
$\rho_i(A_j+g)\geq f_i$. Thus, there exists
a proper subset of $A_j+g$ that is strong for
at least one of the first three agents.

Let $B\subsetneq A_j+g$ be inclusion-minimal
among all such subsets. We make two observations.

\begin{enumerate}
    \item[(i)] $g\in B$. Indeed, since $j$ is
    a source, we have
    \[
        v_k(A_j)\leq v_k(A_k)<f_k
        \qquad\text{for every }k\in[3].
    \]
    Thus, no subset of $A_j$ is strong for
    any of the first three agents.

    \item[(ii)] Every agent in $[3]$ accepts
    $B$, by \Cref{obs:minimal-improvement}.
\end{enumerate}

Suppose that $B$ is strong for an agent $i$
who is reachable from $j$ by a directed path
in $G[\{1,2,3\}]$, possibly of length zero.

We assign each agent on this path, except
agent $i$, the bundle of her successor and
assign $B$ to agent $i$. The goods in
$A_j\setminus B$ are returned to the set of
unallocated goods.

Observe that every agent on the path strictly
improves her utility and, furthermore, agent
$i$ crosses her next threshold. Since every
agent accepts $B$ and all other bundles are
unchanged or reassigned, the strengthened
\EFR{} condition is preserved. Thus, the first
coordinate of $\Psi$ strictly increases.

\paragraph{Competing claims to one good.}
When the path exchange fails, \Cref{lem:partial-edge} reduces the remaining case to a single unallocated good $g$ and a single envy edge. We use the averaging argument in \Cref{sec:four-agents-computation} to replace one use of $g$ by a good from the envied bundle. The distinction between $h_e$ and $D_e$ is essential here. The bound on the loss requires $D_e(W_0+g)>1$, whereas $h_e(W_0+g)>1$ alone need not imply this. This is the reason for \Cref{lem:partial-mean}.

The complete argument is presented in
\Cref{sec:partial}. We summarize
\textsc{Allocate} in \Cref{alg:allocate}.

\begin{algorithm}[!htbp]
\small
\setstretch{1}
\caption{\textsc{Allocate}$(A,p)$}
\label{alg:allocate}
\begin{algorithmic}[1]
    \REQUIRE An allocation $A$ in which each
    of the first three agents is
    \EFR{}-satisfied, and the threshold $p$
    corresponding to $A_4$.

    \ENSURE An allocation satisfying one of
    the two outcomes of \Cref{prop:partial}.

    \STATE $S\gets A_4$.

    \IF{$A$ does not satisfy the strengthened
    \EFR{} condition}
        \STATE $A\gets\textsc{Trim}(A,p)$.
        \IF{$A_4\neq S$}
            \RETURN $A$.
        \ENDIF
    \ENDIF

    \WHILE{$U(A)\neq\emptyset$ and
    $\rho_4(A_j)<p$ for every $j\in[3]$}

        \IF{some agent $i\in[3]$ has an empty
        bundle}
            \STATE Assign an unallocated good
            to agent $i$.

        \ELSE
            \STATE Eliminate all directed
            cycles in $G[\{1,2,3\}]$.

            \STATE Choose $\min\{2,|U(A)|\}$
            unallocated goods and denote their
            set by $T$.

            \IF{some $g\in T$ can be assigned
            to a source $j$ while preserving
            \EFR{} for the first three agents
            and $\rho_4(A_j+g)<p$}

                \STATE $A_j\gets A_j+g$.

            \ELSIF{some agent $i\in[3]$
            strictly prefers an unallocated
            good $g$ to her bundle $A_i$}

                \STATE Return the goods of
                $A_i$ to the unallocated pool
                and set $A_i\gets\{g\}$.

            \ELSIF{some $g\in T$ can be
            assigned to a source $j$ while
            preserving the strengthened
            \EFR{} condition}

                \STATE $A_j\gets A_j+g$.

            \ELSE
                \STATE For each source $j$
                and each $g\in T$, find an
                inclusion-minimal subset of
                $A_j+g$ that is strong for
                at least one agent in $[3]$.

                \STATE Perform the exchanges
                described in
                \Cref{sec:partial}.

                \IF{one of the desired outcomes
                of the phase is obtained}
                    \RETURN $A$.
                \ENDIF
            \ENDIF
        \ENDIF
    \ENDWHILE

    \RETURN $A$.
\end{algorithmic}
\end{algorithm}

The order in which we perform the tests in
\Cref{alg:allocate} is useful for the
running-time analysis. In particular, when
adding a good to a bundle does not create a
deletion worth at least $p$ to agent $4$, it
suffices to check the ordinary \EFR{}
comparisons by part (iii) of
\Cref{lem:extension}.

\subsection{Correctness and Running Time}
\label{sec:correctness-runtime}

\begin{proof}[Detailed analysis of \Cref{alg:four-agents}]

We assume that $M\neq\emptyset$, since the
claim is immediate otherwise.

\paragraph{Correctness.}

Recall that we begin by assigning agent $4$
a good that she values the most and leaving
all other goods unallocated. Since every
bundle contains at most one good, all four
agents are \EFR{}-satisfied.

Consider a phase that begins with an allocation
$A$ satisfying our invariant, and let $S=A_4$.

By \Cref{lem:free,prop:partial},
\textsc{Allocate} either obtains an improvement
for agent $4$ while preserving the \EFR{}
guarantees of the first three agents or returns
an allocation satisfying the strengthened
\EFR{} condition with $A_4=S$.

In the latter case, suppose that
$\rho_4(A_j)\geq p$ for some $j\in[3]$.
By \Cref{lem:repair}, \textsc{Improve} either
obtains an improvement for agent $4$ while
preserving the invariant or returns a complete
allocation satisfying the strengthened
\EFR{} condition with $A_4=S$ and
$\rho_4(A_k)<p$ for every $k\in[3]$.

If no such $j$ exists, then
\Cref{prop:partial} guarantees that
\textsc{Allocate} has already returned such
a complete allocation.

Thus, whenever the bundle assigned to agent
$4$ changes during a phase, the resulting
allocation satisfies the invariant required
at the beginning of the next phase.

Otherwise, all goods have been allocated,
each of the first three agents is
\EFR{}-satisfied, and
$\rho_4(A_j)<p$ for every $j\in[3]$.
By \eqref{eq:four-thresholds}, agent $4$ is
also \EFR{}-satisfied. Hence, the allocation
obtained upon termination is complete and
\EFR{}.

\paragraph{Bounding the number of phases.}

Recall the potential function defined in
\eqref{eq:four-potential},
\[
    \Phi(S)=
    \bigl(\operatorname{rank}_4(v_4(S)),|S|\bigr).
\]
Every phase that does not terminate the
algorithm yields an improvement over $S$ and,
consequently, strictly increases $\Phi(S)$.

Since $S$ is nonempty, the second coordinate
of $\Phi(S)$ takes at most $m$ distinct values.
The first coordinate takes at most
$|\Theta_4|+1$ distinct values. Thus, the
algorithm terminates after at most
\begin{equation}\label{eq:number-phases}
    m(|\Theta_4|+1)=\widetilde{O}(m^4)
\end{equation}
phases.

\paragraph{Cost of a phase.}

We first describe how to implement some of
the operations that arise repeatedly in our
algorithm.

For a given bundle $B$, we can compute its
cardinality, its value to every agent, and
the least-valued good according to every
agent using $O(m)$ operations. These quantities
suffice to evaluate $D_i(B)$ and $\rho_i(B)$.

Furthermore, recall that, for a fixed good
$g\in B\setminus S$, it suffices to consider
$J=(B\setminus S)-g$ in \eqref{eq:h}.
Thus, after computing the cardinality and
the values of $B\setminus S$, we can check
the two inequalities in \eqref{eq:h} using
$O(1)$ operations per good. Consequently,
we can evaluate $h_i(B)$ in $O(m)$ operations.

An inclusion-minimal subset satisfying a
given additive lower bound can also be found
using $O(m)$ operations. Indeed, we consider
each good once and remove it whenever the
remaining bundle continues to satisfy the
lower bound. By monotonicity, a good whose
removal violates the lower bound need not
be considered again. The same argument
applies when we seek an inclusion-minimal
bundle satisfying at least one of a constant
number of such lower bounds.

We now bound the running time of the two
subroutines. Recall that
\[
    K=m^2+2m+\max_{i\in[3]}|\Theta_i|.
\]

\emph{The \textsc{Allocate} subroutine.}
By \Cref{lem:free}, trimming takes $O(m^2)$
operations. After trimming, we use the
potential function $\Psi$ defined in
\eqref{eq:allocate-potential}.

Since each rank is non-decreasing and bounded
by $K$, the first coordinate of $\Psi$
increases at most $3K$ times. Furthermore,
there are at most six strong edges among
the first three agents. Thus, the first two
coordinates of $\Psi$ change at most $O(K)$
times.

Between two consecutive changes in these
coordinates, at most $m$ goods can be appended
to the existing bundles. Moreover, at most
five consecutive envy-cycle rotations are
possible without a rank increase, since the
three bundles admit only six permutations
and no permutation can recur.

By maintaining the cardinality and the values
of each bundle, together with its least
singleton value according to agent $4$, we
can perform the initial tests for assigning
an unallocated good using
$\widetilde{O}(1)$ operations per candidate.

The more involved exchanges either increase
one of the first two coordinates of $\Psi$
or yield one of the desired outcomes.
\Cref{sec:partial} gives the detailed
accounting of these exchanges, including the
cost of partitioning bundles.

Consequently, by \Cref{prop:partial}, the
total cost of \textsc{Allocate} is
$\widetilde{O}(mK)$, excluding the cost of
a possible final application of part 2 of
\Cref{lem:repair}.

\smallskip

\emph{The \textsc{Improve} subroutine.}
Finding an inclusion-minimal improvement $H$
takes $O(m)$ operations. Each displacement
can be implemented using $O(m)$ operations,
and there are at most $m$ displacements.
Thus, the displacement procedure takes
$O(m^2)$ operations.

It remains to account for the cost of part 2
of \Cref{lem:repair}. Whenever we invoke this
part of the lemma, we first check whether
$D_i(H)>v_i(S)$ for every $i\in[3]$. We
perform the structural construction only
when one of these inequalities fails. Since
the construction yields one of the desired
outcomes of the phase, it is performed at
most once per phase.

The pair completion procedure in
\Cref{lem:pair} requires at most $m$
balancing procedures, each involving
$O(m^2)$ transfers. By maintaining the bundle
values and ordered sets of goods, each
transfer can be implemented in
$O(\log(m+2))$ operations.

The induction in \Cref{lem:common} makes at
most one recursive call at each level and
has depth at most $m$. Apart from the final
threshold search, each level requires
$O(m^2)$ operations.

Finally, by \Cref{lem:count-high} and the
analysis in \Cref{app:threshold},
the threshold search takes
$\widetilde{O}(mK+m^3)$ operations, including
the cost of the final partition.

Since $K\geq m^2$, the total cost of the
structural construction is
$\widetilde{O}(mK)$. Hence, the total number
of operations in a phase is
\begin{equation}\label{eq:phase-cost}
    \widetilde{O}(mK).
\end{equation}

\paragraph{Overall running time.}

For each agent $i\in N$, let $b_i:=b_{v_i}$, where
$b_{v_i}$ is one plus the number of scales constructed
for valuation $v_i$ in \Cref{app:threshold-construction}. For the first
three agents, we consider the valuations obtained
after breaking ties. Let $b:=\max_{i\in[3]}b_i$.

By the construction in \Cref{app:threshold-construction}, we have
\[
    |\Theta_4|=O(m^2b_4)
    \qquad\text{and}\qquad
    K=O(m^2b).
\]
Combining \eqref{eq:number-phases} and
\eqref{eq:phase-cost}, and accounting for
the initial construction of the threshold
sets, the total number of arithmetic operations
and comparisons is
\begin{equation}\label{eq:four-cost}
    \widetilde{O}
    \bigl(m(|\Theta_4|+1)\cdot mK\bigr)
    =\widetilde{O}(m^6b_4b).
\end{equation}

Since $b_i=O(m\log(m+2))$ for every agent
$i\in N$, the overall running time is
$\widetilde{O}(m^8)$.

\paragraph{Removing the non-degeneracy
assumption.}

We now justify the initial tie-breaking step
in \Cref{alg:four-agents}. We leave the
valuation of agent $4$ unchanged.

For each agent $i\in[3]$, we first multiply
her singleton values by the product of their
denominators to obtain integer values.
Index the goods by $1,\ldots,m$ and let
$B=16(m+1)^5$. For every $i\in[3]$ and
$g\in[m]$, define
\[
    \widehat{v}_i(g)
    =v_i(g)+\frac{g}{B}
    +\frac{1}{B^{g+2}},
\]
where $v_i$ denotes the scaled valuation.

We claim that the perturbation preserves all
strict comparisons between bundle values,
deletion means, and the additional terms
appearing in \eqref{eq:h}.

Indeed, each of these quantities is a linear
combination of singleton values with
coefficients in $[0,1]$ and a common
denominator of at most $m$. Upon clearing
the denominators of any such comparison,
we obtain integer coefficients of absolute
value at most $m^2$.

The total change in the resulting difference
due to the perturbation is bounded above by
\[
    m^2\sum_{g=1}^{m}
    \left(\frac{g}{B}+\frac{1}{B^{g+2}}\right)
    <1.
\]
Thus, every strict comparison under the
original valuations is preserved.

Furthermore, consider two distinct coefficient
vectors that yield equal values before the
perturbation. If the coefficient of $1/B$
in their difference is nonzero, then this
term dominates the remaining terms.
Otherwise, the first nonzero coefficient
among the remaining powers of $1/B$
determines the sign of the difference.

Consequently, distinct bundles have distinct
values under the perturbed valuations.
Similarly, positive terms corresponding to
disjoint bundles have distinct coefficient
vectors. In particular, an additional term
$D_i(S+g)$ in \eqref{eq:h} has a positive
coefficient on $g\notin S$, which is absent
from the terms corresponding to a disjoint
bundle. Thus, the perturbation removes the
ties encountered in our structural arguments.

Since every strict violation of \EFR{} under
the original valuations persists under the
perturbed valuations, the allocation computed
by our algorithm is also \EFR{} under the
original valuations.

Finally, we eliminate all directed cycles in
the envy graph under the original valuations.
This preserves \EFR{} and yields an acyclic
envy graph. Since every acyclic directed
graph has a sink, at least one agent is
envy-free. Furthermore, there are at most
$4!-1$ such rotations, since no permutation
of the four bundles can recur.

\paragraph{Polynomially bounded valuations.}

Suppose that all singleton values are
polynomially bounded non-negative integers.
The perturbation ensures that the difference
between any two distinct singleton values of
a perturbed agent is at least $1/(2B)$.
Furthermore, the largest singleton value
remains polynomially bounded in $m$.

Thus, for every agent, the ratio of the
largest to the smallest positive difference
between singleton values, whenever such
differences exist, is polynomially bounded
in $m$. Consequently, by the bound on the number of scales
established in \Cref{app:threshold-construction}, we have
$b_i=O(\log(m+2))$ for every $i\in N$.
Substituting in \eqref{eq:four-cost}, we
obtain a running time of
$\widetilde{O}(m^6)$.

\paragraph{Encoding length.}

The number of arithmetic operations and
comparisons performed by our algorithm is
independent of the magnitudes of the
singleton values. Furthermore, clearing the
denominators and perturbing the singleton
values requires only polynomially many bits.

All bundle values, deletion means, scales,
thresholds and additional midpoints can be
represented using rational numbers of
polynomial encoding length. The normalizations
used in the structural arguments can be
implemented by performing the corresponding
comparisons in the original units.

Thus, every intermediate quantity has encoding
length polynomial in the input size, establishing
that the algorithm is strongly polynomial.

For arbitrary non-negative real valuations,
the existence guarantee follows by approximating
the instance by a sequence of instances with
rational valuations. Since there are finitely
many complete allocations, some allocation
occurs infinitely often in this sequence.
By continuity, this allocation satisfies
\EFR{} in the original instance.
\end{proof}

\clearpage

\section{Four Exchange Rules}\label{sec:tools}

\paragraph{Notation for the proofs of Section~\ref{sec:four-agents}.}
We write $c$ for agent $4$ (the \emph{chooser}) and refer to the
other three agents as \emph{rows} of the valuation matrix. We abbreviate $v_i(B)$ to $i(B)$ and $v_4(B)$ to $c(B)$. Juxtaposition of disjoint sets denotes union, so $SH=S\cup H$. We use $X_i$ for
the current holding of row $i$. A \emph{spare} is an unassigned good.
A \emph{blocked} set is an improvement over $S$ as defined in
\eqref{eq:blocked}. This family is closed under taking supersets.
Neither $S$ nor any singleton is blocked. The set $S$, threshold $p$ and tests $h_i$ stay fixed throughout the phase, including when we consider changing the bundle of the chooser. In particular,
the good $x$ contributes a term to \eqref{eq:h} precisely when there is a blocked set $J\subseteq (B\setminus S)-x$ with $D_i(J)>i(S)$ and $x\in B\setminus S$, by monotonicity.

A \emph{support} for $B$ consists of three pairwise disjoint holdings outside $B$, one for each row, whose owners accept one another's holdings and $B$ under $D$. A \emph{witness} requires the same comparisons under $h$. Unless otherwise specified, acceptance uses $h$. An \emph{advance} is a support for a blocked set. A \emph{certificate} is a complete witness for $S$ with no blocked proper subset of a row's holding. These are exactly the two outcomes of Lemma~\ref{lem:repair}.

These rules adapt the offer argument of \citet{Li2026} to the tests in~\eqref{eq:h}. We state structural consequences with the following convention.

\paragraph{Early termination.}
Every implication in the repair and threshold arguments allows the additional outcome of a certificate or an advance. Thus, if a construction would support a blocked set, we return the support immediately. When we say that a set must be unblocked, the proof gives an exit if it is blocked. When a configuration is called impossible, the proof gives an exit from that configuration. A contradiction between two numerical inequalities simply discards the branch. This convention applies to the specific sets provided as input to a lemma. In particular, we never test whether a set has a support. We only test~\eqref{eq:blocked} and verify explicit assignments.

An unseated row may take a vacant position or displace an owner. This returns a support for one of the original vacancies.
\begin{lemma}[Displacement]\label{lem:displace}
Suppose at most three of four disjoint positions are occupied by distinct rows that accept all four. We can construct a witness for some initially vacant position.
\end{lemma}
\begin{proof}
While a row is unseated, let it take a favorite among the vacant positions and the one-good deletions of occupied positions. In the second case unseat the prior owner and discard the deleted item. The new owner accepts every position because $h\le\rho$. The others still accept them by inclusion. Either the number of vacancies drops, or it stays fixed and the total number of goods in the positions drops. The last vacancy was vacant throughout and now has a witness. We treat positions as labeled, even when more than one is empty.
\end{proof}
In particular, suppose $S,H,N,P$ are disjoint, $H,N$ are blocked, and $u$ on $P$ accepts $H,N$ and prefers $P$ to $S$. There is at most one spare. Otherwise append the more valuable of two spares to $P$ and the other to $S$. Agent $u$ accepts all three blocked sets $H,N,S+x$ where $x$ went to $S$, contradicting Displacement. We call this the \emph{two-spare consequence}.

It may be easier to seat two agents at a time. A blocked set can provide the missing seat. For several alternative conditions, minimality always refers to their disjunction.
\begin{lemma}[Three trials]\label{lem:trials}
Let $H,Q$ be disjoint and $Q$ a blocked set. Fix floors $s_i\ge h_i(H)$. For each omitted row $i$, suppose the other two rows can take disjoint holdings outside $HQ$, accept one another and reach their floors. Suppose also that $s_i$ covers $i$'s tests on those holdings. Then we obtain a witness for $H$ or an advance.
\end{lemma}
\begin{proof}
If no row reaches its floor on $Q$, any trial permits Displacement with $H,Q$ vacant. Otherwise take a minimal subset of $Q$ reaching some floor and give it to a winning row $i$ in the trial omitting $i$. Every deletion is within the other two floors by minimality. This witnesses $H$.
\end{proof}

We will need to balance two bundles. For a single row, move a cheapest good from the richer side to the poorer one whenever its deletion still beats the poorer side. The smaller value increases. If the richer side switches, the new difference is strictly smaller than the value just moved. Since the difference always decreases, the goods moved at successive switches strictly decrease in value. Between switches at most $m$ goods move. Thus $O(m^2)$ transfers give a split that is EFX from both sides and preserves the original minimum. We call this operation \emph{balancing}.

Next we impose two further budgets on a cut. A failure will give a minimal budget violation and a disjoint set whose owner accepts it.
\begin{lemma}[Two budgets]\label{lem:budgets}
In a pool $R$, call a set small if its full values in rows $i,j$ are at most $r_i,r_j$, respectively. One may instead use strict inequalities throughout the definition of small. Suppose some partition has a small side and both sides are worth at least $p$ to row $u$. We can find either two small sides, both worth at least $p$ and mutually acceptable to $u$, or disjoint $J,C\subseteq R$ with
\begin{equation}\label{eq:forbidden}
 J\text{ minimal non-small},\quad
 u(C)\ge\max\{p,h_u(J)\},\quad
 \text{every deletion of }C\text{ small}.
\end{equation}
If the rank of the smaller value increases by $k$ during the search, this takes $O(m(1+k))$ updates. The returned $C$ in the second outcome reaches the final minimum.
\end{lemma}
\begin{proof}

Name the poorer side $A$ and the other $B$. If $A$ is non-small, a minimal non-small $J\subseteq A$ and $C=B$ work. Otherwise, if $B$ is non-small take $J\subseteq B$ minimal non-small. When both are small take $J=B$. Write $\theta$ for the first threshold of $u$ above $u(A)$. If $\rho_u(J)<\theta$, then $u(A)\ge h_u(J)$ by~Observation~\ref{obs:augmented-thresholds}. Return the two small sides when both are small, and $J,A$ otherwise.

In the remaining case make a best deletion of $J$ one side and its complement the other. The deletion is small and reaches $\theta$. The complement strictly contains $A$. The smaller value increases. If its rank stays fixed, the new poorer side must be the complement, which has strictly more goods than $A$. This proves the update bound.

To implement a stretch at one rank, maintain totals and the richer side in increasing order of $u$-value. A non-small richer side requires one scan for $J$. If the rank stays fixed, the new richer side is small. Thereafter either the poorer side is non-small and we stop, or both sides are small and we move a cheapest good from the richer side. Until the rank changes we only delete from that side. Thus a bounded number of scans and $O(m)$ transfers cost $\widetilde{O}(m)$ operations per stretch, or $\widetilde{O}(m(1+k))$ in total.

\end{proof}

Finally two owners can absorb the entire pool while preserving their outside guarantees.
\begin{lemma}[Pair completion]\label{lem:pair}
Two owners accepting one another can allocate their remaining pool while preserving mutual acceptance and weakly increasing both utilities.
\end{lemma}
\begin{proof}
For each spare $x$, try appending it to either holding $A,B$. If both attempts fail, each owner prefers the enlarged rival holding to its own. Let the owner of $A$ balance the split $A,B+x$. This guarantees its old utility and gives it EFX on either side. The other agent chooses first and improves by averaging the values of $A+x$ and $B$. Repeat until no spare remains.
\end{proof}

\section{Repairing a Witness}\label{sec:repair}
We first state the key fact about a pair of owners with a spare. It constrains all three rows, including the omitted row. Its proof in \Cref{app:threshold} uses only \Cref{sec:tools} and the threshold lists.
\begin{lemma}[Threshold]\label{lem:threshold}
Let $H$ be a minimal blocked set disjoint from $S$. Suppose two rows hold disjoint bundles outside $SH$, accept each other and $H$, and strictly prefer their holdings to $S$. If a good outside $SH$ and the two holdings remains spare, then either $i(S)<h_i(H)$ for every row $i$, or we can construct a certificate or an advance.
\end{lemma}

We first use the bound when both outside owners prefer their holdings to $S$. This is the step that needs the correction in~\eqref{eq:h}.
\begin{lemma}[Two satisfied owners]\label{lem:satisfied}
Suppose $A$ is disjoint from $S$. If two owners outside $SA$ accept each other and $A$, and strictly prefer their holdings to $S$, every proper subset of $A$ is unblocked.
\end{lemma}
\begin{proof}
Otherwise choose a minimal blocked set $H\subsetneq A$ and $x\in A\setminus H$. The good $x$ is spare for Lemma~\ref{lem:threshold}. For either owner $i$, Lemma~\ref{lem:extension} gives
\[
 h_i(A)\ge h_i(H+x)\ge h_i(S+x),\qquad\text{since }D_i(H)=h_i(H)>i(S).
\]
Both owners accept $H$ and $S+x$. Displacement returns a witness for one of these blocked sets.
\end{proof}

Suppose instead that an owner would rather have $S$. We show first that the other two owners cannot both hold minimal blocked sets that they prefer to $S$.
\begin{lemma}[Two blocked sets]\label{lem:double}
Let $S,H,N,U$ be disjoint with $H,N$ minimal blocked sets. Suppose $u$ on $U$ accepts $S,H,N$ and prefers $S$ to $U$. If $j,\ell$ on $H,N$, respectively, accept one another and strictly prefer their holdings to $S$, we can exit.
\end{lemma}
\begin{proof}
Put $G=M\setminus SHN$ and fix floors $u(S),j(H),\ell(N)$. If some proper subset of $G$ exceeds a floor, choose a minimal such subset $W$. All its deletions respect all floors. A winner $j$ or $\ell$ can hold $W$ alongside $u$ on $S$, contradicting Displacement with $H,N$ vacant. If $u$ wins, put $u$ on $W$ and $\ell$ on $N$. A spare in $G\setminus W$ permits Lemma~\ref{lem:threshold} for $H$, contradicting $u(S)>u(U)\ge h_u(H)$.

Thus all deletions of $G$ respect the floors. With $u,j$ on $S,H$, Displacement with $N,G$ vacant makes $G$ unblocked. Now $G,H,N$ for $u,j,\ell$ form a certificate. Indeed $U\subseteq G$, and all deletions of $H,N$ are unblocked by minimality.
\end{proof}

We next rule out two possible owners of the same position. The difficulty is that the common position may itself have a forbidden deletion.
\begin{lemma}[A common position]\label{lem:common}
Let $S,H,U,V$ be disjoint with $H$ a minimal blocked set. Suppose $u$ on $U$ accepts $S,H,V$ and prefers $S$ to $U$. Then $j$ and $\ell$ cannot both be able to hold $V$ accepting $S,H,U$.
\end{lemma}
\begin{proof}
We give a procedure by induction on $|H|+|V|$. For $k=j,\ell$ set $t_k=h_k(H)$ and $q_k=\max\{t_k,h_k(V)\}$. Put $Z=M\setminus SHV$. We have
\begin{equation}\label{eq:common1}
 \max\{k(S),k(U)\}<q_k\le k(V).
\end{equation}
Otherwise give $k$ its favorite of $S,U$, the other to $u$, and $V$ to the other candidate. This witnesses $H$.

All proper subsets of $Z$ respect the floors $q_j,q_\ell,u(S)$. Indeed, on a minimal violation a winning candidate can hold the violating subset with the other on $V$ and $u$ on $S$, witnessing $H$. A winning $u$ can hold it with $\ell$ on $V$, contradicting Lemma~\ref{lem:threshold} by~\eqref{eq:common1} and $u(S)>h_u(H)$. Thus $Z$ is unblocked by Displacement with $u,j$ on $S,V$ and $H,Z$ vacant.

\emph{If one candidate can take $H$.}
Suppose $j(H)\ge h_j(V)$. Then $j(H)\ge q_j$. The assignment $H,V,Z$ to $j,\ell,u$ is a complete witness. If it fails to be a certificate, a minimal blocked set $N$ lies strictly inside $V$. We record an argument that will also apply below. Agent $j$ on $H$ accepts $N$ and prefers $H$ to $S,U$. Let $\ell$ choose a favorite of $S,U,H,N$.
\begin{itemize}
\item A choice of $S$ or $U$ witnesses $N$, with $u$ on the other and $j$ on $H$.
\item A choice of $N$ contradicts Lemma~\ref{lem:double}.
\item A choice of $H$ makes $j,\ell$ candidates for $H$ relative to the blocked set $N$. Recurse since $|N|+|H|<|H|+|V|$.
\end{itemize}
In this argument $j$ need only accept $N$ from $H$. It need not prefer $H$ to $N$.

\emph{If neither candidate can take $H$.}
Now $k(H)<h_k(V)$ for both candidates. Let $y_k$ be the cheapest good of $V$ to $k$ and $V_k=V-y_k$. Then $k(V_k)\ge q_k>\max\{k(S),k(U),k(H)\}$. In either order of the candidates, the induction hypothesis implies
\[
 j(V_\ell)<\max\{t_j,h_j(S),h_j(U)\},
\]
since otherwise $V_\ell$ could replace $V$. In fact,
\begin{equation}\label{eq:common2}
 \max\{j(S),j(U),j(y_\ell),j(V_\ell)\}<t_j.
\end{equation}
If the maximum of the first three reached $t_j$, give a maximizing position to $j$, give $V_\ell$ to $\ell$, and let $u$ take its favorite remaining position in $\{S,U\}$. The preceding bound ensures $j$ accepts $V_\ell$, and a singleton costs zero. This witnesses $H$. The preceding bound now gives the fourth inequality too. In particular $y_j\ne y_\ell$.

Put $B=Z+y_\ell$. We claim that each proper subset respects the floors $t_j,\ell(V_\ell),u(S)$. Otherwise take a minimal violating subset $W$. If $j$ or $u$ wins, assign $W$ to the winner alongside $\ell$ on $V_\ell$. By~\eqref{eq:common2} and minimality they meet Lemma~\ref{lem:threshold} for $H$, with a spare. This contradicts $u(S)>h_u(H)$. If only $\ell$ wins, put $j$ on $V_j$. Give $W$ to $\ell$ if it omits $y_\ell$. Otherwise replace $y_\ell$ in $W$ by $y_j$. This increases its $\ell$-value and lowers its $j$-value, which was at most $t_j$. Also $\ell(V_j)<t_\ell$ by~\eqref{eq:common2} in the other order. The pair leaves $y_j$ spare in the first case or a good of $Z\setminus W$ in the second. This again contradicts Lemma~\ref{lem:threshold}.

With $u,\ell$ on $S,V_\ell$, Displacement with $H,B$ vacant makes $B$ unblocked. Assign $H,V_\ell,B$ to $j,\ell,u$. This is a complete witness by~\eqref{eq:common2}, the bounds on deletions of $B$, and $U\subseteq B$. A minimal blocked set $N\subsetneq V_\ell$ would give an exit by the same four choices above, now using $j(H)>t_j>j(V_\ell)$. Otherwise the displayed assignment is a certificate.
\end{proof}

\begin{proof}[Proof of Lemma~\ref{lem:repair}, part 2]

Suppose $k(S)>h_k(H)$ for some $k$. Equality is excluded by genericity. Complete the pair outside $SH$ by Pair completion, obtaining $U,V$ for $u,v$. The two outside comparisons persist. We show that the remaining row $j$ can hold $H$ and prefers it to $S$.

If $u(S)>u(U)$, the best of $S,U,V$ for $j$ must fall below $h_j(H)$. Otherwise a favorite $S$ or $U$ witnesses $H$ with the other given to $u$, and a favorite $V$ contradicts Lemma~\ref{lem:common}. The argument is symmetric for $v$. If both owners prefer their holdings to $S$, compare
\[
 j(S),\qquad h_j(H),\qquad r=\max\{h_j(U),h_j(V)\}.
\]
If $j(S)$ is largest, assign $S$ to $j$ to witness $H$. If $r$ is largest, give $j$ a deletion attaining at least $r$ from the responsible holding. This row and the opposite owner meet Lemma~\ref{lem:threshold} with the deleted good spare, contrary to the choice of $k$. Thus $h_j(H)$ is largest. This proves our claim in all cases.

We have obtained a complete witness $H,U,V$ for $j,u,v$ with $j(H)>j(S)$. If all three prefer their holdings to $S$, Lemma~\ref{lem:satisfied} makes this a certificate. Otherwise say $u(S)>u(U)$. Giving $S$ to $u$ witnesses $U$. Thus the only possible blocked deletion is in $V$. Return the certificate if no deletion of $V$ is blocked. Otherwise choose a minimal blocked set $N\subsetneq V$ and let $v$ choose among $S,U,H,N$. Here $j$ accepts $N,U$ because it accepted $V,U$. A choice of $S$ or $U$ witnesses $N$ with $u$ taking the other. A choice of $H$ contradicts Lemma~\ref{lem:common} for $N$, with $v,j$ the two candidates for $H$. A choice of $N$ contradicts Lemma~\ref{lem:double}. This proves part 2.

\end{proof}

\paragraph{How to run the repair.}
For part 1, find one blocked deletion and shrink it to a minimal blocked set $H$. For part 2, check the three inequalities first. Only a failed comparison requires the construction. If all three inequalities hold in part 1, apply the displacement argument in Section~\ref{sec:improving-bundle}. The induction in Lemma~\ref{lem:common} makes a single recursive call with a smaller sum of cardinalities, and only as a final step. A failed threshold comparison ends the phase. Thus there is at most one call that runs the search of Section~\ref{app:threshold} in a phase. All other uses of the threshold conclusion just check three numbers.

\section{Proof of the Three-Agent Threshold Lemma}\label{app:threshold}

We adapt the structural argument of \citet[Appendix B]{Li2026}. Throughout, $S$ is fixed for a phase. We use the early termination convention of \Cref{sec:tools}. Values are positive and generic. For a blocked set $H$ disjoint from $S$, put
\[
 t_i=h_i(H),\qquad G=M\setminus(S\cup H).
\]
Call $i$ \emph{high} if $i(S)>t_i$ and \emph{low} if $i(S)<t_i$. Since $H$ contains at least two goods, $t_i>0$ and genericity excludes equality. Until Section~\ref{app:omitted}, $H$ need not be minimal.

A \emph{pair} consists of two agents with disjoint holdings in $G$. They accept each other and $H$. Each strictly prefers its holding to $S$, and a spare remains in $G$. Lemma~\ref{lem:threshold} asserts that a pair for a minimal blocked set forces all three agents to be low. We first study what happens when either of two agents can take the same holding. We then rule out a high omitted agent, followed by a high participant.

We use $h_i(B)\le \rho_i(B)<i(B)$ for nonempty $B$ and monotonicity of $h_i$ under inclusion. When we replace a good by a cheaper one, we compare full values or deletion maxima $\rho_i$. We never presume that this substitution reduces $h_i$. In an assignment displayed as a list, the order of agents is specified locally. A minimal set exceeding one of several floors is inclusion-minimal for their disjunction. Thus every deletion meets all the upper bounds given by the floors.

\subsection{Two Possible Owners}

Suppose that $M=SHVPL$ is a disjoint union with $L\ne\varnothing$. Agent $u$ on $P$ accepts $H,V$ and prefers $P$ to $S$. Either $i$ or $j$ can hold $V$ accepting $H,P$. We call them \emph{alternative owners}. Write
\[
 q_k=\max\{t_k,h_k(V)\}\qquad(k=i,j,u).
\]
The two choices of owner limit how many goods can be left over. They also constrain the other owner's value for a deletion of $V$.

\begin{lemma}[Alternative owners]\label{lem:threshold-alternatives}
There is exactly one spare $x$. We have
\begin{equation}\label{eq:thresh-A}
 \max\{k(P),k(S)\}<q_k\quad(k=i,j),\qquad u(P)<h_u(S+x).
\end{equation}
If $h_i(V)>t_i$ and $I$ is a maximum-value deletion of $V$ for $i$, then
\begin{equation}\label{eq:thresh-A2}
 \max\{j(P),j(I),j(S)\}<t_j .
\end{equation}
\end{lemma}
\begin{proof}
For $x\in L$ put $B=P(L-x)$ and $T=S+x$. We first show $k(B)<q_k$ for both candidates. Put $s_k=\max\{q_k,h_k(P)\}$. If $B$ reaches either $q_k$, it reaches the corresponding $s_k$ since it contains $P$. Take a minimal $E\subseteq B$ reaching either $s_k$, say $s_i$. Let $Q$ be $u$'s favorite of $E,P$. Apply Three trials outside $HT$ with floors $s_i,s_j,u(Q)$. Omitting $u$, give $E,V$ to $i,j$. Omitting either candidate, put $u$ on $Q$ and the other candidate on $V$. Both candidate floors cover $E$ by minimality and cover $P,V,H$ by definition. The floor $u(Q)$ covers all four. Since $T$ is blocked, this gives an exit at $H$.

Now $u$ on $B$ and either candidate on $V$ accept each other and $H$. If $u$ accepts $T$, Displacement forces both candidates on $V$ to reject $T$. Take a minimal subset of $T$ reaching $i(V)$ or $j(V)$. Give it to a winner, $V$ to the other candidate and $B$ to $u$. This witnesses $H$. Hence $u(B)<h_u(T)$. Two spares are impossible, since choosing $x$ cheaper for $u$ than another spare gives $u(B)>u(S+x)$. If $S$ reaches either $q_k$, a minimal subset reaching one of them, together with $V,P$ for the other candidate and $u$, witnesses $H$. This proves~\eqref{eq:thresh-A}.

If $h_i(V)>t_i$, a best deletion $I$ satisfies
\[ i(I)=\rho_i(V)\ge q_i>\max\{i(P),i(S)\}. \]
We have $j(I)<\max\{t_j,h_j(P)\}$, since otherwise $I$ could replace $V$ with two spares. If $j(P)\ge t_j$, then $j(P)>j(I)$. Apply Three trials outside $H(S+x)$ with floors $i(I),j(P),u(P)$. Omitting $i$, put $j,u$ on $V,P$. Omitting $j$, put $i,u$ on $I,P$. Omitting $u$, put $i,j$ on $I,P$. The omitted floors suffice since $i(I)\ge h_i(V)$, $j(P)>j(I)$, and $I\subset V$. Again we obtain an advance. Thus $j(P),j(I)<t_j$. If $j(S)\ge t_j$, assigning $I,S,P$ to $i,j,u$ witnesses $H$.
\end{proof}

\subsection{Moving the Spare}\label{app:move-spare}

Let $M=SHVP+x$, where $u$ on $P$ accepts $H,V$ and prefers $P$ to $S$. Put $Z=P+x$ and $R=SZ$. We want to give $Z$ to $u$. The following two situations let us control objections by $i,j$.
\begin{enumerate}
\item With alternative owners, take the same reference $C_k=V$ and budget $r_k=q_k$ for $k=i,j$.
\item When $H,V$ are both blocked sets, take for each $k=i,j$ any reference $C_k\in\{H,V\}$ with $k(C_k)\ge q_k$, and put $r_k=k(C_k)$.
\end{enumerate}
In each situation, the bundle opposite $C_k$ in $\{H,V\}$ is blocked. We first justify the choice in the second situation.

\begin{lemma}[Admissible references]\label{lem:threshold-references}
If $H,V$ are both blocked sets, then $\max\{k(S),k(P)\}<q_k$ for $k=i,j$. Every reference in the second situation strictly beats $P$ for its candidate.
\end{lemma}
\begin{proof}
Displacement with $H,V,S+x$ vacant implies $h_u(S+x)>u(P)$. We claim $k(P)<q_k$. Otherwise, if $k(P)>k(S+x)$, give $P,S+x$ to $k,u$. If $k(P)<k(S+x)$, let $u$ balance $P,S+x$ and let $k$ choose. The split guarantees $u$ at least $u(P)$ and EFX on either side. Row $k$ gets more than $k(P)$ by averaging. In both cases Displacement with $H,V$ gives an advance. Now $k(S)\ge q_k$ would allow $k,u$ to hold $S,P$, again a contradiction.
\end{proof}

Thus, in either situation,
\[
 k(C_k)\ge r_k\ge q_k,\qquad r_k>\max\{k(S),k(P)\},\qquad u(P)<h_u(S+x).
\]
The next bound limits the full value of the pool $R$. It also gives a way to certify all deletions of the enlarged holding.

\begin{lemma}[Budget and deletion bounds]\label{lem:threshold-budget}
For $k=i,j$ we have $k(R)<2r_k$. Every deletion of $V$ is unblocked. If both candidates on their references accept $Z$, every deletion of $Z$ is unblocked.
\end{lemma}
\begin{proof}
Apply Two budgets to $R$ with budgets $r_i,r_j$ and floor $u(P)$. The split $P,S+x$ qualifies. In a forbidden pair~\eqref{eq:forbidden}, give the minimal non-small set to a budget winner, the other candidate its reference, and the remaining set of the pair to $u$. Minimality and the deletion bounds in~\eqref{eq:forbidden} ensure mutual acceptance. This witnesses the blocked set opposite the assigned reference. Thus $R$ splits into two small sets. Neither can tie either positive budget by genericity, giving the bound. We first check the two totals. We run the cut only when a bound fails, in which case the two-small-sides outcome is impossible and the procedure ends the phase.

A blocked deletion of $V$ would coexist with $H$ and $u$ on $P$ with two spares. This contradicts the two-spare consequence of Displacement. Now suppose both references suffice against $Z$ and $Z-f$ is blocked. Either candidate on its reference must reject $S+f$, by Displacement with $Z-f,S+f$ and the opposite blocked set vacant. Give a minimal subset of $S+f$ exceeding either reference value to a winner. Give the other candidate its reference. They accept each other by minimality and choice, and both accept $Z-f$ and the opposite blocked set. This contradicts Displacement.
\end{proof}

We can bound even the largest deletion of $Z$ unless the third agent values both $S$ and $V$ very little.

\begin{lemma}[Bounding every deletion]\label{lem:threshold-spare}
In the second situation $\rho_k(Z)<r_k$ for both candidates. In the first, failure of either bound implies
\begin{equation}\label{eq:thresh-B3}
 u(S),u(V)<t_u .
\end{equation}
\end{lemma}
\begin{proof}
Suppose a proper subset of $Z$ exceeds $r_k$ for one candidate $k$ and let $E$ be minimal for this candidate. Equality is excluded by genericity. Write $\ell$ for the other candidate and $N=R\setminus E$. Then $N\supsetneq S$ is blocked, and $k(N)<r_k$ by Lemma~\ref{lem:threshold-budget}.

If a deletion of $E$ exceeds $r_\ell$ for $\ell$, then $\ell(N)<r_\ell$ by the same bound. Give that deletion to $\ell$ and $C_k$ to $k$. Minimality ensures that $k$ accepts the deletion. Displacement with $N$ and the blocked set opposite $C_k$ gives an advance. Thus $\rho_\ell(E)\le r_\ell$. With $k$ on $E$ and $\ell$ on $C_\ell$, only $\ell$ can reject $N$, so it must. Hence $\ell(N)>r_\ell$ and $\ell(E)<r_\ell$.

If $u(E)\ge q_u$, take a minimal $J\subseteq N$ exceeding $r_\ell$ for $\ell$ or $u(E)$ for $u$. In order $k,\ell,u$, give $C_k,J,E$ if $\ell$ wins and $E,C_\ell,J$ if $u$ wins. In either case we witness the blocked set opposite the assigned reference. Indeed $k(C_k)\ge\rho_k(E)$ by minimality of $E$, $k(N)<r_k$, and $\ell(E)<r_\ell$. Thus $u(E)<q_u$. Now $u(S)\ge q_u$ would make $E,C_\ell,S$ a witness as well, so $u(S)<q_u$.

Suppose $A\in\{H,V\}$ has a blocked set opposite it and $u(A)>q_u$. Take a minimal $J\subseteq N$ exceeding $r_\ell$ or $u(A)$ in the corresponding row. Give $E,J,A$ if $\ell$ wins and $E,C_\ell,J$ if $u$ wins. The same bounds witness a blocked set. When both $H,V$ are blocked, take $A$ attaining $h_u(A)=q_u$ for a contradiction. With alternative owners we obtain $u(V)\le q_u$. Since $u(V)>h_u(V)$, this forces $q_u=t_u$ and gives~\eqref{eq:thresh-B3}.
\end{proof}

We use two consequences when all deletions of $H$ are unblocked. With two blocked sets, \emph{distinct references} give a certificate by assigning $C_i,C_j,Z$. With alternative owners and $u$ high, a candidate who can hold $H$ accepting $V$ also gives a certificate. Assign $H$ to this candidate, $V$ to the other, and $Z$ to $u$. Both candidates reach their budgets. In both cases Lemmas~\ref{lem:threshold-budget} and~\ref{lem:threshold-spare} supply all deletion and acceptance claims.

\subsection{A High Omitted Agent}\label{app:omitted}

From here on $H$ is minimal. If a high agent is omitted, its favorite holding gives a second choice of owner. This determines both the number of spares and which agents are low.

\begin{lemma}[A high omitted agent]\label{lem:threshold-omitted}
Suppose a pair omits a high agent $d$. Let $V$ be its favorite holding, owned by $j$, and $P$ the other holding, owned by $u$. There is exactly one spare $x$, and
\begin{equation}\label{eq:thresh-C}
 h_d(V)>\max\{d(S),d(P)\},\qquad
 t_j>\max\{j(S),j(P),\rho_j(V)\},\qquad
 t_u>\max\{u(S),u(V)\}.
\end{equation}
In particular $H,P,V$ for $j,u,d$ witness $S$ with a spare.
\end{lemma}
\begin{proof}
If $d(V)<d(S)$, putting $d$ on $S$ witnesses $H$. Thus $d,j$ are alternative owners of $V$. Lemma~\ref{lem:threshold-alternatives} gives a single spare and the first inequality since $d$ is high. This one-spare conclusion holds for every pair omitting $d$. If $h_j(V)\ge t_j$, a best deletion of $V$ for $j$ reaches $q_j>\max\{j(P),j(S)\}$ and could replace $V$ in the pair, leaving two spares. Thus $q_j=t_j$. The same replacement excludes $\rho_j(V)\ge t_j$.

Try assigning $P+x,V,H$ to $u,d,j$. Only $d,j$ may object, and only to $P+x$. If $\rho_k(P+x)\le q_k$ for both $k=d,j$, both references $V$ suffice too, so Lemma~\ref{lem:threshold-budget} gives a certificate. Now~\eqref{eq:thresh-B3} gives the last inequality. Omitting $x$ removes both possible objections.
\end{proof}

The next observation lets us improve the holding of a high agent whenever the other two can occupy the same position.

\begin{lemma}[Improving the high agent]\label{lem:threshold-improve}
With alternative owners $i,j$ of $V$ and a high $u$ on $P$, there is a witness of $S$ with a spare, one candidate on $H$ and $u$ on $P+x$.
\end{lemma}
\begin{proof}
By the certificate consequence of Section~\ref{app:move-spare}, both candidates on $H$ reject $V$. Let $I$ be a best deletion of $V$ for $i$. Lemmas~\ref{lem:threshold-alternatives} and~\ref{lem:threshold-spare} give
\[
 i(I)\ge q_i=h_i(V)>i(H),\qquad
 i(I)>\rho_i(P+x),\qquad j(I),j(P),j(S)<t_j .
\]
If $j$ on $H$ rejects $P+x$, give $j$ a best deletion of $P+x$ alongside $i$ on $I$. This gives a pair omitting $u$ with two spares, contrary to Lemma~\ref{lem:threshold-omitted}. Otherwise $I,H,P+x$ for $i,j,u$ work. The item deleted from $V$ is spare.
\end{proof}

\subsection{A Local Search with One High Agent}\label{app:one-high}

Suppose $d$ is the unique high agent. A \emph{pair state} consists of a pair of low agents. Write $D$ for the holding preferred by $d$. Lemma~\ref{lem:threshold-omitted} also gives a \emph{witness state}, defined by
\begin{equation}\label{eq:thresh-family}
 H,W,D\ \text{held by }i,j,d\ \text{in a witness for }S,\qquad
 d(D)>d(S),\qquad G\setminus(W\cup D)\ne\varnothing .
\end{equation}
Here $i,j$ are the two low agents in either order. The search can start in either state. Write $C=G\setminus D$ and $\lambda=d(D)$. All deletions of $D$ are unblocked. Indeed, a blocked deletion would leave two spares opposite $H$ with $j$ seated on $W$, giving an exit by Displacement.

Augment $\Gamma_d$ for this search with the midpoints $(d(G)-d(x))/2$ for $x\in G$. Let $\theta$ be the first point of this fixed list above $\lambda$. We say $d$ gains a rank if the new holding reaches $\theta$. For $x\in C$,
\begin{equation}\label{eq:midpoint}
 d(C-x)>\lambda\quad\Longrightarrow\quad
 d(G)-d(x)\ge 2\theta\quad\Longrightarrow\quad d(C-x)>\theta.
\end{equation}
We use three kinds of update.
\begin{enumerate}[label=(\roman*)]
\item Give $d$ a rank gain.
\item Append a good to $D$ or replace a good by one of greater $d$-value.
\item Switch from a witness state to a pair state with the same $D$.
\end{enumerate}
A low pair containing a holding $D'$ worth at least $\lambda$ always gives its favorite to $d$ when we use~\eqref{eq:thresh-C}. If that favorite differs from $D'$, its test exceeds $d(D')$, so it reaches $\theta$ by the threshold property. Hence a proposed update of type (ii) or (iii) through such a pair can only improve if the favorite changes. A low pair with two spares gives an immediate exit by Lemma~\ref{lem:threshold-omitted}.

\paragraph{Two valuable sides.}
A strict increase below the next threshold need not be useful. The next observation will turn two such increases on disjoint bundles into a full rank gain. It also gives a way to deal with several spares at once.

\begin{lemma}[Splitting off the spares]\label{lem:many}
In a witness state, suppose $G=AB$, $D\subsetneq A$ and $W\subsetneq B$.
\begin{enumerate}
\item If $d(A),d(B)\ge\theta$, we obtain a rank gain or an exit.
\item If $A=D+g$ for a designated spare $g$, we obtain an update, an exit, or a witness with the same $D$ and sole spare $g$.
\end{enumerate}
\end{lemma}
\begin{proof}
On either side call $Z$ a winner if $i(Z)>i(H)$ or $d(Z)\ge\theta$, giving $d$ priority. For a minimal winner $Z$, each proper subset $P$ satisfies
\[
 i(P)\le i(H),\qquad d(P)<\theta .
\]
In particular $i$ and $d$ accept $Z$ at the old utilities. An $i$-winner is proper in any side worth at least $\theta$ to $d$.

In part 1 let $Z$ be a minimal winner in $A$. In part 2 use a minimal winning proper subset of $A$ if one exists. Otherwise put $Z=A$ and designate $d$ as its recipient. In either case $i$ accepts $Z$ and the two displayed bounds hold for every proper subset.

If $j(W)\ge\rho_j(Z)$, keep $j$ on $W$ and assign $Z$ to its recipient. Row $d$ either gains a rank or appends $g$. A win by $i$ gives a low pair with two spares, one from each side. Otherwise take a best deletion $P$ of $Z$ for $j$. Then $j(P)>j(W)$.

Choose a minimal winner $F$ in $B$ in part 1, or a minimal winning proper subset in part 2. If no such subset exists in part 2, then $\rho_i(B)\le i(H)$ and $\rho_d(B)<\theta$. Give $B$ to $j$ and leave $g$ spare. Otherwise, if $j(P)\ge\rho_j(F)$, give $P$ to $j$ and $F$ to its winner. A win by $d$ suffices since $d(F)\ge\theta>d(P)$. A win by $i$ gives a low pair with two spares.

Finally, if $j(P)<\rho_j(F)$, let $Q$ be a best deletion of $F$ for $j$. We have $j(Q)>j(P)=\rho_j(Z)$. Give $Q$ to $j$ and assign $Z$ as in the first trial. Both $i,d$ accept $Q$ by the displayed bounds, and a good remains spare in $B$. This also covers an append in part 2.
\end{proof}

\paragraph{What prevents an append?}
The row holding $H$ can sometimes leave it and form a low pair. In the remaining case a failed append to $D$ identifies a bundle wanted by a low agent.
\begin{lemma}\label{lem:threshold-max}
From a witness state we can update, exit, or establish
\begin{equation}\label{eq:thresh-D3}
 i(D),i(W)<t_i .
\end{equation}
If $g$ is the only spare, we can also update, exit, or find a proper subset $R$ of $D+g$, accepted at all current utilities, with
\[
 \big(i(R)>i(H)\ \text{or}\ j(R)>j(W)\big),\qquad d(R)<\theta .
\]
\end{lemma}
\begin{proof}
If $i(D)\ge\max\{t_i,h_i(W)\}$ use the pair $D,W$. Otherwise $i(W)\ge t_i$ implies $i(W)\ge h_i(D)$, since either $i(D)<t_i$ or $i(D)<h_i(W)$. Now $i,j$ are alternative owners of $W$ with $d$ on $D$. Row $i$ can also hold $H$ accepting $W$. The certificate consequence of Section~\ref{app:move-spare} applies. This proves~\eqref{eq:thresh-D3}.

For the second assertion choose a minimal proper subset $R$ of $D+g$ satisfying either low comparison or reaching $\theta$ for $d$. Minimality and the threshold property give acceptance by all rows. If $d$ wins, replace $D$ by $R$ and keep a spare. Otherwise $R$ works.

If no such subset exists, append $g$ to $D$. This gives a complete witness. Every deletion of $W$ is unblocked by the two-spare consequence before appending. Unless we have a certificate, some deletion $N=D+g-f$ is blocked. Lemma~\ref{lem:threshold-references} with $H,N$ and $j$ on $W$ gives $h_d(N)>d(S)$. The distinct references $N$ for $d$ and $H$ for $i$ suffice, since $i$ accepts $N$ in the enlarged witness. This gives a certificate.
\end{proof}

\subsection{Reducing to a Complementary Cut}

We now compare $D$ with its entire complement. As soon as $d$ accepts every deletion of $C$, we stop trying to increase the rank. The two low agents then determine the remaining exchanges.

\begin{lemma}[Complementary cut]\label{lem:threshold-cut}
In a bounded number of trials we obtain an exit, an update, or a state with
\begin{equation}\label{eq:thresh-D1}
 \rho_d(C)\le\lambda=d(D).
\end{equation}
At least one low agent reaches its threshold on a proper subset of $C$. In a pair state both do. If both do, then for each low agent $k$,
\begin{equation}\label{eq:thresh-D2}
 \rho_k(D)<t_k,\qquad\text{and in a witness state}\quad k(D)<t_k .
\end{equation}
\end{lemma}
\begin{proof}
\emph{Pair state.}
Use the notation $D=V$, $W=P$, $g=x$ of Lemma~\ref{lem:threshold-omitted}. If $Y=C-p$ has $d(Y)>\lambda$, it reaches $\theta$ by~\eqref{eq:midpoint}. Suppose $j(Y)\ge t_j$. The budget bound for $SC$ gives $j(S+p)<t_j$ and $d(S+p)<q_d$, since $d(Y)>d(V)\ge q_d$. Let $d$ balance $V,Y$ and let $j$ choose. Row $d$ gets at least $d(V)$ and $j$ at least $t_j$ by averaging. Both accept each other, $H$ and $S+p$. Displacement gives an exit.

Thus $j(Y)<t_j$. If $u(Y)\ge t_u$, then $Y,V$ for $u,j$ form a low pair by~\eqref{eq:thresh-C}. Otherwise $H,V,Y$ for $u,j,d$ form a witness with spare $p$. Either choice gives a rank gain. This proves~\eqref{eq:thresh-D1} unless we update. Row $u$ reaches threshold on $P$. If no proper subset of $C$ reaches $t_j$, assigning $C,V,H$ to $u,d,j$ works. Both $d,j$ on $V$ accept $C$, so Lemma~\ref{lem:threshold-budget} supplies the deletion conditions. Otherwise both reach threshold and~\eqref{eq:thresh-C} gives~\eqref{eq:thresh-D2}.

\emph{Witness state.}
Use the first part of Lemma~\ref{lem:threshold-max} for~\eqref{eq:thresh-D3}. If~\eqref{eq:thresh-D1} already holds, go to the final paragraph, even with several spares. Otherwise fix $p\in C$ with $d(C-p)>\lambda$. Apply part 2 of Lemma~\ref{lem:many} if necessary, and use Lemma~\ref{lem:threshold-max} again for~\eqref{eq:thresh-D3} and $R$ with sole spare $g$.

If $d(W)>\lambda$, then $d(W)>\theta$ by~\eqref{eq:midpoint}. If $i$ wants $R$, meaning $i(R)>i(H)$, use the low pair $R,W$. Otherwise give $R,W$ to $j,d$ with $i$ on $H$. Both transitions attain at least $d(W)$. We may therefore assume $d(W)<\lambda$.

Choose $F\subseteq C-p$ minimal for
\[
 i(F)>i(H),\qquad j(F)>j(W),\qquad\text{or}\qquad d(F)\ge\theta .
\]
Such a set exists by~\eqref{eq:midpoint}, and every row accepts it at its old utility. If $j$ wins, replace $W$ by $F$. If $i$ wins, we may have to change the owner of $H$. If $j(F)\ge\max\{t_j,j(D)\}$, replace $W$ by $F$ and use the first part of Lemma~\ref{lem:threshold-max}, since $i(F)>t_i$. Otherwise, if $j(D)\ge t_j$, then $j(D)>j(F)$ and $F,D$ form a low pair by~\eqref{eq:thresh-D3}. In the remaining case $j(D),j(F)<t_j$, so give $F,H,D$ to $i,j,d$.

Each replacement either exits, updates or gives a witness with $D$ unchanged and $p$ spare. In the last case use part 2 of Lemma~\ref{lem:many} with designated spare $p$ if necessary. This leaves $C-p$ as the other holding. Apply Lemma~\ref{lem:threshold-max} anew with sole spare $p$ and the current owners to obtain a fresh $R\subsetneq D+p$ unless we update or exit. The preceding argument for $d(W)>\lambda$ now applies.

We are left with $d$ alone winning $F$. Since $d(W)<\lambda$ and $C=W+g$, we have $g\in F$. Suppose first that $i$ wants $R$. Then $R,W$ form a low pair with exactly one spare. By~\eqref{eq:thresh-D3}, $R=D-y+g$ with $i(g)>i(y)$. If $d(g)>d(y)$ use this pair and update by a swap. Otherwise $d(y)>d(g)$. In either ordering of $R,W$,~\eqref{eq:thresh-C} gives $j(R)<t_j$. Put $Y=F-g+y$. Then $d(Y)>d(F)\ge\theta$ and
\[
 i(Y)<i(F)\le i(H)<i(R).
\]
If $j(Y)\ge t_j$, use the low pair $R,Y$. Otherwise give $R,H,Y$ to $i,j,d$. In the latter case $d$ accepts $R$ at the old utility and $j$ accepts both rivals. A spare remains outside $F$ in $C$.

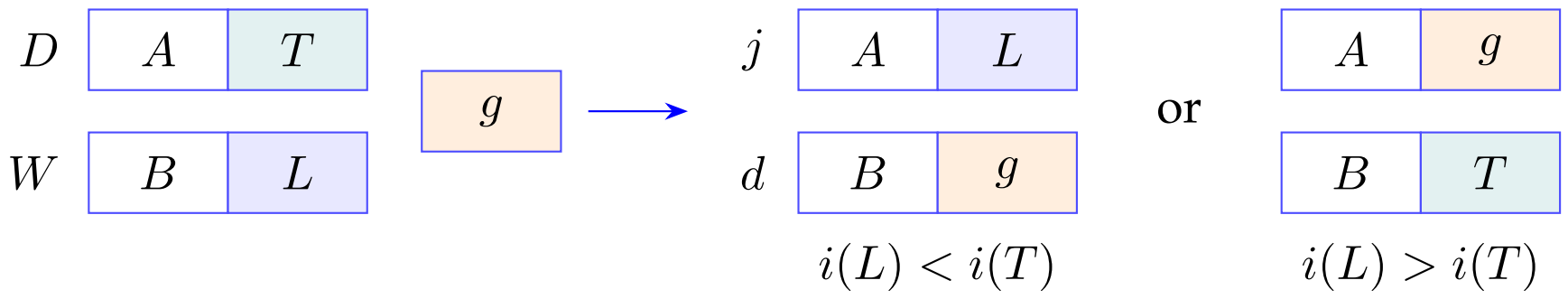
\begin{figure}[ht]
\centering
\begin{tikzpicture}[>=Stealth, cell/.style={draw=blue!70,minimum width=1.02cm,minimum height=.59cm,inner sep=2pt,font=\small},lab/.style={font=\small,anchor=east}]
\node[lab] at (-.59,.45) {$D$};
\node[lab] at (-.59,-.45) {$W$};
\node[cell] at (0,.45) {$A$};
\node[cell,fill=teal!11] at (1.02,.45) {$T$};
\node[cell] at (0,-.45) {$B$};
\node[cell,fill=blue!9] at (1.02,-.45) {$L$};
\node[cell,fill=orange!13] at (2.44,0) {$g$};
\draw[->,blue] (3.15,0)--(3.88,0);
\node[lab] at (4.58,.45) {$j$};
\node[lab] at (4.58,-.45) {$d$};
\node[cell] at (5.2,.45) {$A$};
\node[cell,fill=blue!9] at (6.22,.45) {$L$};
\node[cell] at (5.2,-.45) {$B$};
\node[cell,fill=orange!13] at (6.22,-.45) {$g$};
\node[font=\small] at (7.48,0) {or};
\node[cell] at (8.74,.45) {$A$};
\node[cell,fill=orange!13] at (9.76,.45) {$g$};
\node[cell] at (8.74,-.45) {$B$};
\node[cell,fill=teal!11] at (9.76,-.45) {$T$};
\node[font=\small] at (5.71,-1.14) {$i(L)<i(T)$};
\node[font=\small] at (9.25,-1.14) {$i(L)>i(T)$};
\end{tikzpicture}
\caption{The proposals $A+g$ for $j$ and $B+g$ for $d$ compete for $g$. The third agent $i$ keeps $H$ and determines which proposal to keep by comparing $L$ and $T$. The first assignment releases $T$ and the second releases $L$.}
\label{fig:cross}
\end{figure}

\emph{Exchanging the discarded parts (Figure~\ref{fig:cross}).}
Finally $j$ wants $R$. If $j(D)>j(W)$, give $D,F$ to $j,d$ while $i$ keeps $H$. Otherwise $g\in R$. Write $R=A+g$, $F=B+g$, $D=AT$, $W=BL$. Since $j(F)<j(W)<j(R)$ and $j(D)<j(W)$, we have $j(L)>j(g)>j(T)$. Also
\[
 d(T)-d(L)=\lambda-d(W)+d(F)-d(R)>0 .
\]
If $i(L)<i(T)$, give $AL,F$ to $j,d$. The first beats $R$ for $j$ and is cheaper than $D$ for $i,d$. This gives a rank gain.

Otherwise give $R,BT$ to $j,d$. The bundle $BT$ is cheaper than $W$ for $i,j$, and
\[
 d(BT)=\lambda+d(F)-d(R)>\lambda .
\]
Thus we have a witness with $L$ spare. If $d(BT)<\theta$, the exchange has left \emph{two} holdings strictly between $\lambda$ and $\theta$, since $d(R)=\lambda+d(F)-d(BT)>\lambda$. For each $x\in L$ we have $d(G-x)>2\lambda$, hence $d(G-x)\ge 2\theta$ by the midpoint thresholds. In particular
\[
 d(L)-\max_{x\in L}d(x)\ \ge\ (\theta-d(BT))+(\theta-d(R)).
\]
Take a shortest prefix $E$ of any ordering of $L$ with $d(BT)+d(E)\ge\theta$. Its excess is smaller than the largest spare value. Thus $d(R)+d(L\setminus E)\ge\theta$, and both parts of $L$ are nonempty. Apply part 1 of Lemma~\ref{lem:many} to the new witness with sides $(BT)E$ and $R(L\setminus E)$. The next threshold is unchanged. This gives a rank gain or an exit.

\emph{Finishing a witness state.}
When~\eqref{eq:thresh-D1} holds, row $j$ reaches threshold on $W\subsetneq C$. If $i$ reaches $t_i$ on a proper subset of $C$, take a minimal such $U$. If $j(D)\ge t_j$ and $j(D)\ge h_j(U)$, use the low pair $U,D$. If $t_j\le j(D)<h_j(U)$, the assignment $H,U,D$ is a witness, since $\rho_i(U)\le t_i$ and~\eqref{eq:thresh-D1} holds. The first part of Lemma~\ref{lem:threshold-max} now applies since $i(U)\ge t_i$. Thus $j(D)<t_j$, completing~\eqref{eq:thresh-D2}.
\end{proof}

\subsection{Both Low Agents Reach Threshold}\label{app:both-low}

Fix $D,C$ from Lemma~\ref{lem:threshold-cut}. Suppose each low agent reaches its threshold on some proper subset of $C$. Check every one-good deletion of $C$ for a common success. This suffices by inclusion. Unless we can update or exit, no proper subset can serve both. Otherwise they are alternative owners of that subset with $d$ on $D$, by~\eqref{eq:thresh-D1}--\eqref{eq:thresh-D2}. Lemma~\ref{lem:threshold-improve} then appends the spare to $D$, an update of type (ii).

Write $k,\ell$ for either ordering of the low agents. Let $p_k$ be the cheapest good of $C$ for $k$ and $W_k=C-p_k$. We have
\begin{equation}\label{eq:thresh-E1}
 p_k\ne p_\ell,\qquad k(W_k)\ge t_k>k(W_\ell),\qquad k(p_\ell)>k(p_k).
\end{equation}
Thus $W_k,H,D$ for $k,\ell,d$ give a witness with spare $p_k$. The next bounds hold unless we make one of the specified updates or exit. The two possible spares impose opposite restrictions. At least one must be expensive enough to prevent enlarging $S$. Neither can be expensive enough to improve $D$ by a swap.

\begin{lemma}[Two bounds on spare values]\label{lem:threshold-descent}
Put $r=\rho_d(S)$. Then
\begin{equation}\label{eq:thresh-E2}
 \min_{y\in D}d(y)>\max\{d(p_k),d(p_\ell)\}>\lambda-r .
\end{equation}
For either spare $p\in\{p_k,p_\ell\}$ and either low agent $a$,
\begin{equation}\label{eq:thresh-descent}
 a(U+p)<t_a\quad(U\subseteq D,\ |D\setminus U|\ge 2),\qquad
 \rho_a(D-y+p)\le t_a\quad(y\in D).
\end{equation}
\end{lemma}
\begin{proof}
Suppose both spare values are at most $\lambda-r$. For either order,
$\rho_d(S+p_k)=\max\{d(S),r+d(p_k)\}\le\lambda$.
Displacement with $H,S+p_k$ vacant and $W_k,D$ occupied forces $k(W_k)<h_k(S+p_k)$. Start with $J=S$ and try giving $W_k,J+p_k,D$ to $k,\ell,d$. Maintain $\ell(J+p_k)\ge t_\ell$. Initially this follows from $\ell(p_k)>\ell(p_\ell)$ and $\ell(S+p_\ell)>\ell(W_\ell)$. Agent $\ell$ accepts $H,W_k,D$ by~\eqref{eq:thresh-D2} and~\eqref{eq:thresh-E1}. Agent $d$ accepts everything by~\eqref{eq:thresh-D1} and the assumed bounds. Only $k$ may reject $J+p_k$. A violating deletion must remove $s\in J$, since $k(J)\le k(S)<t_k$. Then
\[
 k(J-s+p_\ell)>k(J-s+p_k)>k(W_k)\ge t_k.
\]
Interchange $k,\ell$ and remove $s$ from $J$. The invariant persists and $J$ shrinks, so a witness of $H$ must result.

For the first assertion of~\eqref{eq:thresh-descent}, suppose a violation exists and minimize $|U|$ across both agents and both spares. For each choice take successive prefixes of $D$ in decreasing order of the corresponding values. This suffices by additivity. Say $k$ wins. Give $U+p_\ell$ to $k$ and $W_\ell$ to $\ell$. By~\eqref{eq:thresh-E1}, $k$ reaches threshold and accepts $W_\ell$. If $\ell$ rejects $U+p_\ell$, a violating deletion removes an item of $U$ by~\eqref{eq:thresh-D2}, contradicting minimality. This gives a pair with two spares omitting $d$, impossible by Lemma~\ref{lem:threshold-omitted}. For the second assertion, deleting $p$ uses~\eqref{eq:thresh-D2} and deleting another good uses the first assertion.

Now $d(y)<d(p_k)$ would let $D-y+p_k$ replace $D$ alongside $W_k,H$ with spare $y$. The low agents accept the replacement by~\eqref{eq:thresh-descent}. This is a type (ii) update, proving~\eqref{eq:thresh-E2}.
\end{proof}

It follows that $\rho_d(D)<r$. This excludes a pair state, since then $D=V$ in the proof of Lemma~\ref{lem:threshold-cut} and $h_d(V)>d(S)$ by~\eqref{eq:thresh-C}. Thus both low agents value $D$ below threshold by~\eqref{eq:thresh-D2}.

Choose the order so $p=p_k$ satisfies $d(p)>\lambda-r$ and write $q=p_\ell$. Then
\begin{equation}\label{eq:thresh-E3}
 \rho_d(W_k)\le\lambda-d(p)<r,\qquad
 \rho_d(D-y+z)\le\rho_d(D)<r\quad(y\in D,\ z\in\{p,q\}).
\end{equation}
For the first inequality add $p$ to a best deletion of $W_k$ and apply~\eqref{eq:thresh-D1}. For the second use~\eqref{eq:thresh-E2}. We now exchange $p$ with a good of $D$. The single possible objection to this exchange yields a different certificate.

\begin{lemma}[Exchanging the spares]\label{lem:threshold-both}
When both low agents reach threshold on proper subsets of $C$, we obtain an exit or an update.
\end{lemma}
\begin{proof}
For every $y\in D$ we have $\ell(D-y+p)<t_\ell$. Otherwise $D-y+p,W_k,S$ for $\ell,k,d$ witness $H$ by~\eqref{eq:thresh-E1}, \eqref{eq:thresh-descent} and~\eqref{eq:thresh-E3}. Together with $\ell(D)<t_\ell$, this gives $\rho_\ell(D+p)<t_\ell$.

Apply Lemma~\ref{lem:threshold-max} to $W_k,H,D$ for $k,\ell,d$. Unless we already have an update or exit, some proper subset of $D+p$ is desired, meaning that a row values it above its present utility. Agent $d$ cannot desire it since $p$ is cheapest, and $\ell$ cannot by the preceding bound. By~\eqref{eq:thresh-descent} and $k(D)<t_k$, the subset is
\[
 R=D-y+p,\qquad k(R)>k(W_k),\qquad k(y)<k(p)
\]
for some $y\in D$. Put $T=W_k+y$. Then $\rho_k(T)=k(W_k)$.

Try giving $R,H,T$ to $k,\ell,d$. First, $D-y+q,W_\ell$ for $k,\ell$ form a pair with spare $y$, by~\eqref{eq:thresh-E1} and~\eqref{eq:thresh-descent}. The favorite of $d$ has test above $d(S)$ by~\eqref{eq:thresh-C}, so it must be $W_\ell$ by~\eqref{eq:thresh-E3}. Consequently
\[
 d(T)>d(W_\ell)>d(S),\qquad d(q)<\lambda-d(S)<d(p).
\]
Indeed $d(y)>d(p)$ and $\lambda\ge\rho_d(C)\ge\rho_d(W_\ell)+d(q)$. Thus $d$ on $T$ accepts $H,S,R$. Agent $k$ accepts all three rivals by construction. Every deletion of $R$ is unblocked. To see this, let $k,d$ hold $W_k,S$. They accept each other, $H$, and the deletion by~\eqref{eq:thresh-descent} and~\eqref{eq:thresh-E3}. Apply Displacement with $H$ and the deletion vacant.

Suppose $\ell$ on $H$ rejects $T$. Its best deletion is $T-q$, since $\ell(T-y)=\ell(W_k)<t_\ell$ and $q$ is cheapest for $\ell$ in $W_k$. Thus $\ell(q)<\ell(y)$. Now $R,V=T-q$ for $k,\ell$ form a pair with spare $q$, since $k(R)>\rho_k(T)$ and $\ell(R)<t_\ell$. By~\eqref{eq:thresh-C}, $d$ prefers $V$ since $\rho_d(R)<d(S)$. Put $Z=R+q$. Agent $d$ on $V$ accepts $Z$, since $q$ is cheapest in $Z$ for $d$ and $d(V)>d(R)$. Also
$\rho_\ell(Z)\le\rho_\ell(D+p)<t_\ell$
by replacing $y$ with $q$. Thus $\ell$ accepts $Z$ from both $H$ and $V$. Lemma~\ref{lem:threshold-budget} with the common reference $V$ gives all deletions of $Z,V$ as unblocked. Since $\rho_\ell(V)<t_\ell$ by~\eqref{eq:thresh-C}, $Z,H,V$ for $k,\ell,d$ give a certificate.

Otherwise $R,H,T$ give a complete witness. If a deletion $N$ of $T$ is blocked, apply Lemma~\ref{lem:threshold-references} with $H,N$ and $k$ on $R$. It forces $h_d(N)>d(S)$. The distinct references $N$ for $d$ and $H$ for $\ell$ give a certificate. If there is no such deletion, the complete witness already gives a certificate.
\end{proof}

\subsection{Just One Low Agent Reaches Threshold}

The one remaining case for the cut is a witness state with $\rho_i(C)<t_i$ while $\rho_j(C)\ge t_j$. Enlarging $W$ to $C$ is now feasible. A blocked deletion of $C$ lets us reverse the roles of two blocked sets.

\begin{lemma}[Excluding a unique high agent]\label{lem:threshold-one}
If $d$ is the unique high agent, a witness~\eqref{eq:thresh-family} or a pair omitting $d$ yields an exit in $O(mK+m^2)$ updates.
\end{lemma}
\begin{proof}
Run the updates of Lemmas~\ref{lem:threshold-cut} and~\ref{lem:threshold-both}. It suffices to give an exit or another update in the case just described. Lemma~\ref{lem:count-high} below bounds the length of this search. The assignment $H,C,D$ for $i,j,d$ is a complete witness by~\eqref{eq:thresh-D1} and $j(C)>j(W)$. Since all deletions of $H,D$ are unblocked, we can return a certificate unless some $N=C-f$ is blocked. We have $i(N)<t_i$. If $j(N)\ge t_j$, the distinct references $H,N$ with $d$ on $D$ give a certificate. Thus $j(N)<t_j$. Displacement with $H,N,S+f$ vacant forces $h_d(S+f)>\lambda$. Hence
\[
 \rho_d(N)\le\lambda-d(f)<\rho_d(S),
\]
by~\eqref{eq:thresh-D1} and $\lambda>d(S)$.

Use $N$ in place of $H$ and let $i,j$ be alternative owners of the old $H$ with $d$ on $D$. Both candidates qualify by Lemma~\ref{lem:threshold-references} since $k(D)<\max\{h_k(H),h_k(N)\}=t_k$ and $k(H)>t_k>\max\{k(N),k(S)\}$ for $k=i,j$. As $d(S)>h_d(N)$, Lemmas~\ref{lem:threshold-alternatives} and~\ref{lem:threshold-spare} yield
\[
 k(D)<t_k,\qquad \rho_k(D+f)<t_k\qquad(k=i,j).
\]
Also~\eqref{eq:thresh-A2} applies since $h_i(H)=t_i>i(N)$, giving $j(S)<h_j(N)$.

Let $q$ be cheapest for $j$ in $C$ and $K=C-q$. Then $j(K)\ge j(W)\ge t_j>j(N)$, so $q\ne f$. Since $q$ is cheapest in $N$ too, $j(S)<h_j(N)\le j(N)-j(q)$, giving $j(S+q)<t_j$. With $K,D$ held by $j,d$, Displacement with $H,S+q$ forces $h_d(S+q)>\lambda$. Hence $d(q)>\lambda-\rho_d(S)$.

We have $\rho_j(D+q)\le\rho_j(D+f)<t_j$ since $j(q)<j(f)$. Also $i(H)\ge\rho_i(D-y+q)$ for every $y\in D$. Otherwise a violating deletion assigned to $i$ alongside $j$ on $K$ gives a pair with two spares, since $i(K)<t_i$. Thus $d(y)>d(q)$ for every $y$, or $H,K,D-y+q$ would give an improving swap with spare $y$. Consequently
\[
 \rho_d(K)\le\lambda-d(q)<\rho_d(S),\qquad
 \rho_d(D-y+q)\le\rho_d(D)<\rho_d(S).
\]
If $i(D-y+q)\ge t_i$, then $D-y+q,K,S$ for $i,j,d$ witness $H$. Hence every such $i$-value is below $t_i$. Since $i(D)<t_i$, $\rho_j(D+q)<t_j$, and $q$ is cheapest for $d$ in $D+q$, no proper subset of $D+q$ is desired in the witness $H,K,D$. The append in Lemma~\ref{lem:threshold-max} therefore succeeds and yields an exit.
\end{proof}

\subsection{Counting the Updates of the High Agent}

Before the cut holds, an exchange that gives only a small increase must append a good or enter a pair state. After the cut holds, every change to $D$ preserves the cut. These two facts give different potentials for the two parts of the search.

\begin{lemma}[Persistence and running time]\label{lem:count-high}
Let $K$ bound the size of the threshold list, including the midpoints. The one-high search takes $O(mK+m^2)$ updates and $\widetilde{O}(mK+m^3)$ operations, apart from the cost of a terminal exit.
\end{lemma}
\begin{proof}
Test $\rho_d(G\setminus D)\le d(D)$ at the start of each update, even with several spares.

\emph{Before the cut holds.}
Use the lexicographic potential
\[
 \big(\operatorname{rank}_d(\lambda),\,|D|,\,\mathbf{1}\{\text{pair state}\}\big).
\]
In a pair state the search exits or gains a rank by~\eqref{eq:midpoint}. In a witness state part 2 of Lemma~\ref{lem:many} can append a good, gain a rank, or reduce to one spare, unless it exits. In Lemma~\ref{lem:threshold-cut} the only other possible change of $D$ without a rank gain is the swap $R=D-y+g$ when $i$ wants $R$. This enters a pair state. The temporary trials of that lemma, including the split of the discarded set $L$, count as one update. Thus between successive rank gains we have at most $m$ appends and one final transition to a pair.

\emph{After the cut holds.}
We skip the reduction to one spare and the competition for $g$. A low pair containing $D$ leaves $D$ as the favorite, since the other holding is a proper subset of $C$. The only remaining changes of $D$ are appends from Lemma~\ref{lem:threshold-improve} and swaps of a good in $D$ for a more valuable one in $C$. Indeed, the later calls to Lemma~\ref{lem:threshold-max} have one spare that is cheapest for $d$ in the enlargement. They cannot give $d$ a better proper subset.

An append removes a good from $C$, and a swap replaces one by a cheaper good. Neither can increase $\rho_d(C)$. Hence the cut persists. Each change strictly increases
\[
 \sum_{x\in D}\big|\{z\in M:d(z)\le d(x)\}\big|\le m^2 .
\]
Use the pair indicator as a tie breaker. These two potentials combine by putting the indicator of the cut first.

\emph{Implementing a stretch of appends.}
Scanning the goods on every append would lose a factor of $m$. We show how to process a whole stretch before the cut in $\widetilde{O}(m)$ operations. The final update of the stretch, which gains a rank, changes to a pair, reaches the cut or exits, may use explicit scans. The same applies to each update after the cut.

At the beginning of a stretch, store $D,C$ in separate balanced trees in each of the three orders of decreasing singleton value. Also keep the initial $W$ marked within $C$. Each node stores the cardinality, the four sums and the four minima of its subtree, with separate records for the marked and unmarked items. An append deletes an unmarked or marked item from $C$ and inserts it in $D$. Each change costs $O(\log(m+1))$. Prefix, suffix and interval queries in any one order have the same bound. We can include or exclude a constant number of exceptional goods by querying the intervening intervals separately.

For a disjunction of additive lower bounds on a set, find in each corresponding order a shortest prefix meeting that bound. The shortest successful prefix over all these orders is a minimum-cardinality winner. This follows since the first $k$ items maximize the row sum among sets of size $k$. To demand a proper subset we require this length to be less than the set size. We find the prefix by binary search using the stored sums. The cost is $O(\log^2(m+1))$ per query.

Every such search before the cut uses one of $D+g$ or $C-x$ for a good $x$, except in the terminal update of a stretch. In particular the choices of $R,F,Z$ are prefixes in one of the stored orders, up to a constant number of exceptions. A best deletion adds just one exception. Record each prefix by its last position in the fixed order on all goods. A new $W$ at unchanged rank is either unchanged or a set of this form, including a whole side $C-x$. When an append leaves $W$ unchanged the same description remains valid because the appended good was outside $W$. New descriptions start from $C$ itself, so the number of exceptions stays bounded. The initial marked set handles an arbitrary $W$ until the first replacement. Its complement in $C$, or the complement of a described prefix, yields a spare in logarithmic time.

These operations suffice since part 2 of Lemma~\ref{lem:many} tests only sums and deletion maxima. In Lemma~\ref{lem:threshold-max}, a failure of either numerical inequality in~\eqref{eq:thresh-D3} ends the stretch by a pair transition or an exit. No corrected test needs to be evaluated to select $R$. In the change of owner of $H$, comparison with $j(D)$ uses the full value. Consequently a nonterminal append needs only a bounded number of the stated queries. Rebuilding the trees at each new rank and allowing a scan per update after the cut gives the claimed bound.
\end{proof}

\subsection{High Participants}

A pair cannot omit a high agent. Indeed Lemma~\ref{lem:threshold-omitted} would make it the unique high agent and Lemma~\ref{lem:threshold-one} would exclude the pair. It remains to rule out one or two high participants.

\begin{proof}[Proof of Lemma~\ref{lem:threshold}]
Suppose a high $d$ on $D$ participates in a pair with $b$ on $B$. Write $a$ for the omitted agent, who is low.

First suppose $b$ is low. Giving $H$ to $a$ cannot form a witness by Lemma~\ref{lem:threshold-one}. Thus $a$ prefers one of $B,D$ to $H$. If $a$ prefers $D$ to $B$, assign $D$ to $a$ alongside $b$ on $B$, omitting a high agent. Otherwise $a,b$ are alternative owners of $B$ with $d$ on $D$. Lemma~\ref{lem:threshold-improve} now gives a witness forbidden by Lemma~\ref{lem:threshold-one}.

\paragraph{Two high participants.}
Suppose both $b$ and $d$ are high. For any pair $B,D$ held by $b,d$, the omitted agent $a$ strictly prefers $H$ to both holdings. Otherwise $a$ could take a favorite alongside the opposite owner and omit a high agent. In particular $H,B,D$ witness $S$.

In each row $i$, let $\theta_i$ be the first point of $\Gamma_i$ strictly above the current utility $u_i$. Call $K$ a winning set if $i(K)\ge\theta_i$ for some $i$. Every minimal winning set is accepted at all the current utilities. Otherwise $h_i(K)>u_i$ implies $\rho_i(K)\ge\theta_i$ and a deletion still wins.

Fix a spare $g$. Try adjoining $g$ to either holding. If the enlargement is accepted and another spare remains, continue with this new pair. If it is accepted and no spare remains, the following argument gives an exit. Say we enlarged $B$. Every deletion of $D$ is unblocked by the two-spare consequence applied before appending. Unless we have a certificate, a deletion $N$ of $B+g$ is blocked. Lemma~\ref{lem:threshold-references} applied to $H,N$ with $d$ on $D$ gives $h_b(N)>b(S)$. The references $N$ for $b$ and $H$ for $a$ are distinct and suffice, since $a$ accepts $N$ by the enlarged witness. 

If both appends fail, a proper subset of each enlargement wins. Choose a minimal one in each case. If an original owner wins inside its own enlargement, replace its holding. The owner crosses a grid point and at least one spare remains. A win by $a$ yields a pair omitting a high agent, since $a$ is low and $a(H)>a(S)$. Thus $d$ alone wins inside $B+g$ and $b$ alone wins inside $D+g$.

If $b(D)>b(B)$, give $D$ to $b$ and the winning subset of $B+g$ to $d$. Both improve, $d$ crosses a grid point and a spare remains. The new owner of $D$ accepts the winning set by minimality, and $d$ accepts its former holding. Interchange $b,d$ in the opposite case. We may therefore assume $b(B)\ge b(D)$ and $d(D)\ge d(B)$. The winners must contain $g$. Write $B=FL$ and $D=AT$, with $F+g$ won by $d$ and $A+g$ by $b$. Both $L,T$ are nonempty.

Since $b(A+g)\ge\theta_b>b(F+g)$, we have $b(A)>b(F)$. Thus $b(B)\ge b(D)$ implies $b(L)>b(T)$. Similarly $d(T)>d(L)$. If $a(L)\le a(T)$, give $AL$ to $b$ and $F+g$ to $d$. Agent $b$ strictly improves and $d$ crosses a grid point. Moreover $d(AL)<d(D)$, $a(AL)\le a(D)<a(H)$ and all agents accept $F+g$ at the old utilities. A spare remains in $T$. If $a(T)<a(L)$, interchange the roles.

Each update increases lexicographically the total number of grid points weakly below the utilities of $b,d$ and the number of goods in their holdings. There are therefore $O(mK)$ updates. A transition to a pair omitting a high agent ends this loop by Lemma~\ref{lem:threshold-omitted}, since here two agents are high. For the operation bound, first try appends that pass the mean tests and have no blocked deletion. Maintaining totals, sizes and the least chooser value makes each such step take $\widetilde{O}(1)$ time. The comparison of $a$ with the enlarged holding uses its full value. An accepted enlargement with a blocked deletion and a further spare gives an exit by the two-spare consequence, using the deleted good and the further spare. Thus every remaining pass either ends the search or gains a rank. It costs $\widetilde{O}(m)$ apart from a terminal construction.

In either search we perform the explicit tests before constructing a terminal exit. A balancing or budget cut in the reference arguments is needed only on an exit. A balancing costs $\widetilde{O}(m^2)$, a budget cut $\widetilde{O}(mK)$, and shortening $J$ in~\eqref{eq:thresh-E2} costs $O(m^2)$. Displacement uses $O(m)$ steps, each taking one scan. These costs are incurred a bounded number of times on the terminal branch. The two-high loop cannot enter a one-high loop, since the latter requires both other rows to be low. This proves the bound $\widetilde{O}(mK+m^3)$ and Lemma~\ref{lem:threshold}.
\end{proof}

\section{Allocating Spares}\label{sec:partial}

Fix $S$ and a witness for $S$. We first show that an unallocated good can be assigned unless two agents want to use it in different exchanges. In the latter case, we replace one use of the spare by a good from the envied bundle. The deletion mean bounds the loss from this replacement. A discrete potential also controls exchanges in which some of the goods return to the pool.

We work with positive generic values. If a proper subset of a current holding is blocked, return this witness to Algorithm~\ref{alg:four-agents}, which invokes part 1 of Lemma~\ref{lem:repair}. Thus $h_i(X_j)=D_i(X_j)$ on the current holdings. We test proposed replacements under $h$. A call to the comparison in part 2 of Lemma~\ref{lem:repair} first checks the three numerical inequalities. Only a failed comparison requires running the repair procedure.

\subsection{Two Partitions}

We will sometimes keep the bundle of one agent fixed and divide a pool between the other two. Each may have its own partition certifying that both sides are valuable. The first agent places an upper bound on the cost of every side.

\begin{lemma}[Two partitions]\label{lem:partitions}
Let $b,t$ be two additive agents with positive utility targets. Each has a
bipartition of the same pool with both parts meeting its target. Suppose a
nonnegative additive cost $c$ is at most $p$ on all four parts. Then the
agents can take disjoint subsets of cost at most $p$ each, meet their
targets, and be mutually EFX. Such sets can be found in $O(m)$ operations given the item values.
\end{lemma}

\begin{proof}
Scale the targets to one. If both agents value both parts of one partition
at least one, give them distinct favorites if possible. Otherwise trim
the common favorite to a minimal subset worth at least the other part to
some agent. Give it to that agent and the other part to the second agent.
Minimality ensures EFX.

Otherwise write the partitions as $X,Y$ for $b$ and $P,Q$ for $t$, with
$t(Y)<1$ and $b(Q)<1$. Suppose no solution exists. Then
\begin{align*}
 A\subseteq X,\ t(A)\ge1 &\implies \rho_b(A)>b(Y),\\
 A\subseteq P,\ b(A)\ge1 &\implies \rho_t(A)>t(Q).
\end{align*}
Indeed, a failure of the first implication permits giving $A$ to $t$ and
$Y$ to $b$. The other case is symmetric.

Put $I=X\cap P$, $J=X\setminus P$, and $K=P\setminus X$. Comparing $Y$
and $Q$ gives $b(K)>b(J)$ and $t(J)>t(K)$. Choose $I_0\subseteq I$
minimal with $t(I_0J)\ge1$ or $b(I_0K)\ge1$. Such a set exists since
$t(X)>1$. Both inequalities hold, since the two implications above and
the comparisons of $J,K$ give each from the other.

Choose $J_0\subseteq J$ minimal with $t(I_0J_0)\ge1$. Some deletion leaves
$b$-value above $b(Y)$. It cannot remove $y\in I_0$, since then
$b((I_0-y)K)>b((I_0-y)J_0)>b(Y)$ violates minimality of $I_0$.
Thus there is $J_1\subseteq J_0$ with $b(I_0J_1)>b(Y)$ and $t(I_0J_1)<1$.
Symmetrically there is $K_1\subseteq K$ with $t(I_0K_1)>t(Q)$ and
$b(I_0K_1)<1$. Hence $b(J_1)>b(K_1)$ and $t(K_1)>t(J_1)$.

If $c(K_1)\le c(J_1)$, give $I_0J_1$ to $b$ and $(Q\setminus J_1)K_1$
to $t$. The latter improves on $Q$ for $t$, costs no more, and is worth
less than one to $b$. Both agents are envy-free. Otherwise give
$(Y\setminus K_1)J_1$ to $b$ and $I_0K_1$ to $t$ by symmetry.
Each minimal set can be obtained in a single pass by testing deletions while maintaining totals. A failed implication above gives the desired assignment directly.
\end{proof}

\subsection{What Counts as Progress?}

Count, in each row, the thresholds weakly below the utility of the owner. We call this count the \emph{rank} of the utility. Our updates preserve all three utilities as lower bounds. For \Cref{prop:partial}, a complete witness suffices at termination. In the application to \Cref{cor:three-completion}, the last step must also preserve all three utility lower bounds. In this case $h_i=D_i$ for all three agents, so we never use the separate terminal construction in the proof of \Cref{lem:partial-mean}.

If a holding is empty, give its owner a spare singleton. Otherwise normalize each current utility to one and use the same normalization for its thresholds. Write $f_i=1+a_i$ for the next threshold in row $i$. Call a set \emph{strong} for $i$ if its value is at least $f_i$. We use
\begin{equation}\label{eq:partial-strong}
 h_i(B)>1\quad\Longrightarrow\quad \rho_i(B)\ge f_i .
\end{equation}
Thus $i$ accepts every set of value below $f_i$, and every set whose one-good deletions have values below $f_i$. A spare singleton of value above one is strong, so the corresponding agent can take it in place of its holding. Hence assume no such singleton exists.
Call $i\to j$ a \emph{strong edge} if $X_j$ is strong for $i$. For fixed $S$ we measure progress by the lexicographic potential
\[
 \left(\sum_i \operatorname{rank}_i(i(X_i)),\quad
       \text{number of strong edges},\quad \sum_i |X_i|\right).
\]
Appending a good increases this potential. Indeed, if no rank changes, the cutoffs in the original units remain fixed, so no strong edge disappears. Likewise, a permutation of the holdings that preserves all ranks preserves the number of strong edges. This count depends only on the multiset of bundles and the cutoffs, since an owner never finds its own holding strong.

A \emph{trial} consists of three disjoint bundles outside $S$ that give each owner at least one and give some owner a strong bundle. All three comparisons against $S$ persist. We check the remaining comparisons and make the update if they hold. Below, when a trial forces an objection, we have verified all comparisons except those specified. This convention describes a sequence of tests at the current witness.

\subsection{Reducing to One Envy Edge}

Draw an edge $i\to j$ if $i(X_j)>1$. Rotate bundles on any directed cycle. This preserves all comparisons and strictly improves the participating agents. Stop on a rank increase. Otherwise at most five rotations are possible, since the three holdings have only six permutations and no permutation can recur. Renormalize after each rotation. A \emph{source} has no incoming edge.

\begin{lemma}\label{lem:partial-edge}
After a bounded number of trials and rotations, either we make progress or there is one spare $g$ and one edge $e\to t$. Write $b$ for the third agent. We can write the holdings of $e,b,t$ as $E=UL$, $N=VH$, and $T$, respectively, with $U,L,V,H$ nonempty. Put
\[
 K_0=U+g,\qquad F=V+g .
\]
Only $b$ finds $K_0$ strong, and only $t$ finds $F$ strong. Every agent accepts both sets. Moreover $e(K_0)<1$ and $b(F)<1$.
\end{lemma}

\begin{proof}
Choose two arbitrary spares if possible, and otherwise the unique spare. Try adding each chosen spare to each source. On success restart. Otherwise, fix a chosen spare $g$. For each source $i$, some proper subset of $X_i+g$ is strong for some agent by~\eqref{eq:partial-strong}. Find a minimal such subset $K_i$. It contains $g$ since $i$ is a source. Write $K_i=U_i+g$ and $X_i=U_iL_i$. Both pieces are nonempty, and all agents accept $K_i$ by minimality.

No agent reachable from $i$, including $i$, can find $K_i$ strong. Otherwise shift holdings along a path from $i$ to that agent, giving the last agent $K_i$. This is a successful trial. Hence the acyclic graph has at least two sources.

Suppose two sources $i,j$ find each other's sets strong. Then
\[
 i(L_j)\le i(g)-a_i<i(L_i)
\]
since $i(X_j)\le1$, $i(K_j)\ge f_i$ and $i(K_i)<f_i$. The reverse holds for $j$. Label them so the third agent values $L_i$ at most $L_j$. Give $U_jL_i$ to $i$ and $K_i$ to $j$. The first bundle improves $i$ and costs at most $X_j$ to the other agents. The second is strong for $j$. This also rules out two edges, since both would end at the third agent and force this mutual demand.

Suppose there are no edges. The strong demands must form a three-cycle. Index modulo three so that $K_{i+1}$ is strong for $i$. Then
\[
 i(L_{i+1})\le i(g)-a_i<i(L_i).
\]
Giving $C_i=U_{i+1}L_i$ to each $i$ strictly improves all three. Each $i$ values $C_{i+1}$ below one since $i(K_{i+2})<f_i$. If at most one $i$ finds $C_{i-1}$ strong, replace that $C_{i-1}$ by $K_i$ (choose any $i$ if none). All agents accept and agent $i-1$ gains a rank.

Otherwise label two consecutive failures $0,1$. For each such $i$,
\[
 i(L_{i-1})\ge i(L_i)+a_i>i(g).
\]
Give $U_2L_0$ to agent 1. This improves on $K_2$ for agent 1. Agents 0 and 2 each prefer $L_2$ to $L_0$, so both value this bundle at most one. Put $P=U_1$, $Q=U_0$, $J=L_2$. Agent 0 finds $P+g$ and $QJ$ strong, hence also $PJ$ since this agent prefers $P$ to $Q$. Agent 2 finds $Q+g$ strong. If agent 2 does not find $PJ$ strong, give $PJ$ to 0 and $Q+g$ to 2. Otherwise apply Lemma~\ref{lem:partitions} to $(P+g,QJ)$ and $(Q+g,PJ)$ with targets $f_0,f_2$. All four parts cost less than $f_1$ to agent 1, since it values $J$ below $g$ and finds neither $K_1$ nor $K_0$ strong. Take the largest of the four costs as the budget. Either assignment succeeds.

Thus the only edge is $e\to t$. Only $b$ can find the set from $e$ strong, and only $t$ can then find the set from $b$ strong. With two chosen spares repeat the argument for the second spare. Use the first spare for the set from $e$ and the second spare for the set from $b$. Give $T$ and the two sets to $e,b,t$ in that order. This successful trial leaves only the case of a single spare. Use $K_0,F$ as in the statement from now on.

If $b(F)>1$, replace $N$ by $F$. If $e(K_0)>1$, we can instead replace $E$ by $K_0$. Either replacement preserves all utility floors and comparisons. It removes a source holding, which has no incoming strong edge, and introduces a holding with an incoming strong edge. Thus even when the replacement discards goods and changes no rank, it increases the potential. We restart in either case.
\end{proof}

\subsection{The Critical Subset of the Envied Bundle}

Write triples in the order $e,b,t$. Put $\alpha=e(g)$, $\beta=b(g)$, $\gamma=t(g)$ and $d=e(T)-1>0$. Lemma~\ref{lem:partial-edge} gives
\begin{equation}\label{eq:partial-values}
 b(L)<\beta<b(H),\qquad t(H)<\gamma-a_t,\qquad e(L)>\alpha .
\end{equation}
In particular $b(UH)>1$ and $t(UH)<1$, since $t(K_0)<1+a_t$. For any $B\subseteq UH$ with $b(B)>1$, the trial $(T,B,F)$ has a strong winner $t$. As $b(T),b(F),t(B)<1$ and $e$ accepts $F$, it forces
\begin{equation}\label{eq:partial-force}
 h_e(B)>1+d .
\end{equation}
We use this test only on explicitly specified sets. Taking $B=UH$ gives $e(H)>d+e(L)$. Hence $e(VL)<e(VH)<1$. Also $t(VL)<1$, or $(T,K_0,VL)$ succeeds since $b(VL)<1$. Fix a minimal $P\subseteq UH$ with $b(P)>1$. By~\eqref{eq:partial-force} and~\eqref{eq:partial-strong},
\begin{equation}\label{eq:partial-P}
 e(P)>1+d,\quad e(P)\ge f_e,\quad t(P)<1,\quad \rho_b(P)\le1.
\end{equation}

The strong threshold on $t$ allows us to certify progress. The original thresholds on $e,b$ give strict upper bounds on their values after a deletion.
Choose $W_0\subseteq T$ minimal for the disjunction
\begin{equation}\label{eq:partial-choice}
 e(W_0+g)>1,\qquad b(W_0+g)>1,\qquad t(W_0+g)\ge f_t .
\end{equation}
Such a set exists since $e(T)>1$. It is nonempty since no spare singleton improves an agent.

\begin{lemma}\label{lem:partial-W}
Unless we make progress, $h_e(W_0+g)>1$ and $e(W_0)\ge f_e$. For any $x\in T$ with $e(T-x)<1$, we can also assume
\begin{equation}\label{eq:partial-delete}
 e(T-x+g)<1,\qquad b(T-x+g)<1,\qquad t(T-x+g)<f_t .
\end{equation}
\end{lemma}
\begin{proof}
Agent $b$ accepts $W_0+g$ by minimality and $b(T)<1$. If the third condition of~\eqref{eq:partial-choice} holds, $(E,N,W_0+g)$ forces the claimed objection. Otherwise put $W=W_0$ and $Y=T\setminus W$. Since $t(W+g)<f_t$, we have
\[
 t(Y)>\gamma-a_t>t(H),\qquad t(VY)>1,\qquad
 t(WH)<1,\qquad t(W)<t(V).
\]

If $b(W+g)>1$, then $b(W)>b(V)$ and $b(VY)<1$. The trial $(E,WH,F)$ forces $h_e(WH)>1$ since $b(WH)>1$. Hence $e(VY)=e(N)+e(T)-e(WH)<e(T)$. In $(P,W+g,VY)$, agent $e$ receives a strong set by~\eqref{eq:partial-P}. The only possible objection is by $e$ to $W+g$, which proves the claim in this case.

Otherwise $e(W+g)>1$ and $b(W+g)<1$. Thus $e(Y)<d+\alpha<e(H)$ and $e(VY)<1$. Try $(LW,K_0,VY)$. The first bundle improves $e$ and costs below one to $b$ since $b(L)<\beta$. It costs below one to $t$ since $t(W)<t(V)$ and $t(LV)<1$. Only $b$ can object, to $VY$. Thus $b(VY)>b(K_0)\ge f_b$, $b(Y)>b(H)$ and $b(W)<b(V)$. Reserve $WH$ for $e$. It exceeds $1+d$ for $e$ and costs below one to both others. We have $b(UY)>1$ and $e(UY)<1+d$. If $t(UY)<1$, use $(WH,UY,F)$. Otherwise apply Lemma~\ref{lem:partitions} to $(K_0,VY)$ and $(UY,F)$ for $b,t$, with targets $f_b,1$ and cost bound $1+d$ for $e$. Both constructions give progress.

The objection $h_e(W_0+g)>1$ forces a strong deletion for $e$. By minimality only deleting $g$ is possible. If~\eqref{eq:partial-delete} fails, repeat this argument on a minimal choice inside $T-x$. Its $e$-value cannot reach $f_e$, so the repetition gives progress.
\end{proof}

\subsection{When the Correction Is Active}

To use the cheapest good in $W_0$ we need rejection under the deletion mean itself. A correction in $h_e$ could make the test larger. The following argument either removes this possibility or finishes the construction.

\begin{lemma}\label{lem:partial-mean}
Write $\ell=|W_0|$ and $e(W_0)=1+d_0$. Unless we make progress or return one of the outcomes in Proposition~\ref{prop:partial}, we have
\begin{equation}\label{eq:partial-mean}
 D_e(W_0+g)>1,\qquad\text{equivalently}\qquad
 \xi:=d_0+\alpha>1/\ell.
\end{equation}
\end{lemma}

\begin{proof}
Suppose that $\xi\le1/\ell$. By Lemma~\ref{lem:partial-W}, some correction term exceeds one. Thus for a good $x\in W_0+g$ and the blocked set $J=(W_0+g)-x$,
\[
 1<D_e(S+x)\le e(S)+e(x)<D_e(J)+e(x).
\]
Here $\ell=|J|\ge2$. If $x=g$, then $J=W_0=T$ since $T$ has no blocked proper subset. If $x\ne g$, minimality gives $e(J),b(J)<1$ and $t(J)<f_t$. In either case the original owners on $E,N$ accept a minimal blocked $J_0\subseteq J$. By Lemma~\ref{lem:repair}, either the phase ends or
\begin{equation}\label{eq:partial-reserve}
 i(S)<D_i(J_0)\le D_i(J)\qquad (i=e,b,t).
\end{equation}

We show that $t$ can take $N$ while accepting $J_0$. The difficulty is that $t$ can gain a small amount without crossing its next threshold. Put $Y=T\setminus W_0$, $y=t(Y)$ and $a=a_t$. Minimality gives $t(z)+y>\gamma-a$ for each $z\in W_0$. In fact at least one such $z$ satisfies $t(z)>\gamma-a$. This is immediate if $y=0$. Otherwise $x\ne g$, and $D_e(T)\le1$ gives $d\le1/(|T|-1)\le1/\ell$. Expanding $D_e(J)+e(x)>1$ gives
\[
 e(x)>1-(\ell-1)\xi\ge1/\ell\ge d .
\]
Hence $t(x)>\gamma-a$ by~\eqref{eq:partial-delete}. If $x\ne g$, then $t(J)=1-y+\gamma-t(x)<1-y+a$. If $x=g$, the same strict bound holds since $J=T$ and $y=0$. Summing over $W_0$ gives $\ell\gamma<1+\ell a+(\ell-2)y$.

We need the slightly stronger bound
\begin{equation}\label{eq:partial-anchor}
 \ell\gamma\le1+a+(\ell-1)y .
\end{equation}
It follows already when $y\ge(\ell-1)a$. Otherwise, suppose the bound fails and let $r=\min_{z\in W_0}t(z)$. We have $\ell r\le1<\ell\gamma$, $\gamma-r<a+y<\ell a$, and
\[
 1-\ell r<\ell(a+y)-a-(\ell-1)y=(\ell-1)a+y<2\ell a.
\]
Set $d_*=\gamma-r$ and $e_*=\max\{d_*/\ell,(1-\ell r)/\ell\}$. Then $d_*/m\le e_*\le d_*$ and $e_*<2a$. By \Cref{clm:scales}, there exists a scale $\Delta$ satisfying $\Delta\leq e_*<4\Delta$, where we express the scales in the normalized units of $t$. Since
\[
 \sum_{z\in W_0}(t(z)-r)\le1-\ell r<4\ell\Delta,
\]
more than half the $\ell$ goods lie in $[r,r+8\Delta]$. By \Cref{clm:sampled-values}, this interval
contains a sampled value $w\in W_\ell$. Consequently $|\ell w-1|\le 12\ell\Delta$, so the first mesh point of~\eqref{eq:mesh} strictly above one is at most $1+\Delta/16<1+a$.
This contradicts the definition of the next threshold. By~\eqref{eq:partial-anchor},
\[
 t(N)>t(V)\ge1+a-\gamma\ge(1-1/\ell)(1-y+a)>D_t(J).
\]

\emph{Case 1. $W_0\subsetneq T$.}
Agent $t$ can take its favorite of $E,N$ while accepting the other and $J_0$. The original owner is another candidate for this favorite. The owner of the other holding prefers it to $S$ by~\eqref{eq:partial-reserve} and $e(J),b(J)<1$. We have the alternative owners of Lemma~\ref{lem:threshold-alternatives} with two spares outside $SJ_0EN$, namely $x$ and any good of $Y$. The construction in that lemma yields a witness for a blocked set.

\emph{Case 2. $W_0=T$.}
Here $y=0$. Minimality gives $\rho_t(T)<1+a-\gamma\le t(V)<t(N)$, and~\eqref{eq:partial-reserve} gives $t(S)<t(N)$.
We complete the witness by cutting the pool $EN+g$ for $b$, with strict budgets $f_e,f_t$. Call a set \emph{small} if its full values in these rows are below the respective budgets.

We will use the following exit throughout the cut. Suppose $A,C$ are disjoint sets in the pool, $A$ is minimal non-small,
\[
 b(C)\ge\max\{1,h_b(A)\},\qquad
 \rho_e(C)<f_e,\quad \rho_t(C)<f_t .
\]
Give $A$ to an endpoint in $\{e,t\}$ for which it is strong, $T$ to the other endpoint and $C$ to $b$. This is a successful trial by minimality,~\eqref{eq:partial-strong}, the old comparisons with $T$, and $b(T)<1$.

We first find a small $Z$ with complement $Y$ in the pool such that
\begin{equation}\label{eq:partial-cut}
 t(Z)>t(Y),\quad t(Z)\ge t(N),\quad b(Z)\ge1,\quad
 b(Y)\ge\max\{1,h_b(Z)\}.
\end{equation}
If $t(N)>t(E+g)$ use $Z=N$. Indeed $E+g$ contains $K_0$, and $b(N)=1$. Otherwise apply Lemma~\ref{lem:budgets} to $(N,E+g)$ with floor one for $b$. The exit above handles the exceptional pair. In the other outcome take as $Z$ the side preferred by $t$. Its value to $t$ is at least half the pool, hence at least $t(N)$.

If some two deletions from $Y$ leave $b$-value above $b(Z)$, choose a cheapest $z\in Y$ for $b$. Then
\[
 b(Y)-2b(z)>b(Z),\qquad b(Y-z)>b(Z+z).
\]
If $Z+z$ is small, move $z$ to $Z$ and repeat. The conditions in~\eqref{eq:partial-cut} persist because $b(Y-z)>b(Z+z)$ and $t$ prefers the enlarged side. Otherwise find a minimal non-small $A\subseteq Z+z$. The exit with $A,Y-z$ applies unless some proper subset of $Y-z$ is non-small. In the latter case find a minimal non-small $B$ in that subset. The exit with $B,Z$ applies unless $h_b(B)>b(Z)\ge1$. Now the more valuable of $A,B$ to $b$ reaches one, covers the test on the other and has only small deletions. This gives the exit with these two sets.

At termination all proper subsets of $Y$ are small unless we can exit. Otherwise a minimal non-small $A\subseteq Y-z$ for some $z$ satisfies $h_b(A)\le\rho_b(Y-z)\le b(Z)$, so the exit applies to $A,Z$. Return $(T,Y,Z)$. Agent $e$ accepts by smallness of $Z$ and the deletions of $Y$. Agent $b$ accepts by~\eqref{eq:partial-cut} and $b(T)<1$. Agent $t$ prefers $Z$ to $Y$ and attains at least $t(N)$, which exceeds $\rho_t(T)$ and $t(S)$. This is a complete witness.
\end{proof}

\subsection{The Last Exchange}

We can now replace one use of the spare $g$ by a cheap good of $W_0$. The deletion mean bounds how much agent $e$ can lose in this replacement. The remaining issue is to meet the comparisons of agent $b$.

\begin{proof}[Proof of Proposition~\ref{prop:partial}]
Consider the remaining case. We have $d\ge d_0\ge a_e$ by Lemma~\ref{lem:partial-W}. Since
\[
 1>e(H)>d+\alpha\ge d_0+\alpha>1/\ell ,
\]
we have $\ell\ge2$. Every $z\in W_0$ satisfies $e(z)>d_0+\alpha$ by minimality. When $W_0\subsetneq T$, this exceeds $1/\ell\ge d$ by $D_e(T)\le1$, so~\eqref{eq:partial-delete} applies. When $W_0=T$ the same three conclusions follow from minimality.

Let $x$ be a cheapest good of $W_0$ to $e$, put $W=T-x$, and let $\varepsilon=e(x)-d-\alpha$. By~\eqref{eq:partial-delete}, $e(x)\le(1+d_0)/\ell$ and~\eqref{eq:partial-mean},
\begin{align}
 0<\varepsilon&<d_0/\ell\le d/2,\nonumber\\
 u:=e(WH)&=1-\varepsilon-\alpha+e(H)>1+d-\varepsilon,\nonumber\\
 e(V+x)&<1-e(H)+e(x)<1+d_0/\ell<u .\label{eq:partial-swap}
\end{align}
In $(WH,K_0,V+x)$, agent $b$ has a strong set. Agent $t$ improves since $t(x)>\gamma-a_t$ and $t(F)\ge1+a_t$, and $t(WH)<1$ by~\eqref{eq:partial-values}. Both $e,t$ accept $K_0$, and $e$ accepts $V+x$. Thus $b$ rejects $WH$ or $V+x$. Their total $b$-value is $b(T)+b(N)<2$, so the other costs below one.

\emph{Case 1. Agent $b$ rejects $WH$.}
Choose $P'\subseteq WH$ minimal with $b(P')>1$. Since $t(P')<1$, the trial $(E,P',F)$ forces $h_e(P')>1$. Try $(P',K_0,V+x)$. Agent $b$ accepts $P'$ by minimality and $V+x$ by the total bound. The only possible objection is by $e$ to $V+x$.

Suppose $e(V+x)>1$. Then $e(x)>e(H)$ since $e(N)<1$, so $e(WH)<1+d$. Hence $P'$ contains all of $W_0-x$, as each such good is worth more than $d$ to $e$. Also $b(P'\cap H)>1-b(W)>\beta$ by~\eqref{eq:partial-delete}. Thus $b(U(P'\cap H))>b(K_0)>1$. By~\eqref{eq:partial-force}, $e(P'\cap H)>d+e(L)>1/\ell$. It follows that
\[
 e(P')>1+d_0-e(x)+1/\ell
 \ge1+d_0-d_0/\ell\ge1+d_0/\ell>e(V+x).
\]
This rules out the objection.

\emph{Case 2. Agent $b$ rejects $V+x$.}
Now $b(WH)<1$. Take $J\subseteq V$ minimal with $t(J+x)>1$. The trial $(WH,K_0,J+x)$ forces $h_b(J+x)>b(K_0)$. Some deletion leaves $b$-value above $b(K_0)$. It cannot remove $x$ since $b(J)<1$. Minimality gives $G\subseteq V$ with
\[
 b(G+x)>b(K_0),\qquad t(G+x)<1.
\]
Put $A=V\setminus G$ and $B=HA$. Then $b(B)<b(x)$ since $b(GB)=1$, and $t(A)>t(x)-\gamma$ since $t(F)>1$.

Try $(P,G+x,WA+g)$. Agent $b$ accepts $P$ by~\eqref{eq:partial-P} and $WA+g$ since $b(W)<1-b(x)$ and $b(A)+\beta<b(B)<b(x)$. Agent $t$ improves and accepts both rivals. By~\eqref{eq:partial-swap}, $e(G+x)<e(P)$, so $e$ objects to $WA+g$. Thus $e(WA+g)>1+d$, giving $e(A)>e(x)-\alpha=d+\varepsilon$. Since $e(N)<1$ and $e(UH)>1+d$,
\begin{equation}\label{eq:partial-GA}
 e(G+x)<1-e(H)+\alpha<1,\qquad e(UB)>1+2d+\varepsilon.
\end{equation}

We next find a small part of $U$ that can accompany $G$. Choose $Z\subseteq U$ minimal with $b(Z+x)>1$. This is possible since $b(x)>b(H)>\beta$. We claim $h_e(Z+x)>u$. Otherwise $(WH,Z+x,F)$ forces $t$ to reject $Z+x$. A deletion, necessarily from $Z$ since $t(U)<1$, gives $K'+x$ with $t(K'+x)>t(F)$ and $b(K'+x)<1$ by minimality. Hence $b(G)>b(K')$ and $t(K')>t(G)$.

If $e(K')\le e(G)$, use $(WH,G+x,AK'+g)$. The last bundle improves on $F$ for $t$, costs less to $b$ and costs no more to $e$. The other comparisons follow from $b(WH),t(WH),t(G+x)<1$ and~\eqref{eq:partial-GA}. If $e(K')>e(G)$, use $(WH,(U\setminus K')G+g,K'+x)$. The middle bundle improves on $K_0$ for $b$ and costs less to $e,t$. Agent $e$ accepts $K'+x$ by inclusion in $Z+x$. Both trials succeed, proving the claim.

Since $h_e(Z+x)>u$ and $e(Z)<1$, deleting some $z\in Z$ leaves $e(Z-z+x)>u$. Put $I=(U\setminus Z)+z$. Then
\begin{align*}
 e(I)&<e(U)+e(x)-u<2\varepsilon<d+\varepsilon,\\
 b(U\setminus I)&<1-b(x)<b(G).
\end{align*}
The first line uses $e(H)>d+e(L)$ and $e(L)>\alpha$. The second uses minimality of $Z$. Put $A'=(U\setminus I)B$. These bounds, $b(GB)=1$ and~\eqref{eq:partial-GA} imply
\[
 e(A')>1+d,\quad b(A')<1,\quad
 b(GI+g)>b(K_0),\quad e(GI+g)<e(G+x)<1 .
\]

We must have $h_t(GI+g)>1$. Otherwise reserve $GI+g$ for $b$ since both $e$ and $t$ accept it at utility one. If $t(A')<1$, use $(A',GI+g,T)$. If $t(A')>1$, both $e,t$ reach one on each side of $(A',T)$. Apply Lemma~\ref{lem:partitions} with this same partition for both and cost bound one for $b$. Agent $b$ gains a rank in either assignment.

By~\eqref{eq:partial-strong}, $t(GI+g)\ge f_t$. Hence $t(I+g)>t(x)$ since $t(G+x)<1$. Moreover $t(A')<1$ because
\[
 t(A')+t(GI+g)=t(K_0)+t(N)<f_t+1 .
\]

Try $(A',G+x,WI+g)$. The last bundle improves $t$ and costs $1-\varepsilon+e(I)<1+d$ to $e$. Only $b$ can object, to $WI+g$. This gives two partitions of the same pool $TGI+g$,
\[
 \underbrace{(G+x,\ WI+g)}_{\text{both reach one for }b}
 \qquad\text{and}\qquad
 \underbrace{(T,\ GI+g)}_{\text{both reach one for }t}.
\]
All four parts cost at most $1+d$ to $e$. Apply Lemma~\ref{lem:partitions} with $A'$ reserved for $e$. Both other agents accept $A'$ and $e(A')>1+d\ge f_e$. This gives the last required rank increase.

\emph{Running time.}
Each rank is nondecreasing. There are $O(K)$ changes to the first two coordinates of the potential, since there are only six possible strong edges. A bundle permutation with no rank gain preserves those two coordinates. Between their changes, at most $m$ appends occur, with at most five rotations before each pass.

We implement these appends without rescanning a bundle. Store its cardinality, its four totals, and its least chooser value. For $B$ outside $S$, a blocked deletion exists exactly when $\rho_c(B)\ge p$, where $p$ is the fixed chooser threshold. For the at most two chosen spares and three sources, first try all appends that pass the mean tests and have no blocked deletion. These need only the stored data. Use pointers for rotations, a list for spares, and binary search for threshold queries. Each pass ending in such an append takes $\widetilde{O}(1)$ operations.

Only after these tests fail do we scan for an improving spare singleton and check the remaining appends under $h$. Any successful remaining append has a blocked deletion, so we return to Algorithm~\ref{alg:four-agents} for the final call to \textsc{Improve}. Otherwise the trials above increase a rank or the number of strong edges, or end the phase. Each pass of this kind, excluding the budget cut, takes $\widetilde{O}(m)$ operations, including rebuilding all stored data. Only a bounded number of sets is tested. In particular~\eqref{eq:partial-delete} need only be checked for the good in a correction and the cheapest good used in the last exchange. For the other goods of $W_0$ in Case 1 we use only $e(z)>d$, already proved by minimality.

The budget cut in Lemma~\ref{lem:partial-mean} costs $\widetilde{O}(m(1+k))$ operations by Lemma~\ref{lem:budgets}, where $k$ is the increase of the smaller $b$-rank during the cut. The initial minimum $b$-value is one. Subsequent transfers from $Y$ to $Z$ cannot reduce the minimum, since $b(Y-z)>b(Z+z)$. They take $O(m)$ operations in total after sorting $Y$ by $b$-value. We maintain totals and read the two cheapest remaining goods to test whether to continue. In each exit the value assigned to $b$ reaches the final minimum. In particular, in the exit with two non-small sets the more valuable one exceeds $b(Z)$. Thus every nonterminal $k$ is charged to an actual increase in $b$'s rank, and a terminal call has $k\le K$. Summing gives $\widetilde{O}(mK)$ operations.
\end{proof}

\subsection{Proof of
\Cref{cor:three-completion}}
\label{app:three-completion}

\begin{proof}
First assume that the valuations are
positive and non-degenerate.

\paragraph{Modifications to the algorithm.}
We start from the given partial allocation
and use the loop of \Cref{alg:allocate}
with the following modifications.
We omit the chooser, skip trimming, and
continue while a good remains unallocated.
We omit all comparisons involving the
chooser, including the test against $p$
for appending a good. No set is blocked.
Thus, in the notation of \Cref{sec:transfers},
we have $h_i=D_i$ and $\Gamma_i=\Theta_i$
for every $i\in[3]$.

\paragraph{Correctness.}
The procedure can terminate only when all
goods have been assigned. Moreover, since
no set is blocked, we never need
\Cref{lem:repair}.

We show that no update decreases the
utility of any agent. Appending a good,
eliminating an envy cycle, and replacing
a bundle by a preferred one all preserve
the current utility lower bounds, as does
every successful trial.

The only construction that may violate
these bounds occurs in the proof of
\Cref{lem:partial-mean}, when
\[
    D_e(W_0+g)\leq 1<h_e(W_0+g).
\]
However, since $h_e=D_e$,
\Cref{lem:partial-W} already gives
\[
    D_e(W_0+g)=h_e(W_0+g)>1
\]
whenever the last exchange is needed.
Thus, this case never arises.

\paragraph{Running time.}
Since there is no chooser, a single phase
suffices. By the running-time analysis in
\Cref{sec:correctness-runtime}, the total
number of operations is
$\widetilde{O}(mK)=\widetilde{O}(m^4)$,
where $K=\widetilde{O}(m^3)$.

\paragraph{Handling ties.}
It remains to handle ties while preserving
the initial utility guarantees. We first
assign unallocated singletons to agents
with empty bundles until either the
allocation is complete or all agents have
nonempty bundles. This preserves \EFR{}
and does not decrease any agent's utility.

In the latter case, scale the singleton
values of each agent to integers. For each
agent $i$, increase her value for every
good in her own current bundle by
\[
    \eta=\frac{1}{8(m+1)^2}.
\]
Her utility increases by at least $\eta$,
while her evaluations of the other agents'
bundles remain unchanged. Thus, every
\EFR{} comparison with another agent's
bundle becomes strict.

Under the scaled valuations, every strict
violation of \EFR{} has a gap of at least
$1/m$. Since $m\eta<1/m$, every such
violation persists after the perturbation.
Similarly, every strict utility loss
relative to the initial allocation persists,
since distinct integer bundle values
differ by at least one.

We now clear denominators again and apply
the tie-breaking procedure in
\Cref{sec:correctness-runtime}. This preserves
the strict \EFR{} comparisons of the
initial allocation, as well as every strict
\EFR{} violation and every strict utility
loss under the original valuations.

Applying the algorithm to the perturbed
instance therefore yields a complete \EFR{}
allocation in which no agent receives less
utility than in the initial allocation,
under the original valuations.
\end{proof}


\section{Proof of \Cref{prop:four-agents-stronger}}
\label{app:stronger-existence}

We establish \Cref{prop:four-agents-stronger} by
modifying the construction in
\Cref{sec:four-agents-computation}. Throughout this
section, we use the notation introduced in
\Cref{sec:tools}.

\begin{proof}[Proof of \Cref{prop:four-agents-stronger}]
Since our goal is to establish existence, we no longer
require that the number of operations be polynomial
in $m$.

As before, we assume that the valuations of the first
three agents are positive and non-degenerate. This
assumption is without loss of generality, since we can
perturb their valuations, leaving the valuation of
agent $4$ unchanged, and use the continuity of the
functions $R_i$ and the finiteness of the set of
allocations.

\paragraph{The threshold sets.}

For every agent $i\in[4]$, we replace the threshold
set $\Theta_i$ by
\[
    \Theta_i\coloneqq
    \{v_i(B):B\subseteq M\}\cup\{v_i(M)+1\}.
\]
Thus, every strict increase in the utility of an agent
strictly increases her rank.

In particular, a bundle $B$ constitutes an improvement
over $S$ if and only if
\[
    v_4(B)>v_4(S)
    \qquad\text{or}\qquad
    S\subsetneq B.
\]
Since $v_4$ is monotone, the family of improvements
over $S$ remains closed under taking supersets.
Furthermore, neither $S$ nor any singleton constitutes
an improvement over $S$.

We retain the additional thresholds introduced in
\Cref{app:one-high}. Since all the threshold sets are
finite, the potential functions used in
\Cref{sec:four-agents-computation} continue to establish
termination.

Whenever we need to determine whether a bundle contains
a proper subset constituting an improvement over $S$,
we can inspect all its one-good deletions. Thus, the
additivity of the valuation of agent $4$ is not required
for this purpose.

Moreover, upon termination, we have
\[
    \rho_4(A_j)<p
    \qquad\text{for every }j\in[3].
\]
Since every attainable bundle value of agent $4$
belongs to $\Theta_4$, it follows that
$\rho_4(A_j)\leq v_4(S)=v_4(A_4)$ for every $j\in[3]$.
Hence, agent $4$ is \EFX{}-satisfied.

\paragraph{Modifying the strengthened fairness condition.}

For each agent $i\in[3]$, we replace $D_i$ by $R_i$
in the ordinary fairness comparisons. We also modify
the function $h_i$ in \eqref{eq:h} as follows.
\begin{equation}\label{eq:h-stronger}
    h_i(B)\coloneqq
    \max\left(
    \{R_i(B)\}\cup
    \left\{
    R_i(S+g):
    \begin{array}{l}
        J+g\subseteq B\setminus S,\\
        |J|=2,\\
        v_4(J)\geq p,\text{ and}\\
        R_i(J)>v_i(S)
    \end{array}
    \right\}
    \right),
\end{equation}
where the maximum is taken over all such pairs
$(J,g)$ with $g\notin J$.

We first verify that the properties established in
\Cref{lem:extension} continue to hold with $R_i$ in
place of $D_i$.

Observe that $R_i(B)=D_i(B)$ whenever $|B|\leq3$.
Furthermore, for every bundle $B$ with $|B|\geq3$
and every good $g\notin B$, we have
\begin{equation}\label{eq:R-extension}
    R_i(B+g)\geq R_i(B)+v_i(g).
\end{equation}
Indeed, consider the three deletions attaining the
three largest deletion values of $B$. Performing the
same deletions in $B+g$ increases each of these values
by $v_i(g)$. Consequently, $R_i$ is monotone.

Every additional term in \eqref{eq:h-stronger}
continues to be present upon enlarging $B$. Moreover,
each such term satisfies
\begin{align*}
    R_i(S+g)
    &\leq v_i(S)+v_i(g)\\
    &<R_i(J)+v_i(g)\\
    &\leq \rho_i(J+g)\\
    &\leq \rho_i(B).
\end{align*}
Thus, $h_i$ is monotone and
\[
    R_i(B)\leq h_i(B)\leq\rho_i(B).
\]
If no proper subset of $B$ constitutes an improvement
over $S$, then $h_i(B)=R_i(B)$.

Finally, let $H\subseteq M\setminus S$ constitute an
improvement over $S$, and let
$g\in M\setminus(S\cup H)$. Suppose that
$R_i(H)>v_i(S)$. Since no singleton constitutes an
improvement over $S$, we have $|H|\geq2$.

If $|H|=2$, then \eqref{eq:h-stronger} gives
\[
    h_i(H+g)\geq R_i(S+g)=h_i(S+g).
\]
Otherwise, by \eqref{eq:R-extension}, we have
\begin{align*}
    h_i(H+g)
    &\geq R_i(H+g)\\
    &\geq R_i(H)+v_i(g)\\
    &>v_i(S)+v_i(g)\\
    &\geq R_i(S+g)=h_i(S+g).
\end{align*}
This establishes the desired properties.

Furthermore, since $\rho_i(B)\in\Theta_i$ for every
bundle $B$, the threshold property in
\Cref{obs:augmented-thresholds} continues to hold.
In particular, an agent who does not accept a bundle
can strictly improve her utility by receiving a proper
subset of that bundle.

Consequently, the arguments establishing
\Cref{lem:free,lem:repair} continue to hold under the
modified comparisons. In particular, the exchange
arguments in \Cref{sec:tools,sec:repair,app:threshold}
use the monotonicity of the comparison functions,
their upper bound by the maximum deletion value,
and the transfer property established above. All
improvements over $S$ can be identified using the
monotonicity of $v_4$.

It remains to establish the analogue of
\Cref{prop:partial}. The changes required are in
the proof of \Cref{lem:partial-mean} and the final
exchange in the proof of \Cref{prop:partial}.

We use the notation of \Cref{sec:partial} for the
remainder of the proof. In particular, the current
utilities of the first three agents are normalized
to one. Since all attainable bundle values are
included in the threshold sets, a bundle is strong
for an agent if and only if its value to that agent
is strictly greater than one.

\paragraph{Modifying the proof of
\Cref{lem:partial-mean}.}

We show that, unless we can increase the potential
or obtain one of the desired outcomes of
\Cref{prop:partial}, we have
\begin{equation}\label{eq:stronger-mean}
    R_e(W_0+g)>1.
\end{equation}

Suppose, towards a contradiction, that
$R_e(W_0+g)\leq1$. By \Cref{lem:partial-W}, we have
$h_e(W_0+g)>1$. Thus, by \eqref{eq:h-stronger},
there exist a blocked pair $J$ and a good $x\notin J$
such that $J+x\subseteq W_0+g$ and
\begin{equation}\label{eq:stronger-correction}
    1<R_e(S+x)
    \leq e(S)+e(x)
    <R_e(J)+e(x)
    \leq e(J+x).
\end{equation}

Observe that $g\in J+x$. Otherwise, $J$ would be a
blocked proper subset of $T$, a contradiction.
Since $e(J+x)>1$, the minimality of $W_0$ in
\eqref{eq:partial-choice} implies that
$J+x=W_0+g$. Consequently, $|W_0|=2$.

Since $R_e(W_0+g)=D_e(W_0+g)\leq1$, we have
\[
    \frac{2}{3}(1+d_0+\alpha)\leq1,
    \qquad\text{and hence}\qquad
    d_0+\alpha\leq\frac12.
\]
Furthermore, $J$ is an inclusion-minimal blocked set,
since no singleton is blocked. As in the proof of
\eqref{eq:partial-reserve}, \Cref{lem:repair} implies
that, unless the phase terminates,
\begin{equation}\label{eq:stronger-reserve}
    i(S)<R_i(J)
    \qquad\text{for every }i\in\{e,b,t\}.
\end{equation}

Let $Y=T\setminus W_0$. By the minimality of $W_0$
in \eqref{eq:partial-choice} and non-degeneracy,
for every $z\in W_0$, we have
\begin{equation}\label{eq:stronger-gamma}
    t(z)+t(Y)>\gamma.
\end{equation}
We claim that $2\gamma<1$.

If $Y=\emptyset$, the claim follows by summing
\eqref{eq:stronger-gamma} over the two goods in
$W_0$ and using $t(T)=1$.

Suppose that $Y\neq\emptyset$. Then $x\neq g$,
since otherwise $J=W_0$ would be a blocked proper
subset of $T$. Since $|T|\geq3$ and
$D_e(T)\leq R_e(T)\leq1$, we have
\[
    d\leq\frac{1}{|T|-1}\leq\frac12.
\]
Furthermore, since $|J|=2$, by
\eqref{eq:stronger-correction}, we obtain
\[
    1<R_e(J)+e(x)
    =\frac{1+d_0+\alpha-e(x)}{2}+e(x).
\]
Rearranging, we get
\[
    e(x)>1-d_0-\alpha\geq\frac12\geq d.
\]
Thus, $e(T-x)<1$, and \eqref{eq:partial-delete}
gives $t(T-x+g)<f_t$. Since a bundle is strong
for agent $t$ if and only if its value exceeds one,
non-degeneracy implies that $t(T-x+g)<1$.
Consequently, $t(x)>\gamma$.

Let $z$ be the other good in $W_0$. By
\eqref{eq:stronger-gamma}, we obtain
\[
    1=t(T)=t(x)+t(z)+t(Y)>2\gamma,
\]
as desired.

Observe that $t(J)\leq1$. Indeed, if $x=g$, then
$J=T$, and otherwise the inequality follows from
the minimality of $W_0$. Consequently, since $F=V+g$
is strong for agent $t$, we have
\[
    t(N)>t(V)>1-\gamma
    >\frac12\geq R_t(J)>t(S),
\]
where the last inequality follows from
\eqref{eq:stronger-reserve}.

Thus, agent $t$ accepts $J$ upon receiving $N$.
Moreover, if $Y=\emptyset$, the minimality of $W_0$
gives
\[
    \rho_t(T)<1-\gamma<t(N).
\]
The arguments in Cases~1 and~2 of the proof of
\Cref{lem:partial-mean} now apply with $J_0=J$,
establishing \eqref{eq:stronger-mean}.

\paragraph{Modifying the final exchange.}

By \eqref{eq:stronger-mean} and the inequalities
established in the proof of \Cref{prop:partial},
we have
\[
    R_e(W_0+g)>1
    \qquad\text{and}\qquad
    d_0+\alpha\leq d+\alpha<e(H)<1.
\]
Consequently, $|W_0|\geq2$, since otherwise
$R_e(W_0+g)=(1+d_0+\alpha)/2<1$.

For every $z\in W_0$, define
\[
    \delta_z\coloneqq e(z)-d_0-\alpha.
\]
By the minimality of $W_0$ and non-degeneracy,
$\delta_z>0$ for every $z\in W_0$.

Let $x$ and $x'$ be the two least-valued goods
in $W_0$ according to agent $e$, where
$e(x)\leq e(x')$. Since $e(z)>d_0+\alpha>\alpha$
for every $z\in W_0$, the three largest deletion
values of $W_0+g$ are obtained by removing
$g,x$, and $x'$, respectively. These values are
\[
    1+d_0,\qquad 1-\delta_x,\qquad
    1-\delta_{x'}.
\]
By \eqref{eq:stronger-mean}, their average is
strictly greater than one. Therefore,
\begin{equation}\label{eq:stronger-delta}
    2\delta_x\leq\delta_x+\delta_{x'}<d_0.
\end{equation}

We next show that $e(Y)<\alpha$, where
$Y=T\setminus W_0$. Suppose otherwise.
Since $\alpha>0$, there exists a good $y\in Y$.
Removing $y,x$, and $x'$ from $T$, respectively,
gives
\begin{align*}
    e(T-y)&\geq1+d_0,\\
    e(T-x)&\geq1-\delta_x,\text{ and}\\
    e(T-x')&\geq1-\delta_{x'}.
\end{align*}
Thus, the average of these three deletion values
is strictly greater than one, contradicting
$R_e(T)\leq1$.

It follows that, for every $z\in W_0$,
\[
    e(z)>d_0+\alpha>d_0+e(Y)=d.
\]
In particular, $e(T-x)<1$, and hence
\eqref{eq:partial-delete} applies to $x$.

As in the proof of \Cref{prop:partial}, let
$W=T-x$ and $\varepsilon=e(x)-d-\alpha$.
By \eqref{eq:partial-delete} and
\eqref{eq:stronger-delta}, we have
\[
    0<\varepsilon\leq\delta_x<\frac{d_0}{2}.
\]
Consequently, using $e(N)<1$ and $e(H)>d+\alpha$,
we obtain the following inequalities in place of
\eqref{eq:partial-swap}:
\begin{align*}
    e(WH)
    &=1-\varepsilon-\alpha+e(H)
    >1+d-\varepsilon,\\
    e(V+x)
    &<1-e(H)+e(x)\\
    &<1+\varepsilon\\
    &<1+\frac{d_0}{2}\\
    &<1+d-\varepsilon\\
    &<e(WH).
\end{align*}

The remainder of the proof of \Cref{prop:partial}
is unchanged, except for the final inequality in
Case~1. In that case, when $e(V+x)>1$, the same
argument gives
\[
    W_0-x\subseteq P'
    \qquad\text{and}\qquad
    e(P'\cap H)>d+e(L)>d+\alpha.
\]
Consequently,
\begin{align*}
    e(P')
    &>1+d_0-e(x)+d+\alpha\\
    &=1+d_0-\varepsilon\\
    &>1+\varepsilon\\
    &>e(V+x),
\end{align*}
where the penultimate inequality follows from
$\varepsilon<d_0/2$. The argument in Case~2
requires no further modification.

This establishes the analogue of \Cref{prop:partial}.
Thus, the modified construction terminates with a
complete allocation $A$ in which agent $4$ is
\EFX{}-satisfied and
\[
    v_i(A_i)\geq R_i(A_j)
    \qquad\text{for every }i\in[3]
    \text{ and }j\in[4].
\]
This completes the proof.
\end{proof}


\section{Discretizing the Utility Space}
\label{app:discretization}

In this appendix, we establish \Cref{lem:thresholds}
and show that the number of thresholds in our
construction is optimal up to logarithmic factors
for $L=1$.

\subsection{Proof of \Cref{lem:thresholds}}
\label{app:threshold-construction}

Let $v$ be a non-negative additive valuation and
let $L\geq 1$ be an integer. We assume that $m\geq 1$,
since the claim is immediate otherwise.

Our goal is to construct a set $\Theta_{v,L}$
such that
\[
    \Theta_{v,L}\cap
    [B_{v,L}(Z),\rho_v(Z)]
    \neq\emptyset
    \qquad\text{for every }Z\subseteq M.
\]

For a nonempty bundle $Z$, let $z$ denote its
smallest singleton value and let
\[
    \varepsilon
    \coloneqq \frac{v(Z)}{|Z|}-z.
\]
Recall that
\begin{equation}
    \rho_v(Z)-B_{v,L}(Z)
    =\frac{\rho_v(Z)-D_v(Z)}{L}
    =\frac{\varepsilon}{L}.
    \label{eq:threshold-length}
\end{equation}

We begin by including zero, $v(M)+1$, and every
number of the form $qw$, where $q\in[m]$ and $w$
is a singleton value, in $\Theta_{v,L}$.
This already takes care of the empty bundle and
all bundles for which $\varepsilon=0$.

For the remaining bundles, we first construct
a set of scales that approximates every possible
positive value of $\varepsilon$ within a constant
factor. We then select a small number of singleton
values around which to place equally spaced
thresholds.

\paragraph{Constructing the scales.}
Let
\[
    z_1<z_2<\cdots<z_k
\]
be the distinct singleton values of $v$.
Consider the set of positive differences between
consecutive singleton values,
\[
    \mathcal{K}
    \coloneqq
    \{z_{i+1}-z_i:i\in[k-1]\}.
\]
For every $\kappa\in\mathcal{K}$, we construct
the numbers
\[
    2^j\kappa,
    \qquad
    -\lceil\log_2m\rceil
    \leq j\leq
    \lceil\log_2m\rceil,
    \qquad j\in\mathbb{Z}.
\]

We consider these numbers in increasing order.
We retain the smallest number and subsequently
retain a number if it is at least twice the last
number retained. Let $\mathcal{D}$ denote the
set of retained numbers, which we call
\emph{scales}, and define
\[
    b_v\coloneqq 1+|\mathcal{D}|.
\]
If all singleton values are identical, we take
$\mathcal{D}=\emptyset$ and $b_v=1$.

Since $|\mathcal{K}|\leq m-1$, we have
$b_v=O(m\log(m+2))$. Furthermore, if the ratio
of the largest to the smallest positive difference
between singleton values is polynomial in $m$,
then the ratio of the largest to the smallest
number constructed above is also polynomial in
$m$. Since consecutive scales differ by a factor
of at least two, we obtain
$b_v=O(\log(m+2))$ in this case.

We establish the following property of the scales,
which will also be useful in \Cref{lem:partial-mean}.

\begin{claim}\label{clm:scales}
Let $\delta$ be a positive difference between two
singleton values. For every $\varepsilon$ such that
\[
    \frac{\delta}{m}\leq\varepsilon\leq\delta,
\]
there exists a scale $\Delta\in\mathcal{D}$ such that
\[
    \Delta\leq\varepsilon<4\Delta.
\]
\end{claim}

\begin{proof}
Suppose that $\delta=z_j-z_i$ for some $i<j$.
Let $\kappa$ be the largest difference between
consecutive singleton values among
$z_i,z_{i+1},\ldots,z_j$.

Since $\delta$ is the sum of at most $m-1$ such
differences, we have
\[
    \frac{\delta}{m}\leq\kappa\leq\delta.
\]
Consequently,
\[
    \frac{1}{m}
    \leq\frac{\varepsilon}{\kappa}
    \leq m.
\]
Thus, there exists an integer $r$ with
$|r|\leq\lceil\log_2m\rceil$ such that
\[
    2^r\kappa\leq\varepsilon<2^{r+1}\kappa.
\]

Let $\Delta$ be the largest retained scale
that is at most $2^r\kappa$. By construction,
\[
    \Delta\leq 2^r\kappa<2\Delta.
\]
Combining the two inequalities, we obtain
$\Delta\leq\varepsilon<4\Delta$.
\end{proof}

\paragraph{Selecting the singleton values.}
Fix an integer $q\in[m]$. Our construction for
this value of $q$ will handle all bundles of
size $q+1$, whenever $q+1\leq m$.

Recall from \Cref{sec:tests} that, if the difference
between the average and minimum singleton values
of a bundle is small, then many goods in the
bundle have values close to its minimum singleton
value. We exploit this observation to reduce the
number of singleton values that we need to consider.

Sort the goods in non-decreasing order of their
singleton values, breaking ties arbitrarily.
Let
\[
    r\coloneqq\max\{1,\lfloor q/2\rfloor\}.
\]
We select the goods at positions
$r,2r,3r,\ldots$ in this ordering. We refer to
their values as the \emph{sampled values} for $q$
and denote the set of these values by $W_q$.

Observe that
\[
    |W_q|\leq\left\lfloor\frac{m}{r}\right\rfloor
    =O\left(\frac{m}{q}\right).
\]

The following property of the sampled values
will be useful.

\begin{claim}\label{clm:sampled-values}
Let $q\in[m]$ and let $I$ be an interval that
contains the singleton values of more than
$q/2$ goods of $M$. Then $W_q\cap I\neq\emptyset$.
\end{claim}

\begin{proof}
The goods whose singleton values belong to $I$
occupy consecutive positions in the sorted order.
Since there are more than $q/2$ such goods,
they occupy at least $r$ consecutive positions.
At least one of these positions is a multiple
of $r$, establishing the claim.
\end{proof}

\paragraph{Placing the thresholds.}
For every $q\in[m]$, every sampled value
$w\in W_q$, and every scale $\Delta\in\mathcal{D}$,
we include in $\Theta_{v,L}$ all numbers of the form
\begin{equation}\label{eq:mesh}
    qw+\frac{j\Delta}{16L},
    \qquad
    j\in\mathbb{Z},
    \quad |j|\leq 512Lq.
\end{equation}

Thus, around each value $qw$, we place equally
spaced thresholds extending to a distance of
$32q\Delta$ on either side, with consecutive
thresholds separated by $\Delta/(16L)$.
We refer to these thresholds as the \emph{mesh}
centered at $qw$ corresponding to the scale
$\Delta$.

This completes the construction of
$\Theta_{v,L}$.

\paragraph{Correctness.}
We now show that $\Theta_{v,L}$ contains a
threshold in the desired interval for every
bundle $Z\subseteq M$.

If $|Z|\leq 1$, then
\[
    B_{v,L}(Z)=\rho_v(Z)=0,
\]
and zero belongs to $\Theta_{v,L}$.

Suppose that $|Z|=q+1\geq 2$. Let $z$ and $z'$
denote the smallest and largest singleton values
in $Z$, respectively. Write
\[
    H\coloneqq\rho_v(Z)
    \qquad\text{and}\qquad
    \varepsilon\coloneqq\frac{v(Z)}{q+1}-z.
\]
Since $H=v(Z)-z$, we have
\begin{equation}
    H=qz+(q+1)\varepsilon.
    \label{eq:threshold-center}
\end{equation}

If $\varepsilon=0$, then $H=qz$, which belongs
to $\Theta_{v,L}$ by construction. Henceforth,
assume that $\varepsilon>0$.

Let $\delta=z'-z$. Since
\[
    \varepsilon
    =\frac{1}{q+1}
    \sum_{g\in Z}(v(g)-z),
\]
and the largest term in the summation is
$\delta$, we obtain
\[
    \frac{\delta}{m}
    \leq\frac{\delta}{q+1}
    \leq\varepsilon
    \leq\delta.
\]
By \Cref{clm:scales}, there exists a scale
$\Delta\in\mathcal{D}$ such that
\[
    \Delta\leq\varepsilon<4\Delta.
\]

We next identify a sampled value that is close
to $z$. Observe that
\[
    \sum_{g\in Z}(v(g)-z)
    =(q+1)\varepsilon
    <4(q+1)\Delta.
\]
Therefore, fewer than $(q+1)/2$ goods in $Z$
can have value greater than $z+8\Delta$.
In particular, more than $q/2$ goods in $Z$
have values in the interval
\[
    I=[z,z+8\Delta].
\]
By \Cref{clm:sampled-values}, there exists
a sampled value $w\in W_q\cap I$.

We claim that the mesh centered at $qw$
corresponding to the scale $\Delta$ contains
a threshold in $[B_{v,L}(Z),H]$.

To see this, observe that
\begin{align*}
    |H-qw|
    &=\left|(q+1)\varepsilon-q(w-z)\right|\\
    &\leq\max\{(q+1)\varepsilon,q(w-z)\}\\
    &\leq 8q\Delta,
\end{align*}
where the equality follows from
\eqref{eq:threshold-center}, and the last
inequality follows from $\varepsilon<4\Delta$,
$0\leq w-z\leq8\Delta$, and $q\geq1$.

Since the mesh extends to a distance of
$32q\Delta$ on either side of $qw$, let
$\theta$ be the largest threshold in this
mesh that is at most $H$. By \eqref{eq:mesh},
we have
\[
    0\leq H-\theta
    <\frac{\Delta}{16L}
    \leq\frac{\varepsilon}{L}
    =H-B_{v,L}(Z),
\]
where the equality follows from
\eqref{eq:threshold-length}.
Consequently,
\[
    B_{v,L}(Z)\leq\theta\leq\rho_v(Z),
\]
as desired.

\paragraph{Number of thresholds.}
Fix $q\in[m]$. There are
$O(m/q)$ sampled values in $W_q$ and
$b_v-1$ scales in $\mathcal{D}$.
For each sampled value and each scale,
we construct $O(Lq)$ thresholds.
Thus, the total number of mesh points
constructed for $q$ is
\[
    O\left(\frac{m}{q}\right)
    \cdot O(b_v)\cdot O(Lq)
    =O(Lmb_v).
\]

In addition, we initially included the numbers
$qz$ for every singleton value $z$, contributing
at most $m$ further thresholds for this value
of $q$.

For every $s\in\{2,\ldots,m\}$, the thresholds
constructed for $q=s-1$ therefore suffice for all
bundles of size $s$. For bundles of size one,
the threshold zero suffices.

Summing over all $q\in[m]$, we obtain
\[
    |\Theta_{v,L}|
    =O(Lm^2b_v)
    =O(Lm^3\log(m+2)).
\]
If the ratio of the largest to the smallest
positive difference between singleton values
is polynomial in $m$, then
$b_v=O(\log(m+2))$, giving
\[
    |\Theta_{v,L}|=O(Lm^2\log(m+2)).
\]

\paragraph{Running time.}
Sorting the singleton values and constructing the
scales takes $\widetilde{O}(m)$ arithmetic operations
and comparisons. For every $q\in[m]$, the sampled
values can be obtained directly from the sorted order.
Each threshold can subsequently be constructed using
a constant number of arithmetic operations.

Since we construct $O(Lm^2b_v)$ thresholds and
$b_v=O(m\log(m+2))$, the entire set can be constructed
using $\widetilde{O}(Lm^3)$ arithmetic operations
and comparisons.

For $L=1$, we can also sort the thresholds in
$\widetilde{O}(m^2b_v)$ time. In particular, this
takes $\widetilde{O}(m^3)$ time in general and
$\widetilde{O}(m^2)$ time when the singleton values
are polynomially bounded integers.

Finally, all scales and thresholds are obtained from
singleton values using additions, subtractions, and
multiplication or division by integers of encoding
length polynomial in $\log(m+1)$ and $\log(L+1)$.
Thus, for rational singleton values, all intermediate
quantities have polynomial encoding length.

This completes the proof of \Cref{lem:thresholds}.


\subsection{How Many Thresholds Can Be Necessary?}
\label{app:list-size}

For $L=1$, the construction in
\Cref{app:threshold-construction} gives a set
of $O(m^3\log(m+2))$ thresholds in general and
$O(m^2\log(m+2))$ thresholds for polynomially
bounded integer singleton values.

Can we obtain a significantly smaller set of
thresholds? We show that the above bounds are
optimal up to logarithmic factors.

\begin{proposition}\label{prop:list-size}
For arbitrarily large $m$, there exists a
non-negative additive valuation $v$ on $m$
goods such that every set $\Theta$ satisfying
\[
    \Theta\cap[D_v(Z),\rho_v(Z)]
    \neq\emptyset
    \qquad\text{for every }Z\subseteq M
\]
has size $\Omega(m^3/\log m)$.

Furthermore, even when the singleton values
are polynomially bounded integers, a set of
$\Omega(m^2)$ thresholds may be necessary.
\end{proposition}

The main idea of the proof is to construct a
large collection of bundles whose corresponding
intervals are pairwise disjoint. Since a single
threshold can belong to at most one of these
intervals, the number of intervals gives a
lower bound on the number of thresholds required.

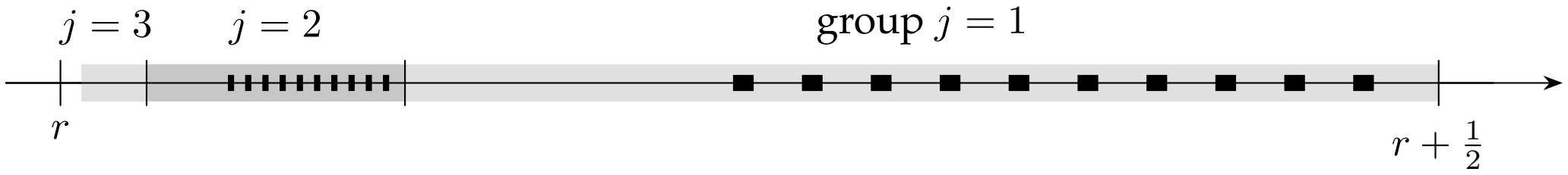
\begin{figure}[ht]
\centering
\begin{tikzpicture}[x=1.2cm,y=1cm,font=\small]

    \draw[-{Stealth}] (-0.4,0)--(10.9,0);

    \foreach \l/\r/\s in
        {0.15625/0.625/12,0.625/2.5/22,2.5/10/12}
        \fill[black!\s] (\l,-0.16)
            rectangle (\r,0.16);

    \draw (-0.4,0)--(10.4,0);

    \foreach \x in {0,0.625,2.5,10}
        \draw (\x,-0.2)--(\x,0.2);

    \foreach \k in {0,...,9}
        \draw[line width=4pt]
        ({5.0+0.5*\k-0.12},0)--
        ({5.0+0.5*\k+0.03},0);

    \foreach \k in {0,...,9}
        \draw[line width=4pt]
        ({1.25+0.125*\k-0.035},0)--
        ({1.25+0.125*\k+0.01},0);

    \node[below] at (0,-0.2) {$r$};
    \node[below] at (10,-0.2) {$r+\frac12$};

    \node[above] at (6.25,0.2) {group $j=1$};
    \node[above] at (1.56,0.2) {$j=2$};
    \node[above] at (0.33,0.2) {$j=3$};

\end{tikzpicture}
\caption{An illustration of the intervals constructed
in the proof of \Cref{prop:list-size} for a fixed
value of $r$. The shaded regions correspond to
different groups of goods. Within each region,
different choices of $u$ give rise to pairwise
disjoint intervals, shown in black for $j=1,2$.
Increasing $r$ by one shifts all the intervals
to the right by one.}
\label{fig:list-size}
\end{figure}

\begin{proof}
We first establish the lower bound for arbitrary
singleton values and subsequently modify the
construction to obtain the lower bound for
polynomially bounded integer values.

\paragraph{The goods.}
Let $k$ be a sufficiently large integer and let
$a=\lceil\log_2k\rceil$, so that
$k\leq2^a<2k$.

We construct an instance consisting of $k$ goods
of value $1$, which we call \emph{unit goods},
and $\lfloor k/(a+1)\rfloor$ groups of $a+1$
goods each.

For every group $j$, the values of the goods
in this group are
\[
    1+\varepsilon_j2^{-h},
    \qquad h\in\{0,1,\ldots,a\},
    \qquad\text{where }\varepsilon_j=4^{-j}.
\]
Since the groups together contain at most $k$
goods, we have $k\leq m\leq2k$.

\paragraph{The bundles.}
We construct a bundle $Z$ for every triple
$(r,j,u)$, where
\begin{itemize}
    \item $r$ is an integer satisfying
    $k/4\leq r\leq k/3$,

    \item $j$ is the index of a group, and

    \item $u$ is a multiple of $32$ satisfying
    $0\leq u<2^a$.
\end{itemize}

Write the binary expansion of $u/2^a$ as
\[
    \frac{u}{2^a}=\sum_{h\in S}2^{-h}
\]
for some $S\subseteq\{1,\ldots,a\}$.

The bundle $Z$ consists of the following goods.
\begin{enumerate}
    \item[(i)] The good of value $1+\varepsilon_j$
    from group $j$.

    \item[(ii)] The goods of value
    $1+\varepsilon_j2^{-h}$ from group $j$
    for every $h\in S$.

    \item[(iii)] $r-|S|$ unit goods.
\end{enumerate}

Observe that $|Z|=r+1$. Furthermore, since
$|S|\leq a$ and $k$ is sufficiently large,
the bundle contains at least one unit good.

\paragraph{The corresponding intervals.}
Since a least-valued good of $Z$ has value $1$,
we have
\begin{align}
    \rho_v(Z)
    &=r+\varepsilon_j
    \left(1+\sum_{h\in S}2^{-h}\right)
    \notag\\
    &=r+\varepsilon_j
    \left(1+\frac{u}{2^a}\right).
    \label{eq:H-right}
\end{align}

Let $H=\rho_v(Z)$. Since $v(Z)=H+1$ and
$|Z|=r+1$, the length of the interval
$[D_v(Z),\rho_v(Z)]$ is
\begin{align}
    H-D_v(Z)
    &=H-\frac{r}{r+1}(H+1)
    \notag\\
    &=\frac{H-r}{r+1}
    \notag\\
    &<\frac{2\varepsilon_j}{r+1}
    <\frac{8\varepsilon_j}{k},
    \label{eq:H-length}
\end{align}
where the last two inequalities follow from
$u<2^a$ and $r+1>k/4$, respectively.

\paragraph{The intervals are pairwise disjoint.}
Consider two distinct triples $(r,j,u)$ and
$(r',j',u')$. We distinguish three cases.

\medskip
\noindent
\textit{Case 1: $r=r'$ and $j=j'$.}
In this case, $u\neq u'$. Since both $u$ and
$u'$ are multiples of $32$, we have
$|u-u'|\geq32$. By \eqref{eq:H-right}, the
right endpoints of the two intervals differ
by at least
\[
    \frac{32\varepsilon_j}{2^a}
    >\frac{16\varepsilon_j}{k}.
\]
However, by \eqref{eq:H-length}, each interval
has length less than $8\varepsilon_j/k$.
Thus, the intervals are disjoint.

\medskip
\noindent
\textit{Case 2: $r=r'$ and $j\neq j'$.}
By \eqref{eq:H-right}, we have
\[
    r+\varepsilon_j
    \leq H
    <r+2\varepsilon_j.
\]
Furthermore, for $k\geq16$, the length of the
interval is less than $\varepsilon_j/2$ by
\eqref{eq:H-length}. Consequently,
\[
    [D_v(Z),\rho_v(Z)]
    \subseteq
    \left(r+\frac{\varepsilon_j}{2},
    r+2\varepsilon_j\right).
\]
The corresponding ranges for different groups
are disjoint, since
\[
    2\varepsilon_{j+1}
    =\frac{\varepsilon_j}{2}.
\]

\medskip
\noindent
\textit{Case 3: $r\neq r'$.}
Since $2\varepsilon_j\leq1/2$ for every $j$,
the preceding argument gives
\[
    [D_v(Z),\rho_v(Z)]
    \subseteq\left(r,r+\frac12\right).
\]
As $r$ and $r'$ are distinct integers, the
corresponding intervals are disjoint.

\paragraph{Counting the intervals.}
There are $\Omega(k)$ choices of $r$,
$\Omega(k/\log k)$ choices of $j$, and
$2^a/32=\Omega(k)$ choices of $u$.
Thus, the number of pairwise disjoint intervals
is
\[
    \Omega(k)\cdot
    \Omega\left(\frac{k}{\log k}\right)
    \cdot\Omega(k)
    =\Omega\left(\frac{k^3}{\log k}\right).
\]
Since $m=\Theta(k)$, every set of thresholds
that intersects the interval corresponding
to every bundle must contain
$\Omega(m^3/\log m)$ thresholds.

\paragraph{Polynomially bounded integer values.}
We now retain only the $k$ unit goods and the
goods in the first group. We multiply every
singleton value by $4\cdot2^a$.

The unit goods now have value $4\cdot2^a$,
whereas the remaining goods have values
\[
    4\cdot2^a+2^{a-h},
    \qquad h\in\{0,\ldots,a\}.
\]
All singleton values are integers of magnitude
$O(k)$, and the total number of goods is
$m=k+a+1=\Theta(k)$.

Multiplying all singleton values by a positive
constant scales every interval by the same
factor and hence preserves their disjointness.
Considering the bundles constructed above for
$j=1$, we obtain $\Omega(k)$ choices of $r$
and $\Omega(k)$ choices of $u$. Thus, the number
of pairwise disjoint intervals is
$\Omega(k^2)=\Omega(m^2)$.
\end{proof}

Consequently, for $L=1$, the construction in
\Cref{app:threshold-construction} is optimal up to a factor
of $O(\log^2 m)$ in general and $O(\log m)$
for polynomially bounded integer singleton
values, when $L=1$.

We remark that these lower bounds apply to
threshold sets that work for \emph{all} bundles.
An algorithm may encounter only a small fraction
of these bundles during its execution, in which
case a smaller set of thresholds may suffice.

\end{document}